\documentclass[aps, prx, reprint, amsmath, amssymb, superscriptaddress, longbibliography]{revtex4-2}
\usepackage[T1]{fontenc}
\usepackage{lmodern}
\usepackage{graphicx}
\usepackage{bm}
\usepackage{hyperref}
\usepackage{booktabs}
\usepackage{listings}
\newcommand{\paperfigure}[2][]{%
  \IfFileExists{#2}{\includegraphics[#1]{#2}}{%
    \fbox{\parbox[c][35mm][c]{0.82\linewidth}{\centering
    Original figure required: \texttt{\detokenize{#2}}}}}}

\newcommand{\dd}{\mathrm{d}}

\begin{document}
\title{Collective Field Theory of Neural Systems. II. From Collective Order to the Emergence of Cognitive Phenomena}
\author{Byung Gyu Chae}
\affiliation{Electronics and Telecommunications Research Institute, 218 Gajeong-ro, 
Yuseong-gu, Daejeon 34129, Republic of Korea}
\email{bgchae@etri.re.kr}

\begin{abstract}

Sensory perception is among the most elementary cognitive phenomena exhibited by
biological neural systems, yet the physical nature of cognition remains unresolved.
Here we propose that cognitivity is an emergent collective physical property of
interacting neural systems. While Part I established a microscopic framework for
the emergence and memory-dressed dynamics of collective neural order, the present
work investigates how cognitive phenomena are manifested within the collectively
organized neural system.
Starting from the coupled dynamics of the macroscopic collective field and the
internal relaxation modes, we develop two complementary reductions.
Eliminating the internal modes generates the scalar memory self-energy of the
collective field, whereas eliminating the collective field perturbation around
the ordered state reveals effective retarded interactions between the internal
modes mediated by the collective field. The
latter yields a collectively dressed structural propagator and a cognitive
manifestation equation,
\(
\delta\boldsymbol{\mathcal X}(z)
=
\mathsf R_{\mathrm{ord}}(z)\mathbf I(z)
\),
relating external or internal neural driving to the manifestation of learned
neural structures.
Controlled numerical calculations demonstrate enhanced structural manifestation,
prolonged temporal persistence, and collective-mediated interactions between
learned structures. Infrared spectral organization further enhances collective 
structural dressing even at a finite static restoring scale.
Within this framework, cognitivity is the emergent collective physical property,
the cognitive field is its macroscopic order parameter, and cognition is its
dynamical manifestation through the internal neural degrees of freedom. The theory
provides a unified physical framework for investigating sensory perception,
structural persistence, mental imagery, and associative dynamics.

\end{abstract}
\maketitle

\section{Introduction}

Biological organisms perceive their external environment through sensory systems.
Elementary forms of sensory perception, such as seeing, hearing, and feeling,
existed in nature long before the emergence of language, abstract thought, and
higher cognitive functions. Sensory perception therefore provides a natural
starting point for investigating the physical nature of cognition independently
of the complexities of higher intelligence.

Neuroscience has revealed much of the neural machinery underlying sensory
perception. In the visual system, for example, photoreceptors convert incident
light into neural signals, which are transmitted through the retinal circuitry
and visual pathways, giving rise to organized patterns of neural activity in
the visual cortex \cite{hubel1962,felleman1991}. Throughout these processes,
the physical states of the neural system are described by membrane potentials,
electrophysiological activity patterns, and interactions among neural degrees
of freedom \cite{gerstner2014}. How, then, does the organism perceive the external
world? Assigning the role of an observer to another neural region merely introduces
another configuration of neural activity and leads to an infinite regress if that
configuration is itself assumed to require an observer. The physical question
addressed here is therefore not simply how sensory information is processed or
represented, but what physical property of the neural system may underlie the
phenomenon of sensory perception itself.

Contemporary theories of cognition and consciousness have investigated the
informational and organizational conditions associated with cognitive processing
\cite{tononi2016,oizumi2014,baars1988,dehaene2001,mashour2020,lamme2006}.
Complementary developments in theoretical neuroscience have established
mathematical frameworks for describing collective neural activity, spatial
pattern formation, and emergent dynamical organization
\cite{wilson1972,amari1977,cook2022,chialvo2010,beggs2003}.
Attractor neural networks have further demonstrated how interacting neural
degrees of freedom can collectively encode, retrieve, and reorganize stored
patterns \cite{hopfield1982,hopfield1984,amit1985,coolen1993,mimura2009}.

Statistical and dynamical field theories have provided systematic descriptions
of collective fluctuations, chaotic dynamics, and correlations in interacting
neural systems \cite{sompolinsky1988,buice2007,crisanti2018,dick2024}.
Studies of recurrent neural dynamics and low-rank connectivity have also
clarified how microscopic connectivity can organize low-dimensional collective
activity and context-dependent computations
\cite{mante2013,mastrogiuseppe2018,schuessler2020}.
These developments provide important physical and mathematical foundations
for understanding neural organization. Building on them, the present work
investigates the relationship between collective neural order and the
dynamical manifestation of concrete cognitive phenomena.

From the perspective of condensed matter physics, this question motivates
consideration of emergent collective physical properties. Interacting electronic
systems can exhibit superconductivity, while interacting quantum liquids can
exhibit superfluidity through the collective organization of their microscopic
constituents \cite{bcs1957,landau1941}. Such collective properties belong to the
physical system itself rather than to an additional entity acting upon it.
Analogously, we propose that cognition is the manifestation of an emergent
collective physical property of interacting neural systems, which we term
\emph{cognitivity}. The cognitive field is introduced as the macroscopic order
parameter characterizing this collective organization, rather than as an
independent perceiving entity or a representation of a particular sensory object.

The emergence of collective order, however, constitutes only the first stage
in understanding the physical phenomena associated with an emergent collective
property. In superconductivity, the formation of a nonvanishing order parameter
establishes the collective state, whereas supercurrent, the Meissner effect,
and collective excitations are physical phenomena manifested within that state.
Understanding the formation of collective order and understanding the physical
responses of the ordered system are therefore related but distinct theoretical
problems. The same distinction motivates the present investigation of cognition.

An essential dynamical characteristic of neural systems is the coexistence of
temporal persistence and structural flexibility. Experimental investigations
of biological neural activity have revealed long-range temporal correlations,
scale-free fluctuations, and hierarchies of intrinsic dynamical timescales
\cite{linkenkaer2001,palva2013,ros2017,murray2014,chaudhuri2015}.
The physical origin of extended temporal persistence and its relationship to
collective organization remain important problems in neural dynamics
\cite{chen2024}. More generally, the relationship between collective order,
fluctuations, response, and temporal relaxation constitutes a central subject
of statistical physics \cite{kubo1966,hohenberg1977}.

Related questions arise in artificial neural systems, where the difficulty
of maintaining information over extended dynamical sequences has motivated
investigations of recurrent stability, signal propagation, gating mechanisms,
and structured state-space dynamics
\cite{bengio1994,pascanu2013,wainrib2016,chen2018,can2020,gu2022}.
Our recent spectral investigations of Transformers and state-space architectures
have revealed broad distributions of computational relaxation scales and
infrared organization of their internal dynamical spectra
\cite{chae2026}. These observations motivate a physical description
of temporal persistence in terms of distributed relaxation modes, while
computational relaxation scales must be distinguished from physical relaxation
times in biological neural systems.

In Part I of this work \cite{cft_part1}, we established a microscopic framework
for the emergence and memory-dressed dynamics of collective neural order,
building upon our preceding formulation of Cognitive Field Theory \cite{cft_chae}.
The formulation employs established methods of statistical and dynamical
field theory, including the Hubbard--Stratonovich transformation and
response-field functional methods
\cite{hubbard1959,stratonovich1957,martin1973,janssen1976,dedominicis1976},
together with the projection-operator framework of memory dynamics
\cite{zwanzig1961,mori1965,mori1965cf,chorin2000}.

\begin{figure*}[t]
\centering
\paperfigure[scale=0.63, trim=0.2cm 5.7cm 0cm 0cm]{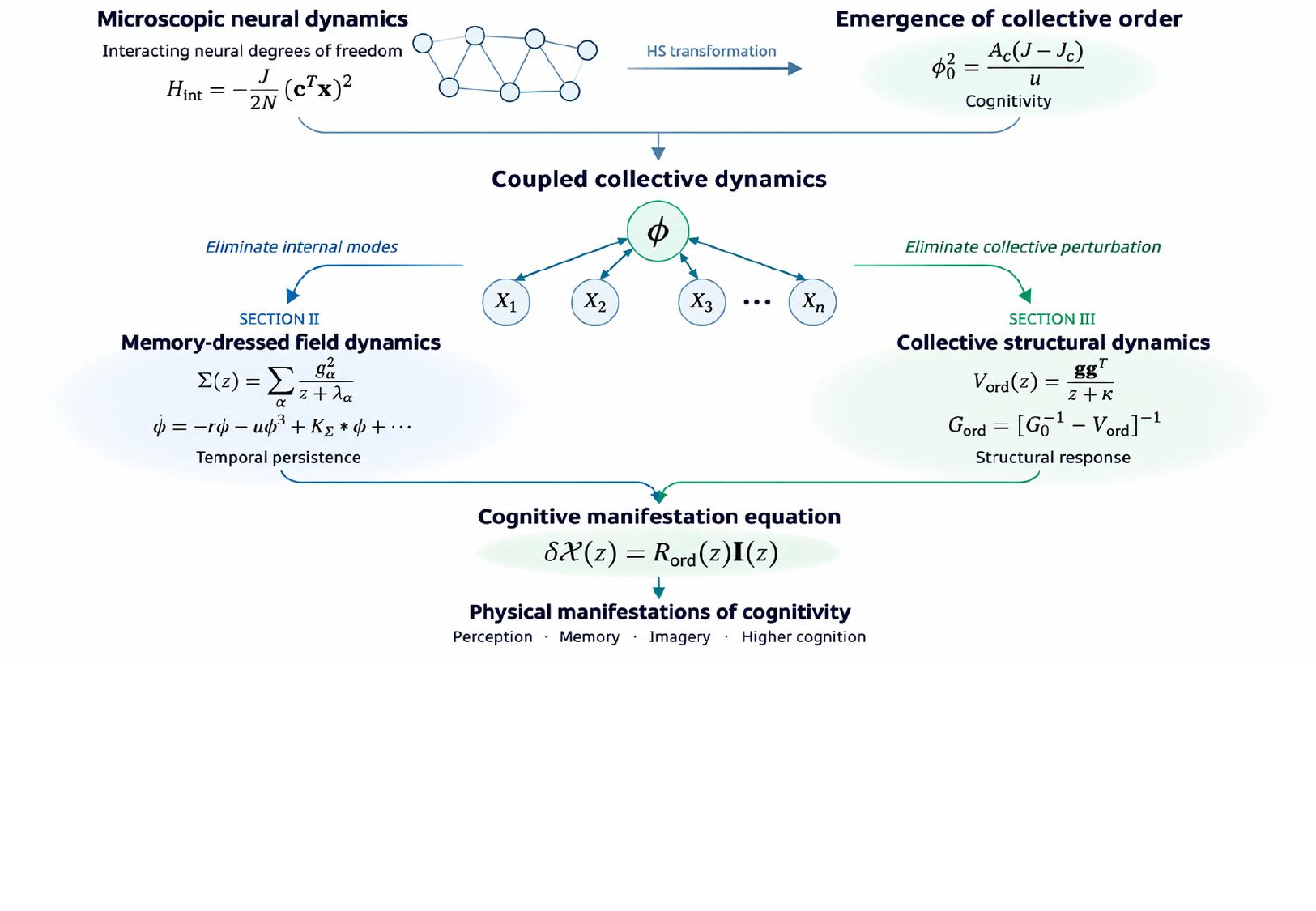}
\caption{Collective physical framework of cognitivity.
The microscopic neural system is reduced to a macroscopic
collective field $\phi(t)$ dynamically coupled to internal
relaxation modes $X_{\alpha}(t)$. Their self-consistent coupling
generates memory-dressed collective dynamics, providing a
proposed physical basis for cognitivity and its manifestations.
The arrows indicate the proposed connection between collective
neural dynamics and cognitive phenomena.}
\label{fig:collective_framework}
\end{figure*}

The macroscopic collective field is dynamically and self-consistently coupled
to distributed internal relaxation modes, as schematically illustrated in
Fig.~\ref{fig:collective_framework}. Eliminating the internal modes generates
a memory self-energy that governs the temporal organization of the collective
field. This reduction, however, contracts the structural information associated
with the internal eigenvectors into a scalar spectral quantity. Consequently,
neither the emergence of collective order nor the existence of long-time
memory alone determines which particular neural structures are manifested
or which structural information persists.

The present work addresses this complementary physical problem by investigating
the dynamics of internal neural structures around an established collective
state. The internal dynamical organization of neural systems is shaped by
evolution, development, and learning, and is reflected in the relaxation
spectrum, eigenvectors, and coupling coefficients of the internal modes.
Different neural inputs can excite different combinations of these modes
within the same collectively ordered state. Rather than eliminating the
internal degrees of freedom, we eliminate the collective field perturbation,
thereby generating effective dynamical interactions among the internal modes.
This complementary reduction yields a collectively dressed internal propagator
while retaining the structural information associated with the internal
eigenvectors.

In the linear-response regime with vanishing initial perturbations, the
resulting structural dynamics is expressed by the cognitive manifestation
equation
\begin{equation}
\delta\boldsymbol{\mathcal X}(z)
=
\mathsf R_{\mathrm{ord}}(z)\mathbf I(z),
\label{eq:intro_structural_response}
\end{equation}
where $\mathbf I(z)$ denotes external or internal neural driving in the
Laplace domain, $\delta\boldsymbol{\mathcal X}(z)$ is the induced internal
neural configuration in the projected subspace, and
$\mathsf R_{\mathrm{ord}}(z)$ is the structural response operator of the
collectively ordered neural system. This operator incorporates the internal
eigenvector organization, relaxation spectrum, input projections, and
collective-field-mediated dynamical interactions. Collective order thus
modifies the physical response of learned neural structures without
introducing an independent source of sensory content.

We develop this framework beginning with elementary sensory perception and
extend it to structural persistence, internally driven manifestation, and
associative dynamics. Controlled numerical calculations examine the physical
consequences of collective structural dressing, ranging from individual
relaxation modes and broad relaxation spectra to spatially organized learned
neural structures. Particular attention is given to the relationship between
infrared spectral organization and collective structural dressing, as well
as to the manifestation and persistence of learned structures under partial
sensory input.

The objective of the present work is therefore to extend Cognitive Field
Theory from a theory of the emergence and temporal dynamics of collective
neural order to a physical theory of structural manifestation within the
collectively organized neural system. Although the identification of
cognitivity as an emergent collective physical property remains to be
established experimentally, the present formulation provides a quantitative
framework for investigating the relationship between collective neural
organization and concrete cognitive phenomena.

\section{Collective Order and Memory-Dressed Neural Dynamics}
\label{sec:collective_origin}

In Part I \cite{cft_part1}, we established the microscopic origin of
collective neural order and the emergence of memory-dressed
collective dynamics. Here we summarize the resulting microscopic
and projected formulations, emphasizing the reciprocal coupling
between the collective field and the internal neural degrees of
freedom that provides the basis for the structural response theory
developed in the following section.

\subsection{Microscopic origin of collective neural order}
\label{subsec:collective_origin}

Collective physical properties emerge from the organization of
interacting microscopic degrees of freedom. In neural systems,
we associate cognitivity with the emergence of collective neural
order and the resulting dynamical organization of internal neural
degrees of freedom. Table~\ref{tab:comparison} illustrates the
proposed physical correspondence between superconductivity and
cognitivity at the level of their collective organization and
physical manifestations.

\begin{table*}[t]
\centering
\caption{Comparison of the collective physical structures of
superconductivity and cognitivity. The correspondence concerns
the organizational roles of microscopic constituents, internal
degrees of freedom, macroscopic order parameters, and physical
manifestations, rather than an equivalence of microscopic
mechanisms. The identification of cognitivity and its
manifestations represents the physical proposal investigated
in the present work.}
\label{tab:comparison}
\renewcommand{\arraystretch}{1.25}
\begin{tabular*}{\textwidth}{@{\extracolsep{\fill}}lcc@{}}
\hline\hline
Physical structure & Superconductivity & Cognitivity \\
\hline
Microscopic constituents
& Electrons
& Neurons \\
Microscopic variables
& $\psi_{\sigma}$
& $x_i$ \\
Internal degrees of freedom
& Cooper-pair degrees of freedom
& Neural relaxation modes \\
Mode amplitudes
& $\langle c_{-\mathbf{k}\downarrow}
c_{\mathbf{k}\uparrow}\rangle$
& $X_{\alpha}$ \\
Collective organization
& Coherent pair condensation
& Collective mode organization \\
Macroscopic order parameter
& $\Delta=|\Delta|e^{i\theta}$
& $\phi$ \\
Emergent physical property
& Superconductivity
& Cognitivity \\
Dynamical response
& Electromagnetic response
& Structural neural response \\
Physical manifestations
& Zero resistance, Meissner effect
& Sensory perception, cognition \\
\hline\hline
\end{tabular*}
\end{table*}

Following the microscopic formulation developed in Part I
\cite{cft_part1}, we consider a neural system consisting of $N$
interacting neural activities $x_i(t)$, described by the
microscopic energy
$H[\mathbf{x}]=H_0[\mathbf{x}]+H_{\mathrm{int}}[\mathbf{x}]$,
where $H_0$ represents the reference neural system and the
rank-one collective interaction is given by
\begin{equation}
H_{\mathrm{int}}
=
-\frac{J}{2N}
\left(\sum_i c_i x_i\right)^2.
\label{eq:collective_interaction}
\end{equation}
Here $J>0$ is the collective interaction strength and
$\mathbf{c}$ specifies the collective direction in neural
configuration space. In the overdamped relaxational realization
with unit mobility, the microscopic dynamics in the presence
of external driving is given by
\begin{equation}
\partial_t\mathbf{x}
=
-\nabla_{\mathbf{x}}H_0
+\frac{J}{N}\mathbf{c}\mathbf{c}^{T}\mathbf{x}
+B\mathbf{I}(t)+\boldsymbol{\eta}(t),
\label{eq:microscopic_collective_dynamics}
\end{equation}
where $B$ couples the external input $\mathbf{I}(t)$ to the
microscopic neural degrees of freedom, and $\boldsymbol{\eta}(t)$
represents microscopic fluctuations. The external driving plays
a central role in the present work because it excites the
internal neural configurations whose structural responses are
investigated below.

We restrict the following analysis to the real symmetric
relaxational realization considered in Part I. The eigenmodes
of the linearized reference relaxation operator $L_0$ satisfy
\begin{equation}
L_0\mathbf{v}_{\nu}
=
\lambda_{\nu}\mathbf{v}_{\nu},
\qquad
\mathbf{v}_{\nu}^{T}\mathbf{v}_{\nu'}
=
\delta_{\nu\nu'},
\label{eq:relaxation_modes}
\end{equation}
where $\nu=1,\ldots,N$ and $\lambda_\nu>0$. The corresponding
neural configuration near the reference state can be expanded as
\begin{equation}
\delta\mathbf{x}(t)
=
\sum_{\nu}Y_{\nu}(t)\mathbf{v}_{\nu}.
\label{eq:mode_expansion}
\end{equation}
The eigenvalues characterize the temporal properties of the
relaxation modes, whereas their eigenvectors specify the
distributed structural information associated with the
corresponding neural activity patterns. This distinction becomes
essential when investigating the manifestation of particular
sensory structures in a collectively ordered neural system.

As derived in Part I, the Hubbard--Stratonovich transformation
of the collective interaction introduces a collective field
whose saddle-point value satisfies
$\phi_{\mathrm{HS}}(t)=J\langle m(t)\rangle$, where
$m(t)=N^{-1}\mathbf{c}^{T}\mathbf{x}(t)$.
Integrating out the microscopic neural degrees of freedom
yields the static quadratic kernel
$\Gamma_2(0)=J^{-1}-\chi_0(0)$, where $\chi_0(0)$ denotes
the static susceptibility of the reference neural system
projected onto the collective channel. The condition for
collective instability is therefore
\begin{equation}
\Gamma_2(0)=0,
\qquad
J_c=\frac{1}{\chi_0(0)}.
\label{eq:collective_instability}
\end{equation}
Beyond this instability, a nonzero macroscopic order parameter
can emerge through nonlinear stabilization. The collective
field thus originates from the interacting microscopic neural
degrees of freedom rather than being introduced as an
independent dynamical entity.

To investigate the dynamics associated with collective
organization, we introduce the normalized collective direction
$\mathbf{e}=\mathbf{c}/\|\mathbf{c}\|$ and the complementary
projection operators
\begin{equation}
P=\mathbf{e}\mathbf{e}^{T},
\qquad
Q=\mathbb{I}-P.
\label{eq:collective_projection}
\end{equation}
The microscopic neural configuration is then decomposed into
the collective coordinate and the complementary internal
configuration,
\begin{equation}
\mathbf{x}(t)
=
\mathbf{e}\phi(t)
+\boldsymbol{\mathcal X}(t),
\label{eq:collective_decomposition}
\end{equation}
where $\phi(t)=\mathbf{e}^{T}\mathbf{x}(t)$ and
$\boldsymbol{\mathcal X}(t)=Q\mathbf{x}(t)$.
The normalized collective coordinate is related to the
Hubbard--Stratonovich field at the saddle point through
$\phi_{\mathrm{HS}}(t)
=(J\|\mathbf{c}\|/N)\langle\phi(t)\rangle$.
Throughout the following analysis, we use $\phi$ to denote
the normalized collective coordinate, with the corresponding
coupling and nonlinear coefficients expressed in this
normalization.

The collective coordinate characterizes the macroscopic
organization of the neural system, whereas
$\boldsymbol{\mathcal X}$ retains its complementary internal
degrees of freedom. The formation of collective order does
not eliminate these internal degrees of freedom. Rather,
their reciprocal dynamical coupling to the collective field
determines the temporal and structural properties of the
resulting collective state.

\subsection{Memory-dressed collective field dynamics}
\label{subsec:memory_dressed_dynamics}

The Hubbard--Stratonovich transformation and the Mori--Zwanzig
projection provide complementary descriptions of collective
neural dynamics, as established in Part I \cite{cft_part1}.
The former identifies the collective field through the
microscopic interaction channel, while the latter reveals
its dynamical coupling to the remaining internal degrees of
freedom. To retain the structural information associated with
these internal degrees of freedom, we introduce the projected
relaxation operator
$L_Q=QL_0Q|_{\mathrm{Ran}(Q)}$,
whose eigenmodes satisfy
\begin{equation}
L_Q\mathbf{u}_{\alpha}
=
\lambda_{\alpha}\mathbf{u}_{\alpha},
\qquad
\mathbf{u}_{\alpha}^{T}\mathbf{u}_{\beta}
=
\delta_{\alpha\beta},
\label{eq:projected_relaxation_modes}
\end{equation}
where $\alpha=1,\ldots,N-1$ and $\lambda_\alpha>0$.
The projected eigenmodes $(\lambda_\alpha,\mathbf{u}_\alpha)$
are distinguished from the full reference eigenmodes
$(\lambda_\nu,\mathbf{v}_\nu)$ introduced in
Eq.~(\ref{eq:relaxation_modes}); their eigenvalues belong
to different relaxation operators and are not generally
identical.

Introducing the projected eigenvector matrix
$\mathsf{U}=(\mathbf{u}_1,\ldots,\mathbf{u}_{N-1})$
and the diagonal relaxation matrix
$\Lambda_{\alpha\beta}=\lambda_\alpha\delta_{\alpha\beta}$,
we have $\mathsf{U}^{T}\mathsf{U}=\mathbb{I}_{N-1}$,
$\mathsf{U}\mathsf{U}^{T}=Q$, and
$QL_0Q=\mathsf{U}\Lambda\mathsf{U}^{T}$.
The internal neural configuration is consequently expressed as
\begin{equation}
\boldsymbol{\mathcal X}(t)
=
\mathsf{U}\mathbf{X}(t)
=
\sum_{\alpha}
X_{\alpha}(t)\mathbf{u}_{\alpha},
\label{eq:internal_mode_expansion}
\end{equation}
where $X_\alpha(t)=\mathbf{u}_\alpha^{T}\mathbf{x}(t)$
denotes the amplitude of the corresponding internal
relaxation mode.

The coupling between the collective coordinate and the
internal degrees of freedom originates from the off-diagonal
blocks of the reference relaxation operator. Defining
$r_0=\mathbf{e}^{T}L_0\mathbf{e}$,
$A_c=\mathbf{c}^{T}\mathbf{c}/N$, and the collective--internal
coupling vector
\begin{equation}
\mathbf{c}_Q
=
-Q L_0\mathbf{e},
\label{eq:collective_internal_coupling}
\end{equation}
the corresponding mode coupling coefficients are
$g_\alpha=\mathbf{u}_\alpha^{T}\mathbf{c}_Q$,
and the collective interaction modifies the bare collective
relaxation coefficient according to $r=r_0-JA_c$.
Retaining the leading stabilizing nonlinearity in the
collective channel while treating the complementary internal
dynamics at the Gaussian level, we obtain the coupled
dynamical equations derived in Part I, now including
general external driving,
\begin{equation}
\begin{aligned}
\partial_t\phi(t)
={}&
-r\phi(t)-u\phi^3(t)
\\
&+\sum_{\alpha}g_{\alpha}X_{\alpha}(t)
+I_{\phi}(t)+\eta_{\phi}(t),
\\
\partial_tX_{\alpha}(t)
={}&
-\lambda_{\alpha}X_{\alpha}(t)
+g_{\alpha}\phi(t)
+b_{\alpha}[I(t)]+\eta_{\alpha}(t),
\end{aligned}
\label{eq:coupled_dynamics}
\end{equation}
where $u>0$ provides nonlinear stabilization of the
collective field, and
$\eta_\phi=\mathbf{e}^{T}\boldsymbol{\eta}$ and
$\eta_\alpha=\mathbf{u}_\alpha^{T}Q\boldsymbol{\eta}$
represent the projected microscopic fluctuations.
This coupled description is exact for the microscopic
realization with a purely collective quartic nonlinearity
introduced in Part I and constitutes a reduced description
when additional nonlinearities are present in the internal
dynamics.

The external input acts on the microscopic neural configuration
and is therefore projected onto both the collective and
internal degrees of freedom,
\begin{equation}
\begin{aligned}
I_{\phi}(t)
=
\mathbf{e}^{T}B\mathbf{I}(t),\quad
b_{\alpha}[I(t)]
=
\mathbf{u}_{\alpha}^{T}QB\mathbf{I}(t).
\end{aligned}
\label{eq:collective_input_projections}
\end{equation}
Both excitation terms originate from the same external input.
The collective organization of the neural system modifies
its dynamical response to the input rather than restricting
the input to a particular collective coordinate.
Equation~(\ref{eq:coupled_dynamics}) thus expresses the
reciprocal dynamical organization of the neural system:
the internal relaxation modes contribute to the collective
field, while the collective field in turn modifies their
dynamical configurations.

Eliminating the internal relaxation modes yields the
memory-dressed collective field equation
\begin{equation}
\begin{aligned}
\partial_t\phi(t)
={}&
-r\phi(t)-u\phi^3(t)
\\
&+\int_0^t ds\,
K_{\Sigma}(t-s)\phi(s)
+I_{\mathrm{eff}}(t)
+\eta_{\mathrm{eff}}(t),
\end{aligned}
\label{eq:memory_dressed_field}
\end{equation}
where the irreducible memory kernel is given by
\begin{equation}
K_{\Sigma}(t)
=
\Theta(t)
\sum_{\alpha}
g_{\alpha}^{2}e^{-\lambda_{\alpha}t}.
\label{eq:memory_kernel}
\end{equation}
The effective external driving and fluctuating force contain
the contributions of the eliminated internal degrees of
freedom,
\begin{equation}
\begin{aligned}
I_{\mathrm{eff}}(t)
={}&
I_{\phi}(t)
+\sum_{\alpha}g_{\alpha}
\int_0^t ds\,
e^{-\lambda_{\alpha}(t-s)}
b_{\alpha}[I(s)],
\\
\eta_{\mathrm{eff}}(t)
={}&
\eta_{\phi}(t)
+\sum_{\alpha}
g_{\alpha}e^{-\lambda_{\alpha}t}X_{\alpha}(0)
\\
&+\sum_{\alpha}g_{\alpha}
\int_0^t ds\,
e^{-\lambda_{\alpha}(t-s)}
\eta_{\alpha}(s).
\end{aligned}
\label{eq:effective_collective_noise}
\end{equation}
The memory kernel is therefore generated intrinsically by
the internal dynamics of the neural system rather than by
an additional memory storage mechanism.

Introducing the one-sided Laplace transform, the corresponding
irreducible memory self-energy is given by
\begin{equation}
\Sigma(z)
=
\int_0^\infty dt\,e^{-zt}K_{\Sigma}(t)
=
\sum_{\alpha}
\frac{g_{\alpha}^{2}}{z+\lambda_{\alpha}}.
\label{eq:memory_self_energy}
\end{equation}
The retarded memory self-energy is obtained through
$\Sigma_R(\Omega)=\Sigma(0^+-i\Omega)$.
As established in Part I, the reference collective
susceptibility is related to the memory self-energy through
$\chi_0(z)=A_c/[z+r_0-\Sigma(z)]$.
In the stable disordered regime, the linear response to a
source conjugate to the normalized collective coordinate
takes the form
\begin{equation}
\chi_{\mathrm{dis}}(z)
=
\frac{1}{z+r-\Sigma(z)}.
\label{eq:collective_response}
\end{equation}
The static collective instability is therefore determined by
$r-\Sigma(0)=0$, yielding the critical collective interaction
strength
\begin{equation}
J_c
=
\frac{r_0-\Sigma(0)}{A_c}
=
\frac{1}{\chi_0(0)}.
\label{eq:memory_dressed_critical_coupling}
\end{equation}
The microscopic field-theoretic formulation and the projected
memory dynamics thus describe the same collective instability
within the Gaussian reference model.

For a stationary deterministic state in the absence of
external driving, Eq.~(\ref{eq:coupled_dynamics}) gives
$X_{\alpha0}=g_\alpha\phi_0/\lambda_\alpha$.
The stationary collective field consequently satisfies
$[r-\Sigma(0)+u\phi_0^2]\phi_0=0$.
For $J>J_c$, the nonzero collective solution is given by
\begin{equation}
\phi_0^2
=
\frac{\Sigma(0)-r}{u}
=
\frac{A_c(J-J_c)}{u}.
\label{eq:stationary_collective_order}
\end{equation}
The formation of collective order is accompanied by the
self-consistent organization of the internal neural
configuration,
\begin{equation}
\boldsymbol{\mathcal X}_0
=
\phi_0
\sum_{\alpha}
\frac{g_{\alpha}}{\lambda_{\alpha}}
\mathbf{u}_{\alpha}.
\label{eq:stationary_internal_configuration}
\end{equation}
The established collective state is therefore characterized
by both the macroscopic collective field $\phi_0$ and the
associated internal neural configuration
$\boldsymbol{\mathcal X}_0$.

Importantly, collective ordering and temporal persistence constitute distinct physical
aspects of neural organization. As demonstrated in Part I \cite{cft_part1}, collective
ordering is controlled by the static instability of the collective channel, whereas
temporal persistence depends on the infrared organization of the relaxation spectrum
and its projection onto the collective degrees of freedom. Under appropriate spectral
conditions, long-time persistence can arise without approaching the collective ordering
threshold.

The scalar memory kernel, however, does not resolve the structural information associated
with the individual internal eigenvectors. Neither collective ordering nor temporal
persistence alone determines which internal neural structures are manifested within
the collective state. This structural aspect of collective dynamics is the subject
of the following section.

\begin{figure*}[t]
\centering
\paperfigure[scale=0.5, trim=0cm 0.5cm 0cm 0cm]{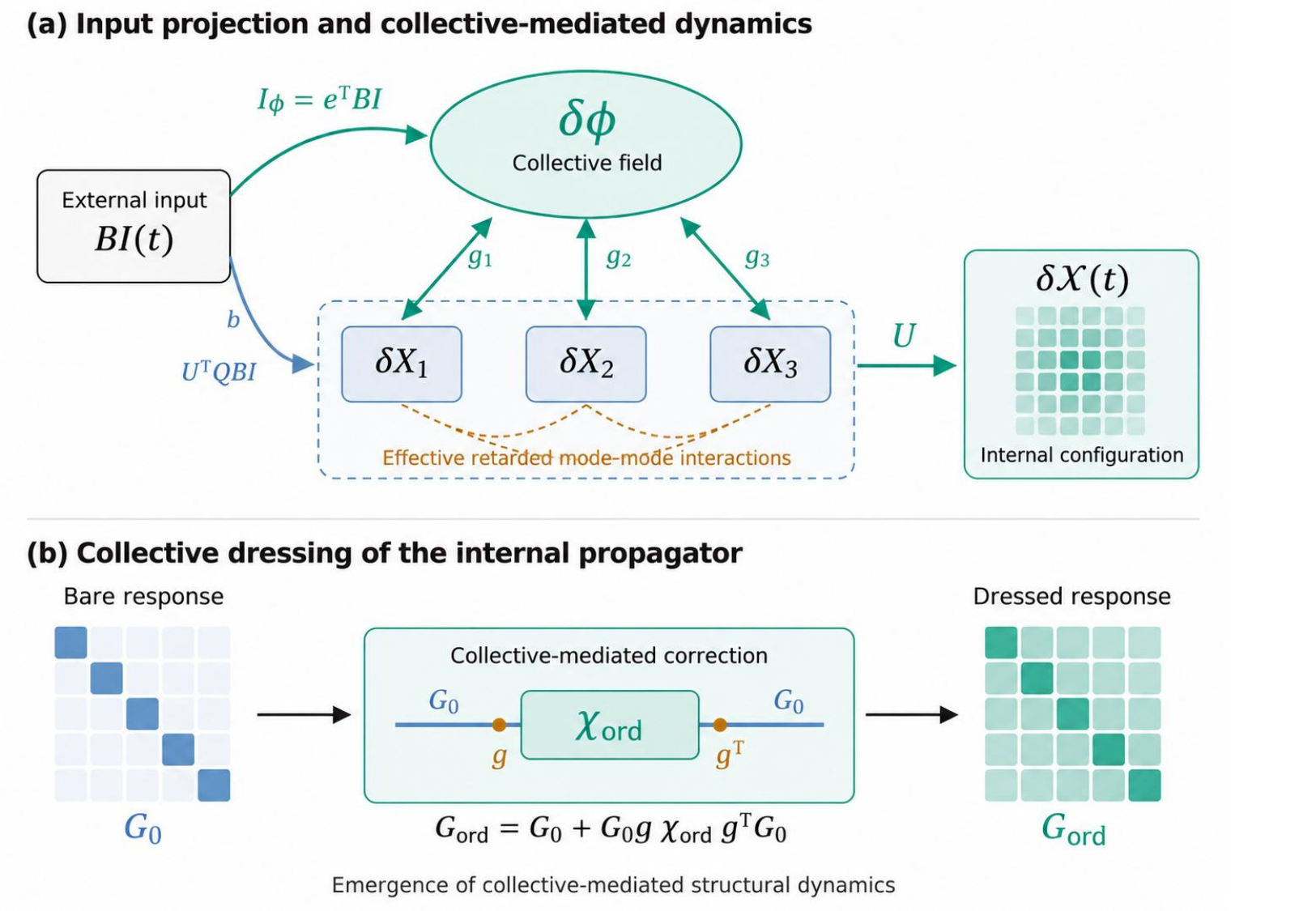}
\caption{Collective-field-mediated dressing and the emergence of
internal structural dynamics. (a) An external input $\mathbf I(t)$
is projected onto the collective coordinate and the internal
relaxation modes. Reciprocal coupling between the collective field
perturbation $\delta\phi$ and the internal modes $\delta X_\alpha$
generates effective retarded mode--mode interactions. The resulting
internal mode amplitudes are mapped back onto the neural configuration
space through the mode-basis matrix $\mathsf U$, yielding the internal
configuration $\delta\boldsymbol{\mathcal X}(t)$.
(b) Collective dressing of the internal propagator. The diagonal
bare propagator $\mathsf G_0$ acquires off-diagonal response components
through collective-field-mediated interactions. The exact resummation
$\mathsf G_{\rm ord}=\mathsf G_0+
\mathsf G_0\mathbf g\chi_{\rm ord}\mathbf g^T\mathsf G_0$
incorporates repeated collective feedback into the dressed internal
propagator. The resulting input-dependent internal configuration
is governed by
$\delta\boldsymbol{\mathcal X}=\mathsf R_{\rm ord}\mathbf I$.
The matrix patterns are schematic representations rather than
numerical data.}
\label{fig:collective_dressing}
\end{figure*}

\section{Theory of Cognitive Manifestation in the Collectively Ordered State}
\label{sec:cognitive_manifestation}

Having established the emergence of collective neural order and its memory-dressed
dynamics, we now develop a theory of structural manifestation within the collectively
ordered state. Whereas the formation of a nonzero collective field characterizes the
macroscopic organization of the neural system, the manifestation of a particular
cognitive structure involves the dynamical excitation and reorganization of its
distributed internal degrees of freedom. To describe this structural aspect of
collective dynamics, we retain the eigenvector structure of the internal relaxation
modes.

While the elimination of internal relaxation modes yields the memory-dressed dynamics
of the macroscopic collective field, the complementary elimination of collective field
perturbations reveals effective retarded interactions among the internal modes.
Through this complementary reduction, we derive the collectively dressed internal
propagator and the structural response equation governing the manifestation of internal
neural configurations. Figure~\ref{fig:collective_dressing}(a) schematically illustrates
the reciprocal dynamics of the collective field and the internal relaxation modes,
while Fig.~\ref{fig:collective_dressing}(b) illustrates the resulting collective
dressing of the internal propagator and its effect on the structural response.

\subsection{Coupled dynamics and structural memory in the ordered state}

We investigate the dynamical response of the stationary collective state established
in Sec.~\ref{sec:collective_origin} to an applied external input. Introducing the
perturbations
\begin{equation}
\begin{aligned}
\phi(t)&=\phi_0+\delta\phi(t),\\
X_{\alpha}(t)&=X_{\alpha0}+\delta X_{\alpha}(t),
\end{aligned}
\label{eq:ordered_state_fluctuations}
\end{equation}
the full neural perturbation is decomposed as
\begin{equation}
\delta\mathbf{x}(t)
=
\mathbf{e}\delta\phi(t)+\delta\boldsymbol{\mathcal X}(t),
\label{eq:full_neural_perturbation}
\end{equation}
with
\begin{equation}
\delta\boldsymbol{\mathcal X}(t)
=
\sum_{\alpha}\delta X_{\alpha}(t)\mathbf{u}_{\alpha}.
\label{eq:sensory_structure_reorganization}
\end{equation}
The quantity $\delta\boldsymbol{\mathcal X}(t)$ resolves the distributed internal neural
configuration complementary to the macroscopic collective coordinate.

Subtracting the stationary equations from the coupled dynamics in
Eq.~(\ref{eq:coupled_dynamics}) and omitting stochastic fluctuations, we obtain
\begin{equation}
\begin{aligned}
\partial_t\delta\phi
={}&-\kappa\delta\phi
-3u\phi_0(\delta\phi)^2-u(\delta\phi)^3\\
&+\sum_{\alpha}g_{\alpha}\delta X_{\alpha}+I_{\phi},\\
\partial_t\delta X_{\alpha}
={}&-\lambda_{\alpha}\delta X_{\alpha}
+g_{\alpha}\delta\phi+b_{\alpha}[I],
\end{aligned}
\label{eq:ordered_nonlinear_dynamics}
\end{equation}
where
\begin{equation}
\kappa=r+3u\phi_0^2=\Sigma(0)+2u\phi_0^2
\label{eq:ordered_restoring_coefficient}
\end{equation}
is the local restoring coefficient of the collective amplitude around the established
ordered state. The external input projections are those defined in
Eq.~(\ref{eq:collective_input_projections}). Both the collective and internal degrees of
freedom can therefore be directly excited by the same external input.

In the following, we focus on the deterministic driven response. The corresponding
stochastic extension follows by retaining the projected fluctuating forces in the coupled
equations. Equation~(\ref{eq:ordered_nonlinear_dynamics}) describes the dynamical
reorganization of an established collective state without requiring the formation of
a new collective field for each external input.

For vanishing initial perturbations, the solution of the internal mode equation in
Eq.~(\ref{eq:ordered_nonlinear_dynamics}) is
\begin{equation}
\begin{aligned}
\delta X_{\alpha}(t)
=\int_0^t ds\,e^{-\lambda_{\alpha}(t-s)}\left[
g_{\alpha}\delta\phi(s)+b_{\alpha}[I(s)]
\right].
\end{aligned}
\label{eq:internal_mode_solution}
\end{equation}
Each internal mode is excited both directly by the external input and indirectly
through its dynamical coupling to the collective field. Its temporal evolution is
governed by the corresponding relaxation rate $\lambda_{\alpha}$.

Substitution into the collective field equation gives
\begin{equation}
\begin{aligned}
\partial_t\delta\phi(t)
={}&-\kappa\delta\phi(t)
-3u\phi_0[\delta\phi(t)]^2
-u[\delta\phi(t)]^3\\
&+\int_0^t ds\,K_{\Sigma}(t-s)\delta\phi(s)
+I_{\mathrm{eff}}(t),
\end{aligned}
\label{eq:ordered_memory_field_equation}
\end{equation}
where the memory kernel $K_{\Sigma}$ and effective input $I_{\mathrm{eff}}$ are defined
in Eqs.~(\ref{eq:memory_kernel}) and (\ref{eq:effective_collective_noise}), respectively.
Equation~(\ref{eq:ordered_memory_field_equation}) describes the nonlinear memory-dressed
dynamics of the collective field around the established ordered state.

The elimination of internal relaxation modes from the collective equation does not
imply the physical disappearance of their internal configurations. The corresponding
internal neural configuration is obtained by retaining the eigenvector structure of
the internal mode solutions,
\begin{equation}
\begin{aligned}
\delta\boldsymbol{\mathcal X}(t)
={}&\sum_{\alpha}\mathbf{u}_{\alpha}
\int_0^t ds\,e^{-\lambda_{\alpha}(t-s)}\\
&\times\left[
g_{\alpha}\delta\phi(s)+b_{\alpha}[I(s)]
\right].
\end{aligned}
\label{eq:structural_manifestation_nonlinear}
\end{equation}
Equations~(\ref{eq:ordered_memory_field_equation}) and
(\ref{eq:structural_manifestation_nonlinear}) provide complementary descriptions of the
same underlying coupled dynamics. The former determines the temporal dynamics of the
macroscopic collective field, whereas the latter resolves the internal neural structures
associated with that dynamics. No linearization of the collective field is required for
this structural reconstruction within the coupled model considered here.

The distinction between temporal memory and structural manifestation can be made explicit
by introducing the internal propagator
\begin{equation}
\begin{aligned}
G_Q(t)
=\Theta(t)e^{-L_Qt}=\Theta(t)\sum_{\alpha}
\mathbf{u}_{\alpha}\mathbf{u}_{\alpha}^{T}
e^{-\lambda_{\alpha}t},
\end{aligned}
\label{eq:internal_structural_propagator}
\end{equation}
where the exponential is understood as an operator restricted to the internal subspace
and embedded in the full neural space. Using the collective--internal coupling vector
$\mathbf{c}_Q$ defined in Eq.~(\ref{eq:collective_internal_coupling}), the scalar memory
kernel can be expressed as
\begin{equation}
K_{\Sigma}(t)=\mathbf{c}_Q^{T}G_Q(t)\mathbf{c}_Q.
\label{eq:scalar_memory_projection}
\end{equation}
In contrast, the vector-valued structural response kernel is given by
\begin{equation}
\begin{aligned}
\boldsymbol{\mathcal K}_W(t)
=G_Q(t)\mathbf{c}_Q=\Theta(t)\sum_{\alpha}
g_{\alpha}\mathbf{u}_{\alpha}e^{-\lambda_{\alpha}t}.
\end{aligned}
\label{eq:structural_response_kernel}
\end{equation}
The two kernels are related through the projection
\begin{equation}
K_{\Sigma}(t)=\mathbf{c}_Q^{T}\boldsymbol{\mathcal K}_W(t).
\label{eq:memory_structure_relation}
\end{equation}

The internal neural response in Eq.~(\ref{eq:structural_manifestation_nonlinear})
can consequently be expressed in operator form as
\begin{equation}
\begin{aligned}
\delta\boldsymbol{\mathcal X}(t)
={}&\int_0^t ds\,G_Q(t-s)QB\mathbf{I}(s)\\
&+\int_0^t ds\,\boldsymbol{\mathcal K}_W(t-s)
\delta\phi(s).
\end{aligned}
\label{eq:direct_collective_structural_response}
\end{equation}
The first term represents the direct excitation of internal neural structures by the
external input, while the second represents their reorganization through collective field
feedback. These two terms do not constitute independent sources of cognitive content.
For vanishing initial perturbations, both are induced by the same external input through
the self-consistent dynamics of the neural system.

The scalar memory kernel retains the temporal effects of the internal relaxation modes
through their weighted relaxation-rate spectrum,
\begin{equation}
\rho_{\Sigma}(\lambda)
=
\sum_{\alpha}g_{\alpha}^{2}
\delta(\lambda-\lambda_{\alpha}),
\end{equation}
such that
\begin{equation}
K_{\Sigma}(t)
=
\Theta(t)\int_0^\infty d\lambda\,
\rho_{\Sigma}(\lambda)e^{-\lambda t}.
\end{equation}
The structural response, however, additionally depends on the internal eigenvectors and
their excitation amplitudes. The scalar memory kernel alone is therefore insufficient to
determine the concrete internal neural configuration.

To formulate the structural response directly in terms of the applied external input,
we now consider the complementary reduction in which the collective field perturbation,
rather than the internal modes, is eliminated in the linear-response regime.

\subsection{Collective-field-mediated interactions between internal modes}

For small perturbations around the established collective state,
Eq.~(\ref{eq:ordered_nonlinear_dynamics}) reduces to
\begin{equation}
\begin{aligned}
\partial_t\delta\phi
&=-\kappa\delta\phi
+\sum_{\alpha}g_{\alpha}\delta X_{\alpha}+I_{\phi},\\
\partial_t\delta X_{\alpha}
&=-\lambda_{\alpha}\delta X_{\alpha}
+g_{\alpha}\delta\phi+b_{\alpha}[I].
\end{aligned}
\label{eq:ordered_linearized_dynamics}
\end{equation}
For a vanishing initial collective field perturbation, the solution of the collective
field equation is
\begin{equation}
\begin{aligned}
\delta\phi(t)
=\int_0^t ds\,e^{-\kappa(t-s)}\left[
\sum_{\beta}g_{\beta}\delta X_{\beta}(s)+I_{\phi}(s)
\right].
\end{aligned}
\label{eq:collective_field_elimination}
\end{equation}
Substituting this solution into the internal mode equations, we obtain
\begin{equation}
\begin{aligned}
\partial_t\delta X_{\alpha}(t)
={}&-\lambda_{\alpha}\delta X_{\alpha}(t)
+b_{\alpha}[I(t)]\\
&+\sum_{\beta}\int_0^t ds\,
V_{\alpha\beta}^{\mathrm{ord}}(t-s)\delta X_{\beta}(s)\\
&+g_{\alpha}\int_0^t ds\,
e^{-\kappa(t-s)}I_{\phi}(s),
\end{aligned}
\label{eq:collective_mediated_mode_dynamics}
\end{equation}
where
\begin{equation}
V_{\alpha\beta}^{\mathrm{ord}}(t)
=
\Theta(t)g_{\alpha}g_{\beta}e^{-\kappa t}.
\label{eq:collective_mediated_interaction_kernel}
\end{equation}
Using the stationary collective state, the interaction kernel can equivalently be
written as
\begin{equation}
V_{\alpha\beta}^{\mathrm{ord}}(t)
=
\Theta(t)g_{\alpha}g_{\beta}
e^{-[\Sigma(0)+2u\phi_0^2]t}.
\end{equation}

Thus, the collective field mediates time-dependent interactions among the internal
relaxation modes. The excitation of one internal mode can influence other modes through
the collective channel, allowing distributed neural structures to reorganize
self-consistently. The collective-field-mediated interaction depends explicitly on the
established order parameter through the restoring coefficient $\kappa$. The structural
response is therefore sensitive not only to the learned internal relaxation spectrum,
but also to the collective state in which the internal modes are excited.

Introducing the one-sided Laplace transform
\begin{equation}
f(z)=\int_0^\infty dt\,e^{-zt}f(t),
\end{equation}
the effective internal mode equation for vanishing initial perturbations becomes
\begin{equation}
\begin{aligned}
\sum_{\beta}
\left[
(z+\lambda_{\alpha})\delta_{\alpha\beta}
-\frac{g_{\alpha}g_{\beta}}{z+\kappa}
\right]\delta X_{\beta}(z)=
b_{\alpha}(z)+\frac{g_{\alpha}}{z+\kappa}I_{\phi}(z).
\end{aligned}
\label{eq:internal_mode_inverse_propagator}
\end{equation}
The collective field perturbation has now been eliminated explicitly, and its dynamical
effects are incorporated into the effective interactions and excitations of the internal
relaxation modes.

\subsection{Collectively dressed internal propagator}

Introducing the internal mode amplitude vector
$\delta\mathbf{X}=(\delta X_1,\delta X_2,\ldots,\delta X_{N-1})^T$
and the coupling vector $\mathbf{g}=(g_1,g_2,\ldots,g_{N-1})^T$,
the internal neural configuration is expressed as
\begin{equation}
\delta\boldsymbol{\mathcal X}
=
\mathsf U\delta\mathbf{X},
\label{eq:structural_mode_reconstruction}
\end{equation}
where $\mathsf U=(\mathbf{u}_1,\mathbf{u}_2,\ldots,\mathbf{u}_{N-1})$
is the internal eigenvector matrix defined in Sec.~\ref{sec:collective_origin},
satisfying $\mathsf U^T\mathsf U=\mathbb{I}_Q$ and
$\mathsf U\mathsf U^T=Q$. Here, $\mathbb{I}_Q$ denotes the identity in the
$(N-1)$-dimensional internal mode space, and
$\Lambda_{\alpha\beta}=\lambda_{\alpha}\delta_{\alpha\beta}$ is the
corresponding relaxation-rate matrix.

The effective internal mode equation (\ref{eq:internal_mode_inverse_propagator})
can then be written in matrix form as
\begin{equation}
\left[
z\mathbb{I}_Q+\Lambda
-\frac{\mathbf{g}\mathbf{g}^{T}}{z+\kappa}
\right]\delta\mathbf{X}(z)
=
\mathbf{b}^{\mathrm{eff}}(z),
\label{eq:structural_effective_dynamics}
\end{equation}
where
\begin{equation}
\mathbf{b}^{\mathrm{eff}}(z)
=
\mathbf{b}(z)+\frac{\mathbf{g}}{z+\kappa}I_{\phi}(z)
\label{eq:structural_effective_excitation}
\end{equation}
is the effective excitation of the internal modes. The bare internal mode propagator
and the collective-field-mediated interaction are respectively defined by
\begin{equation}
G_0(z)=(z\mathbb{I}_Q+\Lambda)^{-1}
\label{eq:bare_internal_mode_propagator}
\end{equation}
and
\begin{equation}
V_{\mathrm{ord}}(z)
=
\frac{\mathbf{g}\mathbf{g}^{T}}{z+\kappa}.
\label{eq:collective_mediated_interaction}
\end{equation}
The collectively dressed internal propagator is therefore given by
\begin{equation}
\mathsf G_{\mathrm{ord}}(z)
=
\left[G_0^{-1}(z)-V_{\mathrm{ord}}(z)\right]^{-1},
\label{eq:dressed_internal_propagator}
\end{equation}
or, equivalently,
\begin{equation}
\mathsf G_{\mathrm{ord}}(z)
=
\left[
z\mathbb{I}_Q+\Lambda
-\frac{\mathbf{g}\mathbf{g}^{T}}{z+r+3u\phi_0^2}
\right]^{-1}.
\label{eq:ordered_internal_propagator}
\end{equation}
The internal relaxation modes thus respond not as independent bare modes, but through
a dressed propagator incorporating their dynamical coupling to the collective field.

Equation~(\ref{eq:dressed_internal_propagator}) satisfies the Dyson equation
\begin{equation}
\mathsf G_{\mathrm{ord}}
=
G_0+G_0V_{\mathrm{ord}}\mathsf G_{\mathrm{ord}}.
\label{eq:structural_dyson_equation}
\end{equation}
Its iterative expansion, in the domain where the series converges, takes the form
\begin{equation}
\begin{aligned}
\mathsf G_{\mathrm{ord}}
=G_0+G_0V_{\mathrm{ord}}G_0+G_0V_{\mathrm{ord}}G_0V_{\mathrm{ord}}G_0+\cdots.
\end{aligned}
\end{equation}
The successive terms describe the bare internal response and its repeated modification
through collective-field-mediated interactions.

The connection to the memory-dressed collective dynamics can be made explicit through
the memory self-energy,
\begin{equation}
\Sigma(z)
=
\mathbf{g}^{T}G_0(z)\mathbf{g}
=
\sum_{\alpha}\frac{g_{\alpha}^{2}}{z+\lambda_{\alpha}}.
\end{equation}
The dressed collective response around the established ordered state is
\begin{equation}
\begin{aligned}
\chi_{\mathrm{ord}}(z)
=\frac{1}{z+\kappa-\Sigma(z)}=\frac{1}{z+2u\phi_0^2+\Sigma(0)-\Sigma(z)}.
\end{aligned}
\label{eq:ordered_collective_response}
\end{equation}
Here, $\chi_{\mathrm{ord}}(z)$ denotes the response of the projected collective
coordinate $\delta\phi$ to its effective driving force. In particular, the static
inverse collective response is
\begin{equation}
\chi_{\mathrm{ord}}^{-1}(0)=2u\phi_0^2>0.
\label{eq:ordered_static_restoring_coefficient}
\end{equation}
This quantity characterizes the static restoring response of the collective amplitude
in the ordered state and should not in general be identified with the smallest
dynamical relaxation rate.

For a finite set of internal modes with $\lambda_{\alpha}>0$, the stability of the
linearized ordered state follows from the positive definiteness of the relaxation matrix
\begin{equation}
\mathcal{M}_{\mathrm{ord}}
=
\begin{pmatrix}
\kappa & -\mathbf{g}^{T}\\
-\mathbf{g} & \Lambda
\end{pmatrix}.
\label{eq:ordered_relaxation_matrix}
\end{equation}
Indeed, its Schur complement with respect to $\Lambda$ is
\begin{equation}
\kappa-\mathbf{g}^{T}\Lambda^{-1}\mathbf{g}
=
\kappa-\Sigma(0)
=
2u\phi_0^2>0.
\end{equation}
Since $\Lambda$ is positive definite, this condition ensures the linear stability of
the established collective state.

Using the rank-one matrix inversion identity, the dressed internal propagator can be
expressed as
\begin{equation}
\begin{aligned}
\mathsf G_{\mathrm{ord}}(z)
=G_0(z)+G_0(z)\mathbf{g}\chi_{\mathrm{ord}}(z)
\mathbf{g}^{T}G_0(z).
\end{aligned}
\label{eq:structural_collective_response_relation}
\end{equation}
This relation explicitly connects the temporal dynamics of the macroscopic collective
field to the structural dynamics of the internal neural degrees of freedom. The same
memory-dressed collective susceptibility that governs the temporal response of the
collective field also enters the dressed internal propagator.

In component form,
\begin{equation}
[\mathsf G_{\mathrm{ord}}(z)]_{\alpha\beta}
=
\frac{\delta_{\alpha\beta}}{z+\lambda_{\alpha}}
+
\frac{g_{\alpha}g_{\beta}\chi_{\mathrm{ord}}(z)}
{(z+\lambda_{\alpha})(z+\lambda_{\beta})}.
\label{eq:dressed_internal_mode_components}
\end{equation}
The off-diagonal components describe the dynamical coupling between distinct internal
modes mediated by the collective field. Consequently, an input that directly excites
one internal mode can induce additional responses in other internal modes through the
collective channel.

\subsection{The cognitive manifestation equation}

The preceding analysis allows us to formulate the manifestation of internal neural
structures entirely in terms of the applied external input, with the effects of
collective organization incorporated into the structural response operator. For
vanishing initial perturbations, the internal mode amplitudes are determined by
\begin{equation}
\delta\mathbf{X}(z)
=
\mathsf G_{\mathrm{ord}}(z)\mathbf{b}^{\mathrm{eff}}(z).
\label{eq:dressed_internal_mode_solution}
\end{equation}
Restoring the internal eigenvector structure gives
\begin{equation}
\begin{aligned}
\delta\boldsymbol{\mathcal X}(z)
&=\mathsf U\mathsf G_{\mathrm{ord}}(z)\mathbf{b}^{\mathrm{eff}}(z)\\
&=\sum_{\alpha,\beta}
\mathbf{u}_{\alpha}
[\mathsf G_{\mathrm{ord}}(z)]_{\alpha\beta}
b_{\beta}^{\mathrm{eff}}(z).
\end{aligned}
\label{eq:dressed_structural_manifestation}
\end{equation}

The external input projections defined in Eq.~(\ref{eq:collective_input_projections})
can be expressed in matrix form as
\begin{equation}
\begin{aligned}
I_{\phi}(z)&=\mathbf{e}^{T}B\mathbf{I}(z),\\
\mathbf{b}(z)&=\mathsf U^{T}QB\mathbf{I}(z).
\end{aligned}
\label{eq:structural_input_projections}
\end{equation}
Consequently, the effective excitation of the internal modes is given by
\begin{equation}
\mathbf{b}^{\mathrm{eff}}(z)
=
\left[
\mathsf U^{T}QB+
\frac{\mathbf{g}\mathbf{e}^{T}B}{z+\kappa}
\right]\mathbf{I}(z).
\end{equation}
The resulting structural manifestation equation takes the compact form
\begin{equation}
\delta\boldsymbol{\mathcal X}(z)
=
\mathsf R_{\mathrm{ord}}(z)\mathbf{I}(z),
\label{eq:cognitive_manifestation}
\end{equation}
where the structural response operator of the collectively ordered neural system is
\begin{equation}
\begin{aligned}
\mathsf R_{\mathrm{ord}}(z)
=\mathsf U\left[
z\mathbb{I}_Q+\Lambda
-\frac{\mathbf{g}\mathbf{g}^{T}}{z+\kappa}
\right]^{-1}\left[
\mathsf U^{T}QB+
\frac{\mathbf{g}\mathbf{e}^{T}B}{z+\kappa}
\right].
\end{aligned}
\label{eq:cognitive_structural_response}
\end{equation}

Equation~(\ref{eq:cognitive_manifestation}) constitutes the central structural
manifestation equation of the present theory. It expresses the manifestation of internal
neural structures as the physical response of an established collective state to external
driving. The structural information is retained in the internal eigenvectors, the temporal
organization depends on the relaxation spectrum and collective dressing, and the effects
of collective order enter through the dressed internal propagator and effective input
coupling. The collective field is therefore not introduced as an additional source of
cognitive content. Instead, its dynamical effects are incorporated into the physical
response of the neural system itself.

In the time domain, the structural manifestation equation becomes
\begin{equation}
\delta\boldsymbol{\mathcal X}(t)
=
\int_0^t ds\,\mathsf R_{\mathrm{ord}}(t-s)\mathbf{I}(s),
\label{eq:cognitive_manifestation_time}
\end{equation}
where $\mathsf R_{\mathrm{ord}}(t)$ denotes the causal structural response kernel
obtained by inverse Laplace transformation. The full neural perturbation additionally
includes the collective component,
\begin{equation}
\delta\mathbf{x}(t)
=
\mathbf{e}\delta\phi(t)+\delta\boldsymbol{\mathcal X}(t).
\end{equation}
The structural manifestation equation therefore resolves the distributed internal
configuration complementary to the macroscopic collective coordinate.

For completeness, the full neural response can also be expressed directly in terms of
the applied input. Defining the effective collective input transfer operator
\begin{equation}
T_I(z)
=
\mathbf{e}^{T}B+
\mathbf{g}^{T}G_0(z)\mathsf U^{T}QB,
\end{equation}
the collective response is
\begin{equation}
\delta\phi(z)
=
\chi_{\mathrm{ord}}(z)T_I(z)\mathbf{I}(z).
\end{equation}
Consequently,
\begin{equation}
\delta\mathbf{x}(z)
=
\left[
\mathbf{e}\chi_{\mathrm{ord}}(z)T_I(z)
+\mathsf R_{\mathrm{ord}}(z)
\right]\mathbf{I}(z).
\label{eq:full_cognitive_response}
\end{equation}
The collective response and the structural response thus constitute complementary
components of the same physical neural dynamics.

\subsection{Collective contribution to structural manifestation}

The dressed internal response provides a quantitative means of isolating the contribution
of collective-field-mediated interactions to the manifestation of internal neural
structures. From Eq.~(\ref{eq:structural_collective_response_relation}), the difference
between the dressed and bare internal propagators is
\begin{equation}
\begin{aligned}
\Delta\mathsf G_{\mathrm{coll}}(z)
&\equiv\mathsf G_{\mathrm{ord}}(z)-G_0(z)\\
&=G_0(z)\mathbf{g}\chi_{\mathrm{ord}}(z)
\mathbf{g}^{T}G_0(z).
\end{aligned}
\label{eq:collective_structural_contribution}
\end{equation}
In component form,
\begin{equation}
[\Delta\mathsf G_{\mathrm{coll}}(z)]_{\alpha\beta}
=
\frac{g_{\alpha}g_{\beta}\chi_{\mathrm{ord}}(z)}
{(z+\lambda_{\alpha})(z+\lambda_{\beta})}.
\label{eq:collective_cross_mode_response}
\end{equation}
In particular, if the applied input directly excites only mode $\beta$ and has no direct
projection onto the collective direction, the induced response of a distinct mode
$\alpha$ is
\begin{equation}
\delta X_{\alpha\leftarrow\beta}(z)
=
\frac{g_{\alpha}g_{\beta}\chi_{\mathrm{ord}}(z)}
{(z+\lambda_{\alpha})(z+\lambda_{\beta})}
b_{\beta}(z),
\label{eq:collective_induced_mode_excitation}
\end{equation}
where $\alpha\neq\beta$. The same memory-dressed collective susceptibility that governs
the temporal dynamics of the macroscopic field therefore controls the collective
contribution to the coupling between concrete internal neural structures.

For a general external input, the bare structural response operator is defined by
\begin{equation}
\mathsf R_0(z)
=
\mathsf U G_0(z)\mathsf U^{T}QB.
\label{eq:bare_structural_response}
\end{equation}
The collectively dressed structural response operator can then be decomposed as
\begin{equation}
\mathsf R_{\mathrm{ord}}(z)
=
\mathsf R_0(z)+\Delta\mathsf R_{\mathrm{coll}}(z),
\label{eq:structural_response_decomposition}
\end{equation}
where
\begin{equation}
\begin{aligned}
\Delta\mathsf R_{\mathrm{coll}}(z)
={}&\mathsf U G_0(z)\mathbf{g}\chi_{\mathrm{ord}}(z)\\
&\times\left[
\mathbf{e}^{T}B+
\mathbf{g}^{T}G_0(z)\mathsf U^{T}QB
\right].
\end{aligned}
\label{eq:collective_structural_response_difference}
\end{equation}
The corresponding collective contribution to the internal neural configuration is
therefore
\begin{equation}
\Delta\boldsymbol{\mathcal X}_{\mathrm{coll}}(z)
=
\Delta\mathsf R_{\mathrm{coll}}(z)\mathbf{I}(z).
\label{eq:collective_structural_response_change}
\end{equation}
These expressions provide a quantitative framework for investigating how collective
dynamics modifies the amplitude, cross-mode organization, and temporal persistence of
particular internal neural structures.

The comparison between the bare and dressed responses isolates the effect of
collective-field-mediated coupling at the level of the response equations. It should
be distinguished from a comparison between the ordered and disordered phases of the
underlying neural system. In the present single-channel model, the collective correction
has rank at most one at each Laplace frequency. Its structural direction can nevertheless
depend on frequency through the internal propagator $G_0(z)$. More general collective
structural interactions may arise from multiple collective channels or nonlinear internal
dynamics.

The preceding analysis establishes three complementary levels of physical description
within the same collective framework: the emergence of collective order, the temporal
dynamics of the memory-dressed collective field, and the structural manifestation of
internal neural configurations. The first is characterized by the stationary collective
amplitude $\phi_0$, the second by the memory self-energy $\Sigma(z)$, and the third by
the structural response operator $\mathsf R_{\mathrm{ord}}(z)$.

The elimination of internal relaxation modes and the elimination of collective field
perturbations reveal complementary aspects of the same coupled dynamics. The former
yields the scalar memory self-energy $\Sigma(z)=\mathbf{g}^{T}G_0(z)\mathbf{g}$,
whereas the latter yields the matrix-valued collective interaction
$V_{\mathrm{ord}}(z)=\mathbf{g}\mathbf{g}^{T}/(z+\kappa)$.
Their physical connection is expressed by the collectively dressed internal propagator
in Eq.~(\ref{eq:structural_collective_response_relation}), through which the
memory-dressed collective dynamics enters directly into the structural response of the
internal neural degrees of freedom.

Within the present physical picture, cognitivity denotes the proposed emergent collective
physical property of the neural system, while cognition denotes its dynamical manifestation
through concrete internal neural configurations. The role of collective organization is
therefore not to supply the detailed structural content of cognition independently of
the learned neural system. Rather, it modifies the physical response through which the
internal neural structures are dynamically manifested.

The resulting theory extends the physical description of collective neural organization
beyond the emergence of order and temporal persistence to the structural manifestation
of cognitive phenomena. In the following section, we investigate how this general
structural response framework can be applied to elementary sensory perception and
subsequently extended toward imagery, memory, associative dynamics, and higher cognitive
phenomena.

\begin{figure}[t]
\centering
\paperfigure[scale=0.5, trim=0.2cm 1.0cm 0cm 0cm]{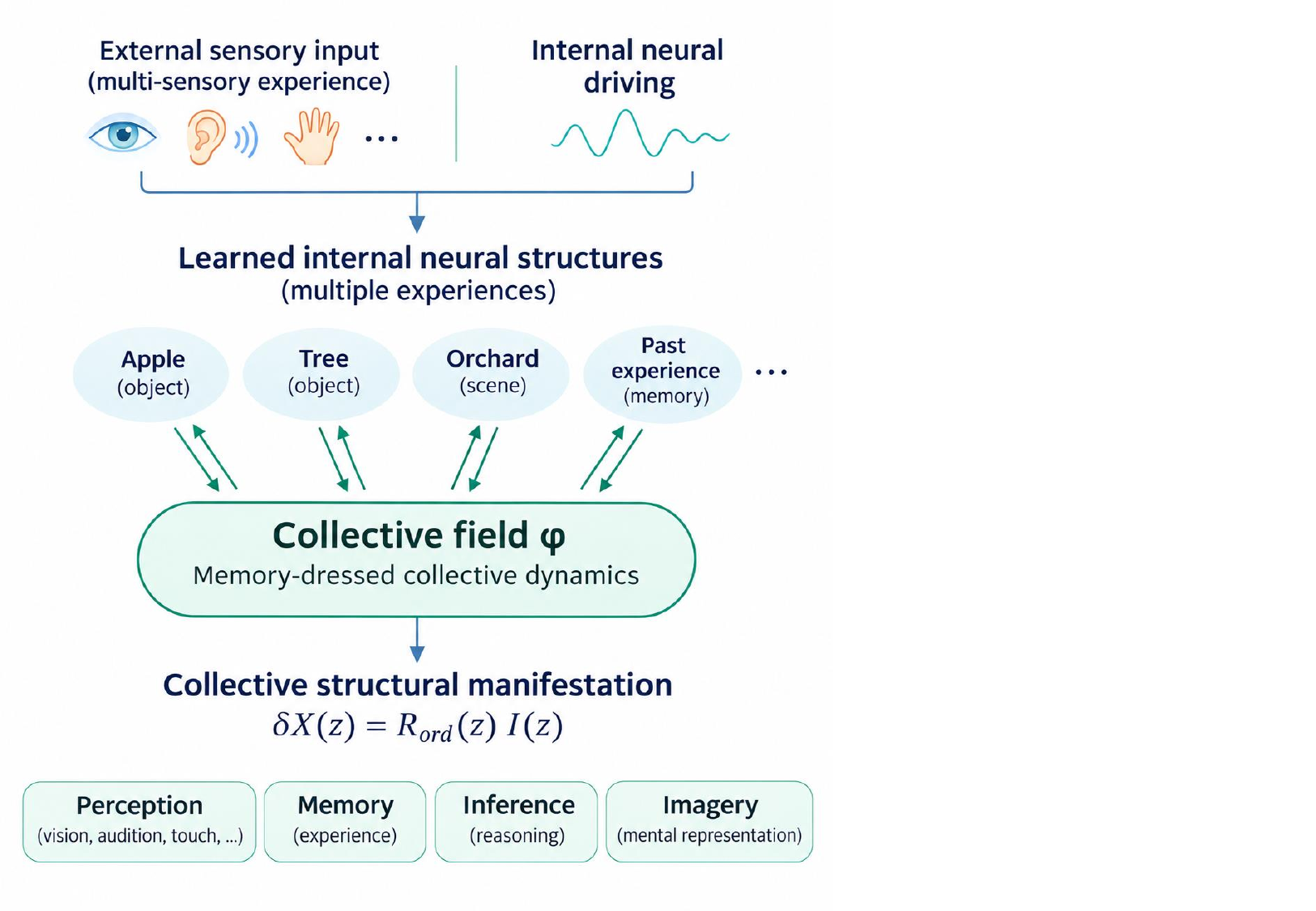}
\caption{Collective structural dynamics underlying cognitive phenomena.
External sensory inputs and internal neural driving excite multiple learned
neural structures reciprocally coupled to the memory-dressed collective
field. This collective dynamics modifies their excitation, interaction,
and temporal persistence, providing a common physical framework for
sensory perception, memory, imagery, and associative dynamics.}
\label{fig:cognitive_phenomena}
\end{figure}

\section{From Sensory Perception to Higher Cognition}
\label{sec:sensory_higher_cognition}

The structural response theory developed in Sec.~\ref{sec:cognitive_manifestation}
provides a common physical framework for investigating the manifestation of learned
neural structures within an established collective state. We now apply this framework
to elementary sensory perception and subsequently extend it to structural persistence,
mental imagery, associative dynamics, and learning. 
Figure~\ref{fig:cognitive_phenomena} schematically illustrates the proposed
physical connection between these cognitive phenomena and the reciprocal
dynamics of the memory-dressed collective field and the learned internal
neural structures.

\subsection{Visual perception and manifestation of learned structures}

We first return to the elementary cognitive phenomenon from which we started: sensory
perception. In biological visual systems, evolution, development, and learning give
rise to organized neural structures associated with spatial orientation, boundaries,
color, motion, shape, and binocular disparity. The capacity to represent visual
structures is therefore intrinsic to the organization of the neural system itself.

Artificial neural networks provide a transparent illustration of this physical
organization. Through learning, a neural network can acquire not only the ability
to extract visual features but also the ability to reconstruct and generate visual
structures from its internal configurations. For a complete eigenbasis, a neural
perturbation can be expressed as
\begin{equation}
\delta\mathbf{x}(t)
=
\sum_{\nu}Y_{\nu}(t)\mathbf{v}_{\nu},
\label{eq:visual_mode_expansion}
\end{equation}
where $\mathbf{v}_{\nu}$ denotes a full-space relaxation eigenvector of the reference
operator $L_0$. The transformation to this complete basis preserves the information
contained in the original neural configuration.

For illustration, consider a trained generative neural network described by
$\mathbf{y}=\mathcal{G}_W(\mathbf{x})$. Its local generative response around the
reference configuration can be expressed as
\begin{equation}
\delta\mathbf{y}
\simeq
D\mathcal{G}_W\,\delta\mathbf{x}
=
\sum_{\nu}Y_{\nu}\mathbf{U}_{\nu},
\label{eq:visual_generation}
\end{equation}
where $\mathbf{U}_{\nu}=D\mathcal{G}_W\,\mathbf{v}_{\nu}$. Thus, the local
representational and generative response of the learned neural network can be
expressed in its dynamical mode representation. This example does not imply the
existence of an additional image generator in the biological brain. Rather, it
illustrates that the capacity to represent and reconstruct visual structures can
be intrinsic to the neural organization itself.

According to the structural manifestation equation (\ref{eq:cognitive_manifestation}),
the internal neural configuration induced by a visual input is determined by
\begin{equation}
\delta\boldsymbol{\mathcal X}_{\mathrm{vis}}(z)
=
\mathsf R_{\mathrm{ord}}(z)\mathbf{I}_{\mathrm{vis}}(z).
\label{eq:visual_manifestation}
\end{equation}
The visual input selectively excites the learned internal neural structures, while
the collective dynamics modifies their response through the collectively dressed
propagator. The collective field does not itself encode the detailed structure of
the visual scene. Instead, the structural information is embedded in the learned
neural organization, and the collective field modifies the physical dynamics through
which that structure is manifested.

To illustrate the structural content of the internal modes, consider a learned
neural configuration $\mathbf{s}_A$ associated with a particular visual object,
such as an apple. For simplicity, suppose that this configuration corresponds to
a normalized eigenmode of the projected internal relaxation operator,
\begin{equation}
\mathbf{u}_A=\frac{\mathbf{s}_A}{\sqrt{N}},
\qquad
\mathbf{s}_A^{T}\mathbf{s}_A=N,
\end{equation}
with $L_Q\mathbf{u}_A=\lambda_A\mathbf{u}_A$. The vector $\mathbf{s}_A$ represents
an idealized learned neural structure rather than a literal image stored at a
particular location in the neural system.

Consider a partial visual input represented in neural coordinates by
\begin{equation}
B\mathbf{I}_{\mathrm{vis}}(t)
=
h_A(t)P_{\mathrm{obs}}(t)\mathbf{s}_A,
\label{eq:partial_visual_input}
\end{equation}
where $P_{\mathrm{obs}}(t)$ denotes an orthogonal projection onto the currently
stimulated components of the learned configuration, and $h_A(t)$ determines the
strength of the applied input. Since $\mathbf{u}_A$ belongs to the internal
subspace, the corresponding mode excitation is
\begin{equation}
\begin{aligned}
b_A(t)
=h_A(t)\mathbf{u}_A^{T}QP_{\mathrm{obs}}(t)\mathbf{s}_A
=\frac{h_A(t)}{\sqrt{N}}
\mathbf{s}_A^{T}P_{\mathrm{obs}}(t)\mathbf{s}_A.
\end{aligned}
\label{eq:partial_visual_overlap}
\end{equation}
The partial visual input therefore excites the learned internal mode through its
overlap with the learned neural configuration. The structural information associated
with the complete configuration is already contained in the eigenvector $\mathbf{u}_A$.

From Eq.~(\ref{eq:dressed_structural_manifestation}), the contribution of this learned
mode to the internal neural response is
\begin{equation}
\delta\boldsymbol{\mathcal X}_A(z)
=
\frac{\mathbf{s}_A}{\sqrt{N}}
\sum_{\beta}
[\mathsf G_{\mathrm{ord}}(z)]_{A\beta}
b_{\beta}^{\mathrm{eff}}(z).
\label{eq:visual_dressed_object_structure}
\end{equation}
Using the collective response derived in the preceding section, this expression can
equivalently be written as
\begin{equation}
\begin{aligned}
\delta\boldsymbol{\mathcal X}_A(z)
={}&\frac{\mathbf{s}_A}{\sqrt{N}(z+\lambda_A)}\\
&\times
\left[
b_A(z)+g_A\chi_{\mathrm{ord}}(z)I_{\mathrm{eff}}(z)
\right],
\end{aligned}
\label{eq:partial_input_structure_manifestation}
\end{equation}
where $I_{\mathrm{eff}}(z)=T_I(z)\mathbf{I}_{\mathrm{vis}}(z)$ is the effective
collective driving defined in the preceding section. This expression separates the
structural content of the learned configuration from its dynamical excitation. The
vector $\mathbf{s}_A$ specifies the learned internal structure, whereas its excitation
amplitude is determined by the input overlaps and the memory-dressed collective
response.

For a stable stationary response to a constant weak visual input, the corresponding
mode contribution becomes
\begin{equation}
\begin{aligned}
\delta\boldsymbol{\mathcal X}_A^{*}
=\frac{\mathbf{s}_A}{\sqrt{N}\lambda_A}\left[
b_A^{*}
+\frac{g_A}{2u\phi_0^2}
\left(
I_{\phi}^{*}
+\sum_{\beta}
\frac{g_{\beta}b_{\beta}^{*}}{\lambda_{\beta}}
\right)
\right].
\end{aligned}
\label{eq:visual_stationary_object_structure}
\end{equation}
The collective contribution can enhance or suppress the activation of a particular
learned structure, depending on the coupling coefficients and input overlaps. The
visual configuration is thus manifested through the response of the learned internal
modes within the established collective state, rather than being generated independently
by the macroscopic collective field.

Within the proposed physical picture, the visual neural configuration is not introduced
as an independent representation to be observed by another internal entity. Its
dynamical manifestation within the collectively organized neural system is proposed
to constitute the neural realization of visual perception.

\subsection{Collective dressing and completion of visual structures}

A transparent illustration of the structural manifestation equation is obtained by
considering a reduced model containing only the collective field and the selected
internal mode $A$. The corresponding linearized dynamics is
\begin{equation}
\begin{aligned}
\partial_t\delta\phi
&=-\kappa\delta\phi+g_A\delta X_A+I_{\phi},\\
\partial_t\delta X_A
&=-\lambda_A\delta X_A+g_A\delta\phi+b_A.
\end{aligned}
\end{equation}
The stationary collective state and the restoring coefficient $\kappa$ are understood
to be determined self-consistently within this reduced model.

The general structural response derived in Sec.~\ref{sec:cognitive_manifestation}
then reduces to
\begin{equation}
\delta\boldsymbol{\mathcal X}_A(z)
=
\frac{\mathbf{s}_A}{\sqrt{N}}
\frac{
b_A(z)+g_AI_{\phi}(z)/(z+\kappa)
}{
z+\lambda_A-g_A^2/(z+\kappa)
}.
\label{eq:single_mode_structural_manifestation}
\end{equation}
For a purely internal excitation, with $I_{\phi}=0$, the structural response takes
the simple form
\begin{equation}
\delta\boldsymbol{\mathcal X}_A(z)
=
\frac{\mathbf{s}_A}{\sqrt{N}}
G_A^{\mathrm{ord}}(z)b_A(z),
\label{eq:visual_object_manifestation}
\end{equation}
where the dressed single-mode response function is
\begin{equation}
G_A^{\mathrm{ord}}(z)
=
\frac{1}{z+\lambda_A-g_A^2/(z+\kappa)}.
\label{eq:single_mode_dressed_response}
\end{equation}
Its static value is
\begin{equation}
G_A^{\mathrm{ord}}(0)
=
\frac{1}{\lambda_A-g_A^2/\kappa}.
\end{equation}
For $\kappa>0$, $\lambda_A>0$, and $\kappa\lambda_A>g_A^2$, the reduced dynamics
is stable. For nonzero coupling, the collective interaction enhances the static
response to direct mode excitation relative to the bare response
$G_A^0(0)=1/\lambda_A$.

The dynamical relaxation rates are determined by the poles of the dressed response
function, satisfying $(z+\lambda_A)(z+\kappa)-g_A^2=0$. The resulting coupled
relaxation rates are
\begin{equation}
\gamma_{\pm}
=
\frac{
\kappa+\lambda_A
\pm\sqrt{(\kappa-\lambda_A)^2+4g_A^2}
}{2}.
\label{eq:single_mode_dressed_relaxation_rates}
\end{equation}
For nonzero coupling, the smaller relaxation rate satisfies
$\gamma_-<\min(\kappa,\lambda_A)$. The causal time-domain response is
\begin{equation}
G_A^{\mathrm{ord}}(t)
=
\Theta(t)
\left[
C_-e^{-\gamma_-t}+C_+e^{-\gamma_+t}
\right],
\label{eq:single_mode_time_response}
\end{equation}
where
\begin{equation}
C_-=\frac{\kappa-\gamma_-}{\gamma_+-\gamma_-},
\qquad
C_+=\frac{\gamma_+-\kappa}{\gamma_+-\gamma_-}.
\end{equation}
The collective coupling therefore modifies both the amplitude and temporal persistence
of the learned structural response.

Writing the mode contribution in the time domain as
\begin{equation}
\delta\boldsymbol{\mathcal X}_A(t)
=
A_A(t)\mathbf{s}_A,
\label{eq:visual_structure_amplitude}
\end{equation}
its dynamical amplitude for a purely internal excitation and vanishing initial
perturbations is
\begin{equation}
A_A(t)
=
\frac{1}{\sqrt{N}}
\int_0^t ds\,G_A^{\mathrm{ord}}(t-s)b_A(s).
\end{equation}
The partial visual input determines the excitation amplitude through its overlap
with the learned neural structure, while the complete structure $\mathbf{s}_A$
appears in the resulting mode contribution.

Defining the complementary projection
$P_{\mathrm{miss}}(t)=\mathbb{I}-P_{\mathrm{obs}}(t)$, the applied partial input
satisfies $P_{\mathrm{miss}}(t)B\mathbf{I}_{\mathrm{vis}}(t)=0$. Nevertheless, the
corresponding component of the internal mode contribution is
\begin{equation}
P_{\mathrm{miss}}(t)\delta\boldsymbol{\mathcal X}_A(t)
=
A_A(t)P_{\mathrm{miss}}(t)\mathbf{s}_A,
\label{eq:unobserved_structure_manifestation}
\end{equation}
which can be nonzero. This result illustrates how a learned internal mode can
contribute to neural configurations extending beyond the components directly
stimulated by the sensory input.

Successful reconstruction of the complete sensory structure depends, however, on the
combined response of all excited internal modes. The manifestation of a single learned
mode does not by itself establish complete object reconstruction. Moreover, structural
completion can occur through the learned neural organization in the absence of collective
field feedback. The distinctive contribution of collective dynamics is encoded in the
difference between the bare and collectively dressed structural responses.

In a general learned neural system, a visual object is expected to involve a distributed
configuration of multiple internal modes. Its selective manifestation is then determined
by their input overlaps, relaxation properties, and collective interactions through
the full structural response operator $\mathsf R_{\mathrm{ord}}$.

\subsection{Structural persistence and internally driven imagery}

The structural manifestation equation derived in the preceding sections describes
the driven response for vanishing initial perturbations. Cognitive dynamics, however,
also involves the persistence of previously excited internal structures and the
reactivation of learned structures in the absence of the corresponding immediate
sensory stimulus. These phenomena can be investigated within the same structural
response framework by retaining the initial dynamical state and allowing for
internally generated neural driving.

To investigate structural persistence, we retain the initial perturbations
$\delta\phi(0)=\delta\phi_i$ and $\delta\mathbf{X}(0)=\delta\mathbf{X}_i$.
The Laplace-transformed coupled dynamics becomes
\begin{equation}
\begin{aligned}
(z+\kappa)\delta\phi(z)
&=\mathbf{g}^{T}\delta\mathbf{X}(z)
+I_{\phi}(z)+\delta\phi_i,\\
(z\mathbb{I}_Q+\Lambda)\delta\mathbf{X}(z)
&=\mathbf{g}\delta\phi(z)
+\mathbf{b}(z)+\delta\mathbf{X}_i.
\end{aligned}
\label{eq:initial_condition_coupled_dynamics}
\end{equation}
Eliminating the collective field perturbation and restoring the internal eigenvector
structure, we obtain the generalized structural manifestation equation
\begin{equation}
\begin{aligned}
\delta\boldsymbol{\mathcal X}(z)
={}&\mathsf R_{\mathrm{ord}}(z)\mathbf{I}(z)\\
&+\mathsf U\mathsf G_{\mathrm{ord}}(z)
\left[
\delta\mathbf{X}_i+
\frac{\mathbf{g}\delta\phi_i}{z+\kappa}
\right].
\end{aligned}
\label{eq:generalized_cognitive_manifestation}
\end{equation}
The first term describes the manifestation of internal structures driven by the
current external input, whereas the second describes the subsequent dynamics of
previously established neural configurations. Both contributions are governed by
the same collectively dressed internal propagator. Thus, the structural response
to a new sensory input generally develops in the presence of internal configurations
established by preceding neural activity.

In the absence of further driving, $\mathbf{I}(t)=0$, the internal structural
dynamics is determined by
\begin{equation}
\delta\boldsymbol{\mathcal X}_{\mathrm{init}}(z)
=
\mathsf U\mathsf G_{\mathrm{ord}}(z)
\left[
\delta\mathbf{X}_i+
\frac{\mathbf{g}\delta\phi_i}{z+\kappa}
\right].
\label{eq:autonomous_structural_dynamics}
\end{equation}
The two contributions inside the brackets originate from the previously excited
internal modes and the residual collective field perturbation, respectively.
Although the applied input has been removed, reciprocal dynamical coupling between
these degrees of freedom continues to modify the subsequent relaxation of the
internal neural configuration.

The same process can be expressed directly in the time domain using the scalar
memory kernel $K_{\Sigma}(t)$ and the vector-valued structural memory kernel
$\boldsymbol{\mathcal K}_W(t)$ derived in Sec.~III. Solving the internal mode
equations with nonvanishing initial perturbations gives
\begin{equation}
\begin{aligned}
\delta\boldsymbol{\mathcal X}_{\mathrm{init}}(t)
={}&\mathsf U e^{-\Lambda t}\delta\mathbf{X}_i\\
&+\int_0^t ds\,
\boldsymbol{\mathcal K}_W(t-s)\delta\phi(s),
\\[4pt]
\partial_t\delta\phi(t)
={}&-\kappa\delta\phi(t)
+\mathbf{g}^{T}e^{-\Lambda t}\delta\mathbf{X}_i\\
&+\int_0^t ds\,K_{\Sigma}(t-s)\delta\phi(s),
\end{aligned}
\label{eq:autonomous_memory_dynamics}
\end{equation}
with $\delta\phi(0)=\delta\phi_i$. The initially excited internal modes act as a
temporally evolving source for the collective field, which in turn contributes
to the subsequent excitation of the internal modes through the vector memory
kernel. Structural persistence is consequently governed by the reciprocal dynamics
of the collective field and the internal neural configurations, rather than by
the independent relaxation of the initially excited modes alone.

Equivalently, introducing the full mode-space perturbation
$\delta\mathbf{Y}=(\delta\phi,\delta\mathbf{X}^{T})^{T}$, the autonomous dynamics
can be expressed as
\begin{equation}
\delta\mathbf{Y}(t)
=
e^{-\mathcal{M}_{\mathrm{ord}}t}\delta\mathbf{Y}(0)
=
\sum_n a_n e^{-\gamma_n t}\mathbf{w}_n,
\label{eq:autonomous_collective_propagation}
\end{equation}
where $\mathcal{M}_{\mathrm{ord}}$ is defined in
Eq.~(\ref{eq:ordered_relaxation_matrix}). For the symmetric relaxational model
considered here, the eigenmodes satisfying
$\mathcal{M}_{\mathrm{ord}}\mathbf{w}_n=\gamma_n\mathbf{w}_n$
form an orthonormal basis, and their excitation amplitudes are given by
$a_n=\mathbf{w}_n^{T}\delta\mathbf{Y}(0)$.

To resolve the internal neural structure associated with each dressed relaxation
mode, we decompose its eigenvector as
$\mathbf{w}_n=(p_n,\mathbf{q}_n^{T})^{T}$, where $p_n$ is the collective component
and $\mathbf{q}_n$ is the corresponding internal mode-space vector. Defining
$\boldsymbol{\psi}_n=\mathsf U\mathbf{q}_n$, the collective field perturbation
and the internal neural configuration can be reconstructed as
\begin{equation}
\begin{aligned}
\delta\phi(t)
&=\sum_n a_n p_n e^{-\gamma_n t},\\
\delta\boldsymbol{\mathcal X}(t)
&=\sum_n a_n e^{-\gamma_n t}\boldsymbol{\psi}_n.
\end{aligned}
\label{eq:dressed_mode_structural_reconstruction}
\end{equation}
The full neural perturbation is consequently given by
$\delta\mathbf{x}(t)=\sum_n a_n e^{-\gamma_n t}
(p_n\mathbf{e}+\boldsymbol{\psi}_n)$.
Thus, the dressed relaxation modes characterize not only the temporal relaxation
of the collectively ordered system but also the distributed neural configurations
associated with that relaxation. In particular, a slow dressed mode can carry
a nontrivial internal neural structure through its internal component
$\boldsymbol{\psi}_n$.

For a normalized internal structural direction $\mathbf{s}$ satisfying
$\mathbf{s}^{T}\mathbf{s}=1$ and $Q\mathbf{s}=\mathbf{s}$, we define the structural
observable $C_{\mathbf{s}}(t)=\mathbf{s}^{T}\delta\boldsymbol{\mathcal X}(t)$.
Substituting Eq.~(\ref{eq:dressed_mode_structural_reconstruction}) into this
expression yields
\begin{equation}
\begin{aligned}
C_{\mathbf{s}}(t)
&=\sum_n A_{\mathbf{s}n}e^{-\gamma_n t},\\
A_{\mathbf{s}n}
&=
\left[\mathbf{w}_n^{T}\delta\mathbf{Y}(0)\right]
\left[\mathbf{s}^{T}\boldsymbol{\psi}_n\right].
\end{aligned}
\label{eq:structural_persistence_observable}
\end{equation}
The persistence of a particular internal structure is therefore determined by
three related quantities: the dressed relaxation rates $\gamma_n$, the excitation
overlaps of the initial neural configuration with the dressed modes, and the
structural overlaps of those modes with the selected internal structure.

The existence of slow collective relaxation modes alone does not guarantee the
long-time persistence of every learned structure. Even within the same neural
system, different internal configurations can exhibit substantially different
relaxation dynamics because their excitation and structural overlaps with the
slow dressed modes are different. The temporal persistence of a particular
cognitive structure is thus a structure-dependent dynamical property of the
collectively organized neural system.

For a response with nonzero initial structural amplitude and a well-defined
normalized relaxation profile, its integrated structural persistence time can
be characterized by
\begin{equation}
\tau_{\mathbf{s}}
=
\frac{\displaystyle\int_0^\infty dt\,C_{\mathbf{s}}(t)}
{C_{\mathbf{s}}(0)}
=
\frac{\displaystyle\sum_n A_{\mathbf{s}n}/\gamma_n}
{\displaystyle\sum_n A_{\mathbf{s}n}}.
\label{eq:integrated_structural_persistence}
\end{equation}
This quantity extends the temporal persistence measures investigated in Part I
\cite{cft_part1} to concrete internal neural configurations. For responses with
sign-changing spectral contributions, it represents a signed integrated response
rather than a unique positive relaxation time.

For a stable finite-dimensional ordered state, all dressed relaxation rates are
positive, and the perturbations ultimately decay in the absence of further driving.
The present linearized theory therefore describes transient structural persistence
rather than permanent storage of a dynamical configuration. The relaxation of a
manifested internal structure does not, however, imply the loss of the learned
neural organization that supports that structure. The structural information
remains embedded in the learned interactions and their associated eigenvector
organization, allowing a previously manifested configuration to be reactivated
through an appropriate neural excitation.

\begin{figure}[t]
\centering
\paperfigure[scale=0.53, trim=-1.2cm 4.2cm 0cm 0cm]{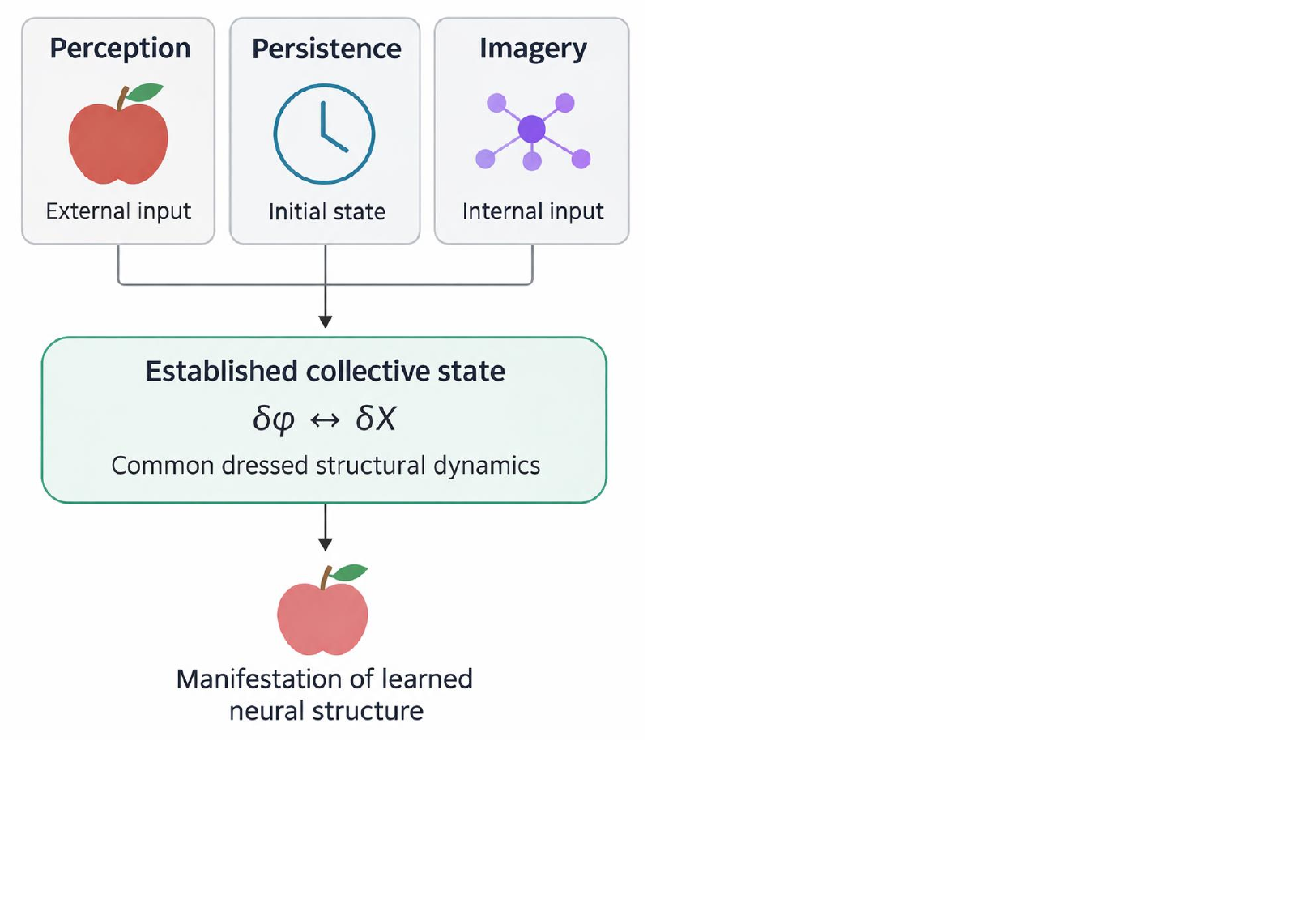}
\caption{Common collective structural dynamics underlying perception,
structural persistence, and imagery. External sensory input, a previously
excited neural state, and internally generated input lead to the manifestation
of learned neural structures through the reciprocal dynamics of the collective
field $\delta\phi$ and the internal modes $\delta\mathbf{X}$.}
\label{fig:perception_persistence_imagery}
\end{figure}

Neural systems can manifest learned internal structures not only through external
sensory stimulation but also through driving from other neural subsystems. Memory
reactivation and mental imagery provide representative examples, in which a
previously experienced structure may be internally reactivated without the
corresponding object being present in the external environment.
Figure~\ref{fig:perception_persistence_imagery} schematically illustrates the
relationship between externally driven perception, structural persistence, and
internally driven imagery within the established collective state.

To investigate these processes, we introduce the effective driving
$\mathbf{F}(t)=B_{\mathrm{ext}}\mathbf{I}_{\mathrm{ext}}(t)
+B_{\mathrm{int}}\mathbf{I}_{\mathrm{int}}(t)$, where
$\mathbf{I}_{\mathrm{ext}}$ denotes external sensory input and
$\mathbf{I}_{\mathrm{int}}$ denotes internally generated neural driving.
The coupling operators $B_{\mathrm{ext}}$ and $B_{\mathrm{int}}$ describe the
different pathways through which these excitations act on the neural system.
The generalized structural response then becomes
\begin{equation}
\begin{aligned}
\delta\boldsymbol{\mathcal X}(z)
={}&\mathsf R_{\mathrm{ord}}^{\mathrm{ext}}(z)
\mathbf{I}_{\mathrm{ext}}(z)\\
&+\mathsf R_{\mathrm{ord}}^{\mathrm{int}}(z)
\mathbf{I}_{\mathrm{int}}(z)
+\delta\boldsymbol{\mathcal X}_{\mathrm{init}}(z),
\end{aligned}
\label{eq:internal_external_manifestation}
\end{equation}
where the two response operators are obtained from
Eq.~(\ref{eq:cognitive_structural_response}) by replacing the input coupling
operator $B$ with $B_{\mathrm{ext}}$ and $B_{\mathrm{int}}$, respectively.
The initial-state contribution is given by
Eq.~(\ref{eq:autonomous_structural_dynamics}).

In the absence of external sensory input, the internally driven structural response
is consequently
$\delta\boldsymbol{\mathcal X}_{\mathrm{int}}(z)
=\mathsf R_{\mathrm{ord}}^{\mathrm{int}}(z)\mathbf{I}_{\mathrm{int}}(z)
+\delta\boldsymbol{\mathcal X}_{\mathrm{init}}(z)$.
The first term describes the reactivation of learned internal structures by
internally generated neural driving, while the second describes the persistence
of previously excited configurations. In the linear-response regime, these
processes can coexist and contribute to the same evolving internal neural
configuration.

To examine the structural mechanism of memory reactivation more explicitly,
consider vanishing initial perturbations and a learned visual structure
$\mathbf{s}_A$ associated, for simplicity, with an internal eigenmode
$\mathbf{u}_A=\mathbf{s}_A/\sqrt{N}$, as introduced in the preceding sections.
The internal driving is projected onto the collective coordinate and the internal
relaxation modes according to
$I_{\phi}^{\mathrm{int}}(z)=\mathbf{e}^{T}B_{\mathrm{int}}\mathbf{I}_{\mathrm{int}}(z)$
and
$b_{\alpha}^{\mathrm{int}}(z)
=\mathbf{u}_{\alpha}^{T}B_{\mathrm{int}}\mathbf{I}_{\mathrm{int}}(z)$.

The resulting collective field response is
$\delta\phi_{\mathrm{int}}(z)=\chi_{\mathrm{ord}}(z)I_{\mathrm{eff}}^{\mathrm{int}}(z)$,
where the effective internal driving is given by
$I_{\mathrm{eff}}^{\mathrm{int}}(z)=I_{\phi}^{\mathrm{int}}(z)
+\sum_{\beta}g_{\beta}b_{\beta}^{\mathrm{int}}(z)/(z+\lambda_{\beta})$.
The collective field is therefore excited not only through the direct collective
projection of the internally generated input but also through the feedback of
the excited internal relaxation modes.

The corresponding manifestation of the learned structure $\mathbf{s}_A$ is
obtained from the internal mode equation as
\begin{equation}
\begin{aligned}
\delta\boldsymbol{\mathcal X}_A^{\mathrm{int}}(z)
={}&\frac{\mathbf{s}_A}{\sqrt{N}(z+\lambda_A)}
\big[
b_A^{\mathrm{int}}(z)\\
&\qquad
+g_A\chi_{\mathrm{ord}}(z)I_{\mathrm{eff}}^{\mathrm{int}}(z)
\big].
\end{aligned}
\label{eq:internal_memory_reactivation}
\end{equation}
The first contribution represents the direct reactivation of the learned structure
through its overlap with the internal driving. The second represents the collective
contribution to memory reactivation, incorporating the reciprocal dynamics between
the collective field and the internal relaxation modes.

More explicitly, the collective contribution to the reactivated mode amplitude
can be written as
\begin{equation}
\begin{aligned}
\Delta X_A^{\mathrm{coll,int}}(z)
={}&
\frac{g_A\chi_{\mathrm{ord}}(z)}
{z+\lambda_A}I_{\phi}^{\mathrm{int}}(z)\\
&+\sum_{\beta}
\frac{g_Ag_{\beta}\chi_{\mathrm{ord}}(z)}
{(z+\lambda_A)(z+\lambda_{\beta})}
b_{\beta}^{\mathrm{int}}(z).
\end{aligned}
\label{eq:collective_memory_reactivation}
\end{equation}
This expression reveals that a learned internal structure can be reactivated not
only by an internal excitation directly overlapping with that structure but also
through the collective-field-mediated contributions of other excited internal
modes. In particular, even when $b_A^{\mathrm{int}}(z)=0$, the learned mode $A$
can be excited through the collective channel, provided that its collective
coupling and the effective internal driving are nonzero.

The internal excitation therefore need not contain the complete spatial
configuration of the remembered object. A partial internal cue can excite a subset
of the learned internal modes, whose subsequent reciprocal dynamics with the
collective field can contribute to the reactivation of a more extended learned
configuration. The structural content of the remembered object originates from
the learned neural organization, whereas its dynamical reactivation is governed
by the collectively dressed structural response.

For general distributed learned structures involving multiple internal modes,
the complete reactivated configuration is governed by the full structural response
operator $\mathsf R_{\mathrm{ord}}^{\mathrm{int}}$. The collective contribution
may enhance, suppress, or redistribute the excitation of individual structures
depending on their mode overlaps and collective couplings. Memory reactivation
is therefore a dynamical response of the learned neural organization, rather
than the independent generation of a remembered object by the macroscopic
collective field.

The distinction between externally driven perception, structural persistence,
memory reactivation, and internally driven imagery can thus be formulated in terms
of the origin of the excitation and the subsequent structural dynamics. Within
the proposed physical picture, these phenomena involve the manifestation of
internal neural configurations within the same collectively organized neural
system. The learned neural organization provides the structural content, while
the collectively dressed dynamics governs its excitation, interaction, and
temporal persistence.

The present formulation describes the physical response through which a learned
internal structure can be reactivated by internally generated neural driving.
A complete theory of spontaneous memory recall and imagery must additionally
determine how such internal driving is generated and selectively organized by
the coupled dynamics of the neural subsystems themselves. The possibility of
reactivating one learned structure through the excitation of other internal
structures naturally leads to the associative dynamics investigated in the
following subsection.

\subsection{Associative dynamics and higher cognition}

Higher cognitive processes generally involve the coordinated excitation, interaction,
and temporal reorganization of multiple learned internal structures rather than the
activation of a single sensory configuration. Whereas the preceding sections addressed
the manifestation, persistence, and reactivation of individual learned structures,
we now investigate how the excitation of one internal neural structure influences
the manifestation of other learned structures within the established collective state.

Consider a set of normalized learned internal structures
$\{\mathbf{s}_A,\mathbf{s}_B,\ldots\}$ belonging to the internal subspace, which
need not individually coincide with eigenmodes of the internal relaxation operator.
Each structure can be expanded in the internal eigenbasis as
\begin{equation}
\mathbf{s}_A
=
\sum_{\alpha}s_{A\alpha}\mathbf{u}_{\alpha},
\qquad
s_{A\alpha}=\mathbf{u}_{\alpha}^{T}\mathbf{s}_A.
\label{eq:learned_structure_expansion}
\end{equation}
Different learned structures may therefore share common internal relaxation modes
while possessing distinct spatial configurations and dynamical properties. The
normalization condition $\mathbf{s}_A^{T}\mathbf{s}_A=1$ implies
$\sum_{\alpha}s_{A\alpha}^{2}=1$, but different learned structures need not be
mutually orthogonal.

The structural activation associated with $\mathbf{s}_A$ is characterized by
\begin{equation}
q_A(t)
=
\mathbf{s}_A^{T}\delta\boldsymbol{\mathcal X}(t)
=
\sum_{\alpha}s_{A\alpha}\delta X_{\alpha}(t).
\label{eq:structural_activation}
\end{equation}
Thus, the manifestation of a learned structure generally involves the combined
excitation of multiple internal relaxation modes rather than the activation of
a single dynamical degree of freedom.

To investigate the dynamical relationship between two learned structures, consider
an idealized internal driving along $\mathbf{s}_B$, satisfying
$Q\mathbf{F}(t)=\mathbf{s}_B h_B(t)$ and $\mathbf{e}^{T}\mathbf{F}(t)=0$.
The corresponding internal mode driving is given by
$b_{\beta}(t)=s_{B\beta}h_B(t)$. For vanishing initial perturbations, the
structural activation of $\mathbf{s}_A$ becomes
\begin{equation}
q_A(z)=\mathcal{T}_{AB}(z)h_B(z),
\label{eq:associative_structural_response}
\end{equation}
where the associative response function is
\begin{equation}
\mathcal{T}_{AB}(z)
=
\mathbf{s}_A^{T}
\mathsf U\mathsf G_{\mathrm{ord}}(z)\mathsf U^{T}
\mathbf{s}_B.
\label{eq:associative_response_operator}
\end{equation}
This response function measures the dynamical activation of one learned internal
structure induced by driving along another learned structural direction. Although
the applied driving has no direct projection onto the collective coordinate, the
excited internal modes can generate a collective field perturbation through their
reciprocal coupling to the collective channel.

Using the collective contribution to the internal propagator derived in
Eq.~(\ref{eq:collective_structural_contribution}), the associative response can
be decomposed as
$\mathcal{T}_{AB}(z)=\mathcal{T}_{AB}^{0}(z)
+\Delta\mathcal{T}_{AB}^{\mathrm{coll}}(z)$.
The bare structural response is
\begin{equation}
\begin{aligned}
\mathcal{T}_{AB}^{0}(z)
=
\mathbf{s}_A^{T}\mathsf U G_0(z)\mathsf U^{T}\mathbf{s}_B
=
\sum_{\alpha}
\frac{s_{A\alpha}s_{B\alpha}}{z+\lambda_{\alpha}}.
\end{aligned}
\label{eq:bare_associative_response}
\end{equation}
The bare response already contains the associative properties arising from the
learned internal organization. Even mutually orthogonal learned structures may
exhibit a nonvanishing dynamical cross-response when their constituent relaxation
modes possess different relaxation rates. Structural orthogonality does not,
in general, imply dynamical independence.

The additional collective contribution is given by
\begin{equation}
\begin{aligned}
\Delta\mathcal{T}_{AB}^{\mathrm{coll}}(z)
=
\left[
\mathbf{s}_A^{T}\mathsf U G_0(z)\mathbf{g}
\right]
\chi_{\mathrm{ord}}(z)
\left[
\mathbf{g}^{T}G_0(z)\mathsf U^{T}\mathbf{s}_B
\right].
\end{aligned}
\label{eq:collective_associative_response}
\end{equation}
Introducing the projection of the vector-valued structural memory kernel onto
a learned structural direction,
\begin{equation}
\begin{aligned}
k_A(z)
\equiv
\mathbf{s}_A^{T}\boldsymbol{\mathcal K}_W(z)
=
\sum_{\alpha}
\frac{s_{A\alpha}g_{\alpha}}{z+\lambda_{\alpha}},
\end{aligned}
\label{eq:projected_structural_memory}
\end{equation}
the collective associative response takes the factorized form
\begin{equation}
\Delta\mathcal{T}_{AB}^{\mathrm{coll}}(z)
=
k_A(z)\chi_{\mathrm{ord}}(z)k_B(z).
\label{eq:factorized_associative_response}
\end{equation}
This expression directly connects associative structural dynamics to the
memory-dressed collective field and the vector-valued structural memory kernel
derived in Sec.~III.

The factor $k_B(z)$ describes the transfer of the excitation associated with
structure $\mathbf{s}_B$ into the collective channel. The resulting collective
field perturbation evolves according to the memory-dressed susceptibility
$\chi_{\mathrm{ord}}(z)$ and is transferred back into the internal neural
configuration through $k_A(z)$. The collective field thereby provides a common
dynamical pathway through which different learned structures can interact.

In the time domain, the collective associative response is consequently given by
the successive convolution
\begin{equation}
\begin{aligned}
\Delta\mathcal{T}_{AB}^{\mathrm{coll}}(t)
=
\int_0^t ds\int_0^s du\,
k_A(t-s)\chi_{\mathrm{ord}}(s-u)k_B(u),
\end{aligned}
\label{eq:temporal_associative_response}
\end{equation}
where
$k_A(t)=\Theta(t)\sum_{\alpha}s_{A\alpha}g_{\alpha}
e^{-\lambda_{\alpha}t}$.
The collective contribution to associative dynamics is therefore intrinsically
retarded and depends on the temporal organization of both the collective field
and the internal relaxation modes.

For two distinct internal eigenmodes, $\mathbf{s}_A=\mathbf{u}_A$ and
$\mathbf{s}_B=\mathbf{u}_B$, the bare cross-mode response vanishes, and the
collective contribution reduces to
\begin{equation}
\Delta\mathcal{T}_{AB}^{\mathrm{coll}}(z)
=
\frac{
g_Ag_B\chi_{\mathrm{ord}}(z)
}{
(z+\lambda_A)(z+\lambda_B)
},
\qquad A\neq B.
\label{eq:associative_mode_coupling}
\end{equation}
This is the cross-mode response obtained in the preceding sections, now interpreted
as the dynamical coupling between two elementary learned structures. Even in the
absence of direct coupling between the bare internal eigenmodes, the excitation
of one mode can induce the manifestation of another through the collective field.

For general distributed structures, the collective contribution can enhance,
suppress, or otherwise modify the associative responses already present in the
learned internal organization. In particular, the static collective contribution
is given by
\begin{equation}
\begin{aligned}
\Delta\mathcal{T}_{AB}^{\mathrm{coll}}(0)
=
\frac{1}{2u\phi_0^2}
\left(
\sum_{\alpha}
\frac{s_{A\alpha}g_{\alpha}}{\lambda_{\alpha}}
\right)
\left(
\sum_{\beta}
\frac{s_{B\beta}g_{\beta}}{\lambda_{\beta}}
\right).
\end{aligned}
\label{eq:static_collective_association}
\end{equation}
The inverse relaxation rates appearing in the structural overlap factors reveal
that the infrared organization of the internal relaxation spectrum can strongly
influence associative responses, even when the static collective susceptibility
remains finite. Such enhancement is structure dependent because the contributions
of different internal modes can interfere constructively or destructively.

The preceding formulation can be generalized to the simultaneous excitation and
interaction of multiple learned internal structures. Consider a collection of
$M$ learned structures represented by the matrix
$\mathsf S=(\mathbf{s}_1,\mathbf{s}_2,\ldots,\mathbf{s}_M)$.
For an internal driving of the form $Q\mathbf{F}(z)=\mathsf S\mathbf{h}(z)$
with $\mathbf{e}^{T}\mathbf{F}(z)=0$, the vector of structural activations is
$\mathbf{q}(z)=\mathsf S^{T}\delta\boldsymbol{\mathcal X}(z)$.
The resulting multistructural response is
\begin{equation}
\begin{aligned}
\mathbf{q}(z)&=\mathsf T(z)\mathbf{h}(z),\\
\mathsf T(z)
&=
\mathsf S^{T}\mathsf U
\mathsf G_{\mathrm{ord}}(z)
\mathsf U^{T}\mathsf S.
\end{aligned}
\label{eq:multistructural_associative_response}
\end{equation}
The matrix elements of $\mathsf T(z)$ characterize the dynamical responses between
all selected pairs of learned structures. Its diagonal elements describe the
response along the directly driven structural directions, whereas its off-diagonal
elements characterize cross-structural responses.

The associative response matrix can be decomposed into the bare contribution
$\mathsf T^0(z)=\mathsf S^{T}\mathsf U G_0(z)\mathsf U^{T}\mathsf S$
and the collective contribution $\Delta\mathsf T^{\mathrm{coll}}(z)$.
Defining the vector of projected structural memory kernels
$\mathbf{k}(z)=\mathsf S^{T}\boldsymbol{\mathcal K}_W(z)$, we obtain
\begin{equation}
\begin{aligned}
\mathsf T(z)
&=\mathsf T^0(z)+\Delta\mathsf T^{\mathrm{coll}}(z),\\
\Delta\mathsf T^{\mathrm{coll}}(z)
&=
\chi_{\mathrm{ord}}(z)
\mathbf{k}(z)\mathbf{k}^{T}(z).
\end{aligned}
\label{eq:collective_associative_matrix}
\end{equation}
This result demonstrates that a single collective field can simultaneously modify
the dynamical relationships among many learned internal structures. The collective
contribution is not introduced as a separate phenomenological association matrix,
but follows directly from the microscopic collective couplings and the
memory-dressed collective susceptibility.

For the single scalar collective channel considered here, the collective
contribution has rank at most one at each fixed $z$,
$\operatorname{rank}[\Delta\mathsf T^{\mathrm{coll}}(z)]\leq 1$.
Thus, although the collective field can mediate responses among a large number of
learned structures, these responses are constrained by their common coupling to
the collective channel. Since $\mathbf{k}(z)$ depends on the relaxation spectrum,
the structural directions participating in collective association can vary with
frequency. The corresponding time-domain response matrix need not retain the
rank-one structure at each time.

For the symmetric relaxational dynamics considered here,
$\mathcal{T}_{AB}(z)=\mathcal{T}_{BA}(z)$.
The present collective mechanism therefore generates reciprocal associative
responses. More general directed or context-dependent associations require
additional dynamical ingredients, such as asymmetric microscopic interactions,
multiple collective channels, or state-dependent couplings.

As illustrated in Fig.~\ref{fig:cognitive_phenomena}, the excitation of a
particular learned structure can contribute to the manifestation of several
other structures through their common coupling to the collective dynamics.
For example, the perception or internal reactivation of a learned visual
structure associated with an apple may be accompanied by the activation of
structures associated with a tree, an orchard, or a previously experienced
environment. These associated structures need not be explicitly present
in the original sensory input or internal cue.

The temporal organization of such associative responses can be understood using
the dressed relaxation eigenmodes introduced in the preceding subsection.
Writing the full coupled eigenvectors as
$\mathbf{w}_n=(p_n,\mathbf{q}_n^{T})^{T}$ and their internal structural components
as $\boldsymbol{\psi}_n=\mathsf U\mathbf{q}_n$, the associative response admits
the spectral representation
\begin{equation}
\mathcal{T}_{AB}(z)
=
\sum_n
\frac{
(\mathbf{s}_A^{T}\boldsymbol{\psi}_n)
(\boldsymbol{\psi}_n^{T}\mathbf{s}_B)
}{
z+\gamma_n
}.
\label{eq:associative_dressed_spectrum}
\end{equation}
The corresponding causal response in the time domain is
\begin{equation}
\begin{aligned}
\mathcal{T}_{AB}(t)
=\Theta(t)\sum_n
(\mathbf{s}_A^{T}\boldsymbol{\psi}_n)
(\boldsymbol{\psi}_n^{T}\mathbf{s}_B)
e^{-\gamma_n t}.
\end{aligned}
\label{eq:associative_temporal_spectrum}
\end{equation}
A dressed relaxation mode contributes to the associative response when it can
be excited by the driving structure and simultaneously possesses a nonvanishing
overlap with the responding structure. Slow dressed modes satisfying both
conditions can support the prolonged manifestation of associated internal
structures.

Consequently, associative responses are not characterized solely by the magnitude
of the structural coupling, but also by the distribution of their relaxation
time scales. Different associated structures may emerge and decay over different
time intervals even when they originate from the same internal excitation.
The relative contributions of the learned structures to the evolving neural
configuration can therefore change continuously during the subsequent relaxation.

For multiple internal driving components and nonvanishing initial perturbations,
the structural activation vector can be expressed as
\begin{equation}
\mathbf{q}(t)
=
\mathbf{q}_{\mathrm{init}}(t)
+
\int_0^t ds\,
\mathsf T(t-s)\mathbf{h}(s),
\label{eq:temporal_multistructural_organization}
\end{equation}
where
$\mathbf{q}_{\mathrm{init}}(t)
=\mathsf S^{T}\delta\boldsymbol{\mathcal X}_{\mathrm{init}}(t)$.
The current structural configuration thus depends on both the history of internal
driving and the persistence of previously excited structures. Newly activated
structures can coexist with residual structures established by preceding neural
activity, producing a continuously evolving multistructural neural configuration.

When the selected learned structures are nonorthogonal, the overlap vector
$\mathbf{q}(t)$ should be distinguished from the coefficients of their individual
contributions to the neural configuration. For linearly independent structures,
introducing the Gram matrix $\mathsf H=\mathsf S^{T}\mathsf S$, the internal
configuration can be decomposed as
\begin{equation}
\begin{aligned}
\delta\boldsymbol{\mathcal X}(t)
&=
\mathsf S\mathbf{c}(t)
+\delta\boldsymbol{\mathcal X}_{\perp}(t),\\
\mathbf{c}(t)
&=
\mathsf H^{-1}\mathbf{q}(t),
\end{aligned}
\label{eq:multistructural_dual_basis}
\end{equation}
where $\mathsf S^{T}\delta\boldsymbol{\mathcal X}_{\perp}(t)=0$.
The coefficients $\mathbf{c}(t)$ resolve the contributions of the selected learned
structures within their spanned subspace. This distinction is particularly important
when assessing whether an associated structure is independently manifested rather
than merely sharing a spatial overlap with the directly excited structure.

Higher cognitive processes can consequently be investigated in terms of the
dynamical manifestation and reorganization of multiple learned internal structures.
Whereas elementary sensory perception may predominantly involve the excitation
of a particular sensory configuration, more complex cognitive processes involve
the coexistence, interaction, and temporal redistribution of distributed structures
established through previous learning and experience.

Within the proposed physical picture, the structural content of these processes
originates from the learned neural organization, while the collective dynamics
modifies the relationships, temporal persistence, and joint manifestation of the
internal structures. Associative dynamics thereby provides a physical connection
between elementary sensory manifestation, memory reactivation, and more complex
forms of cognitive organization within the same collectively ordered neural system.

The present linear-response theory identifies a microscopic collective mechanism
for multistructural interaction, temporal persistence, and the superposition of
learned configurations. It does not, however, determine the autonomous selection
of particular associations or the generation of novel cognitive structures.
More general cognitive operations, including context-dependent selection,
nonlinear composition, and internally generated sequences of neural configurations,
require extensions incorporating the dynamical generation of internal driving
and the state-dependent reorganization of neural interactions.

\subsection{Learning and reorganization of the structural response}

A characteristic feature of neural systems is that their internal structural
organization can be modified through learning. The projected relaxation operator
and its coupling to the collective direction depend on the learned synaptic
organization, $L_Q=L_Q[W]$ and $\mathbf{c}_Q=\mathbf{c}_Q[W]$. Learning therefore
modifies the internal relaxation spectrum, eigenvectors, and collective coupling
coefficients,
\begin{equation}
W
\longrightarrow
\left\{
\lambda_{\alpha},\mathbf{u}_{\alpha},g_{\alpha}
\right\}.
\label{eq:learning_internal_organization}
\end{equation}
These modifications change both the memory self-energy and the structural response
operator,
\begin{equation}
W
\longrightarrow
\left\{
\Sigma(z),\mathsf R_{\mathrm{ord}}(z)
\right\}.
\label{eq:learning_structural_response}
\end{equation}

To characterize these changes, consider a small symmetric modification
$W\rightarrow W+\delta W$ of the learned synaptic organization, with the collective
direction held fixed. The resulting first-order variation of the memory self-energy
is
\begin{equation}
\delta_W\Sigma(z)
=
\sum_{\alpha}
\left[
\frac{2g_{\alpha}\delta g_{\alpha}}{z+\lambda_{\alpha}}
-
\frac{g_{\alpha}^{2}\delta\lambda_{\alpha}}
{(z+\lambda_{\alpha})^{2}}
\right].
\label{eq:learning_self_energy_variation}
\end{equation}
Learning thus modifies the collective memory dynamics through changes in both
the internal relaxation rates and their coupling strengths to the collective
channel. In particular, the inverse-square dependence on the relaxation rates
at $z=0$ indicates that changes in sufficiently slow internal modes can strongly
influence the memory self-energy when their collective coupling remains appreciable.

The corresponding variation of the vector-valued structural memory kernel is
\begin{equation}
\begin{aligned}
\delta_W\boldsymbol{\mathcal K}_W(z)
=
\sum_{\alpha}
\Bigg[
\frac{
\mathbf{u}_{\alpha}\delta g_{\alpha}
+
g_{\alpha}\delta\mathbf{u}_{\alpha}
}{z+\lambda_{\alpha}}
-
\frac{
g_{\alpha}\mathbf{u}_{\alpha}\delta\lambda_{\alpha}
}{(z+\lambda_{\alpha})^{2}}
\Bigg].
\end{aligned}
\label{eq:learning_structural_memory_variation}
\end{equation}
Unlike the scalar memory self-energy, the structural memory kernel explicitly
retains the spatial organization of the internal eigenvectors. The above
variations are understood in terms of smoothly varying internal eigenmodes,
with degenerate eigenspaces treated collectively.

The distinction between temporal memory and structural manifestation is particularly
important in this context. Learning-induced changes in the weighted relaxation
spectrum modify the temporal organization of collective dynamics, whereas changes
in the internal eigenvectors and input overlaps modify the particular structures
that can be selectively manifested. Different learned neural organizations may
therefore support different cognitive structures even when their macroscopic
collective order parameters and temporal memory properties are comparable.

For a fixed input, the structural response of the neural system can be written as
$\delta\boldsymbol{\mathcal X}(z;W)=\mathsf R_{\mathrm{ord}}(z;W)\mathbf{I}(z)$.
For a small modification of the learned organization, its first-order variation is
\begin{equation}
\begin{aligned}
\delta_W\boldsymbol{\mathcal X}(z)
=
\sum_{ij}
\frac{\partial\mathsf R_{\mathrm{ord}}(z;W)}
{\partial W_{ij}}
\mathbf{I}(z)\,\delta W_{ij}.
\end{aligned}
\label{eq:learning_response_variation}
\end{equation}
Here the derivative is understood to include the dependence of the collective
reference state and its restoring coefficient on the learned organization,
provided the system remains on a stable ordered branch. Learning can consequently
be investigated as a physical process that reorganizes the structural response
of the neural system, in addition to modifying its temporal memory properties.

The same considerations apply to the associative response matrix derived in the
preceding subsection. Its collective contribution varies according to
\begin{equation}
\begin{aligned}
\delta_W\Delta\mathsf T^{\mathrm{coll}}(z)
={}&
(\delta_W\chi_{\mathrm{ord}})
\mathbf{k}\mathbf{k}^{T}\\
&+
\chi_{\mathrm{ord}}
\left[
(\delta_W\mathbf{k})\mathbf{k}^{T}
+
\mathbf{k}(\delta_W\mathbf{k})^{T}
\right],
\end{aligned}
\label{eq:learning_associative_response_variation}
\end{equation}
where $\mathbf{k}(z)=\mathsf S^{T}\boldsymbol{\mathcal K}_W(z)$ and its variation
includes changes in both the structural memory kernel and the learned structures
themselves. Learning therefore modifies not only the manifestation of individual
learned structures but also their dynamical relationships, joint activation, and
temporal organization. The bare associative response $\mathsf T^0(z)$ may likewise
change through the reorganization of the internal relaxation operator.

These variations characterize the differences between learned neural organizations
on stable ordered branches, rather than the nonstationary dynamics of synaptic
plasticity itself. A microscopic learning law governing the evolution of $W$
would provide a further extension of the present framework.

Within this framework, the structural content of long-term memory is associated
with the persistent organization of the learned neural interactions, whereas the
temporary manifestation of that content is associated with the dynamical excitation
of the corresponding internal modes. This distinction separates the learned organization
of the neural system from the transient internal configurations manifested during
ongoing cognitive dynamics.

The preceding analysis suggests a common physical framework for sensory perception,
structural persistence, internally driven imagery, associative dynamics, and learning.
These phenomena involve different forms of excitation and reorganization of the
internal neural degrees of freedom within a system possessing an established collective
state. Just as superconducting phenomena are manifested within the electronic system
possessing superconductivity, cognitive phenomena are proposed to be manifested
within the neural system possessing cognitivity.

In this physical picture, cognitivity denotes the proposed emergent collective
physical property of the neural system, the cognitive field characterizes its
macroscopic collective organization, and cognitive phenomena correspond to the
dynamical manifestation of concrete internal neural structures within that collective
state. The macroscopic collective field is not itself the perceived object, and
no additional observer of the internal neural configuration is introduced into
the theory.

The same framework can be extended to hearing and other forms of sensory perception,
with their differences residing in the organization and excitation of the corresponding
internal neural structures. The central physical content of the present theory is
the connection between collective neural order, memory-dressed dynamics, and structural
manifestation, expressed through the response of the neural system itself.

The identification of these collective structural dynamics with biological cognitive
phenomena remains a physical proposal to be investigated through quantitative neural
measurements and controlled dynamical interventions.

\begin{figure*}[t]
\centering
\paperfigure[scale=0.75, trim=-1.3cm 5.2cm 0cm 0cm]{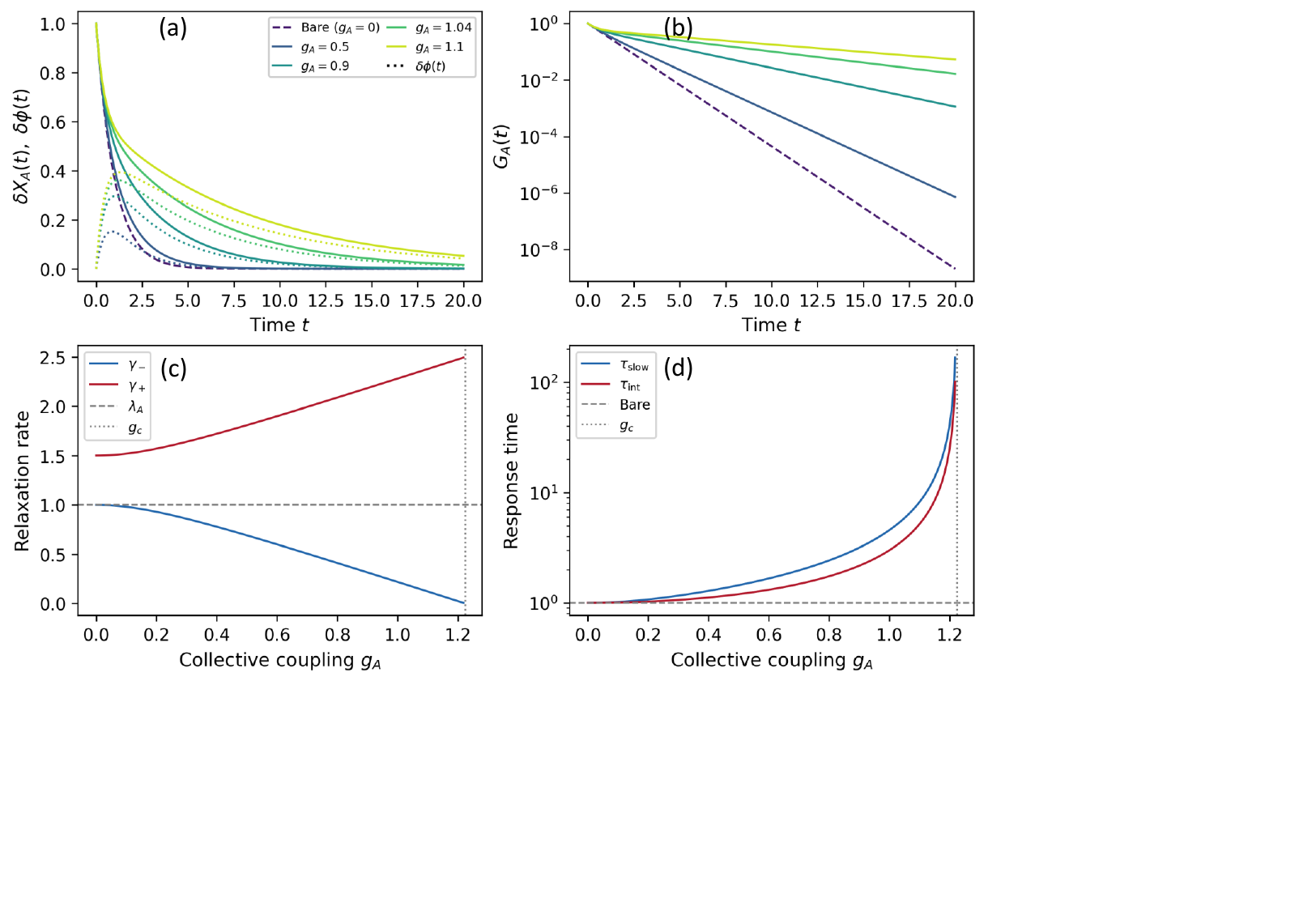}
\caption{Collective-field-mediated dressing of a single internal relaxation mode.
The parameters are fixed at $\lambda_A=1$ and $\kappa=1.5$.
(a) Temporal evolution of the internal mode $\delta X_A(t)$ (solid lines)
and the collective field perturbation $\delta\phi(t)$ (dotted lines of the
corresponding colors) for different coupling strengths $g_A$, with initial
conditions $\delta X_A(0)=1$ and $\delta\phi(0)=0$.
The blue dashed line represents the bare response.
(b) Semilogarithmic representation of the internal propagator $G_A(t)$
for different coupling strengths $g_A$.
(c) Dressed relaxation rates $\gamma_-$ and $\gamma_+$ as functions of $g_A$,
with the critical coupling $g_c=\sqrt{\kappa\lambda_A}$.
(d) Corresponding slow relaxation time $\tau_{\rm slow}=1/\gamma_-$
and integrated response time $\tau_{\rm int}=\kappa/(\kappa\lambda_A-g_A^2)$.}
\label{fig:single_mode_dressing}
\end{figure*}

\begin{figure*}[t]
\centering
\paperfigure[scale=0.75, trim=-1.3cm 5.3cm 0cm 0cm]{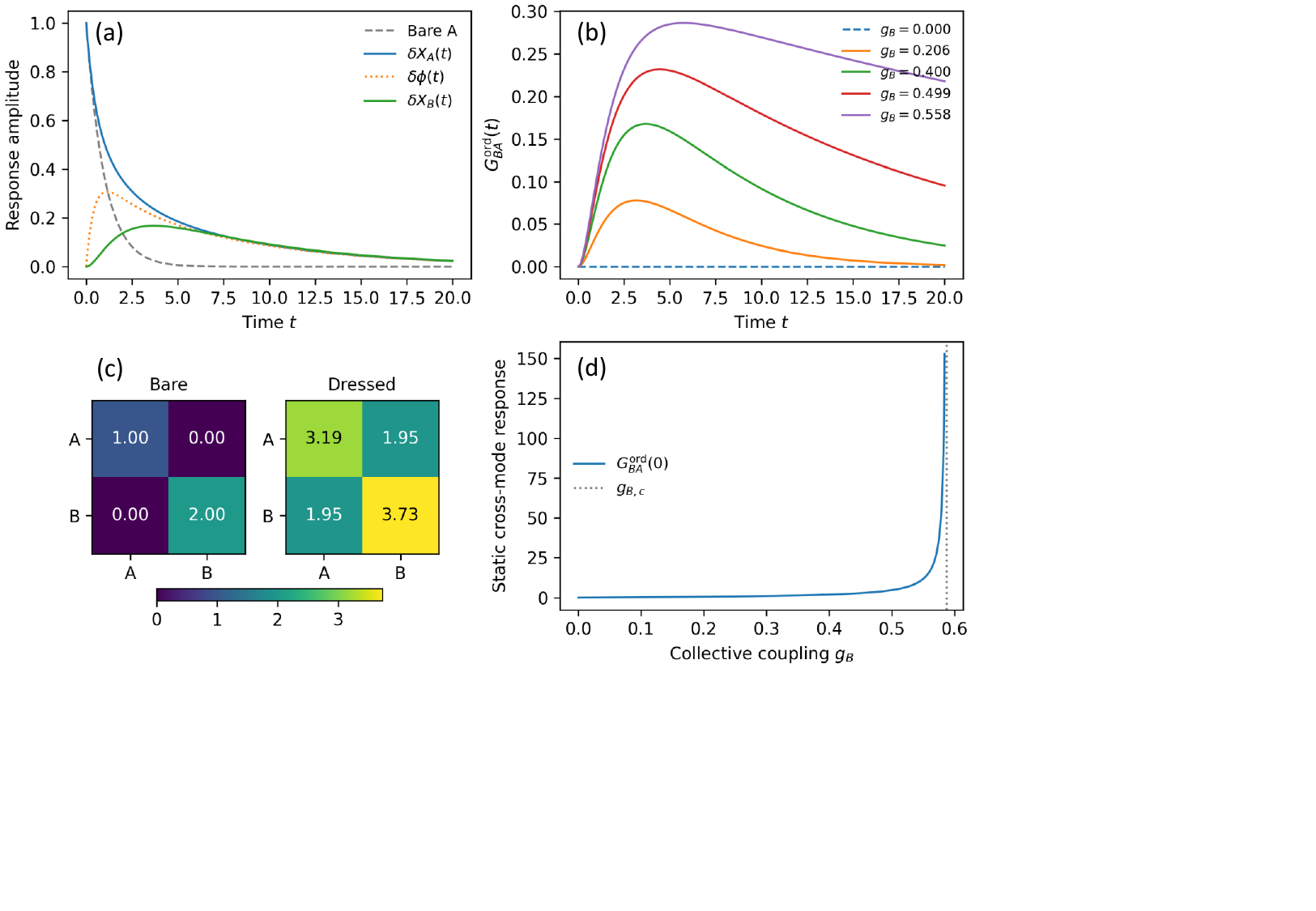}
\caption{Collective-field-mediated coupling between two internal relaxation modes.
The parameters are fixed at $\lambda_A=1$, $\lambda_B=0.5$, $\kappa=1.5$,
and $g_A=0.9$, with $g_B=0.4$ in panels (a) and (c).
(a) Temporal evolution of the initially excited mode $\delta X_A(t)$,
the collective field perturbation $\delta\phi(t)$, and the indirectly excited
mode $\delta X_B(t)$, with initial conditions $\delta X_A(0)=1$ and
$\delta\phi(0)=\delta X_B(0)=0$. The gray dashed line represents the bare
response of mode $A$.
(b) Cross-mode propagator $G_{BA}^{\rm ord}(t)$ for different collective
coupling strengths $g_B$.
(c) Comparison of the bare and collectively dressed static internal propagators,
$G_0(0)$ and $\mathsf G_{\rm ord}(0)$, respectively.
(d) Static cross-mode response $G_{BA}^{\rm ord}(0)$ as a function of $g_B$.
The gray dotted line indicates the linear stability boundary
$g_{B,c}=\sqrt{\lambda_B(\kappa-g_A^2/\lambda_A)}$.}
\label{fig:two_mode_dressing}
\end{figure*}

\section{Numerical Illustrations of Collective Structural Dynamics}
\label{sec:numerical_structural_dynamics}

The preceding sections established a microscopic framework in which the emergence of
collective neural order and the dynamical manifestation of internal neural structures
arise from the same underlying neural interactions. In particular, the reciprocal
coupling between the collective field and the internal relaxation modes generates both
the memory self-energy of the collective field and the collectively mediated
interactions among the internal modes.

We now examine the physical consequences of this reciprocal dynamical organization
through a sequence of controlled numerical models. Starting from a single internal
relaxation mode, we progressively extend the analysis to two coupled internal modes, a
broad relaxation spectrum, and spatially organized learned neural structures. These
models illustrate the mechanisms underlying collective structural dressing, sensory
manifestation, temporal persistence, internally driven structural manifestation, and
associative dynamics.

The numerical calculations are intended as controlled illustrations of the theoretical
mechanisms derived in Secs.~III and IV, rather than as quantitative simulations of a
particular biological neural system.

\subsection{Numerical model and computational framework}

The linear-response calculations are based on the coupled dynamics around a stable
ordered reference state derived in Sec.~III. Introducing the combined dynamical
variable $\delta\mathbf Y=(\delta\phi,\delta\mathbf X^T)^T$ and the driving vector
$\mathbf f=(I_\phi,\mathbf b^T)^T$, the coupled equations can be written as
\begin{equation}
\partial_t\delta\mathbf Y
=
-\mathcal M_{\rm ord}\delta\mathbf Y
+\mathbf f(t),
\label{eq:num_matrix_dynamics}
\end{equation}
where $\mathcal M_{\rm ord}$ is the ordered-state relaxation matrix defined in
Sec.~III, with $\Lambda_{\alpha\beta}=\lambda_\alpha\delta_{\alpha\beta}$ and
$\mathbf g$ denoting the coupling vector between the collective field and the
internal relaxation modes.

The exact linear time evolution is therefore given by
\begin{equation}
\begin{aligned}
\delta\mathbf Y(t)
={}&
e^{-\mathcal M_{\rm ord}t}\delta\mathbf Y(0)
\\
&+
\int_0^t ds\,
e^{-\mathcal M_{\rm ord}(t-s)}
\mathbf f(s).
\end{aligned}
\label{eq:num_exact_time_evolution}
\end{equation}
For a rectangular driving pulse, $\mathbf f(t)=\mathbf f_0$ for $0\leq t<T$ and
zero otherwise, with vanishing initial perturbations, this expression reduces to
\begin{equation}
\begin{aligned}
\delta\mathbf Y(t)
={}&
e^{-\mathcal M_{\rm ord}\max(t-T,0)}
\mathcal M_{\rm ord}^{-1}
\\
&\times
\left[
\mathbb I-e^{-\mathcal M_{\rm ord}\min(t,T)}
\right]\mathbf f_0.
\end{aligned}
\label{eq:num_pulse_response}
\end{equation}
The matrix exponentials are evaluated through the spectral decomposition of the
symmetric relaxation matrix $\mathcal M_{\rm ord}$.

The internal neural configuration is reconstructed as
$\delta\boldsymbol{\mathcal X}(t)=\mathsf U\delta\mathbf X(t)$.
This procedure is dynamically equivalent to evaluating the cognitive manifestation
equation derived in Eq.~(\ref{eq:cognitive_manifestation}) for vanishing initial
perturbations, and its generalization in Sec.~IV for nonzero initial perturbations.

To isolate the contribution of collective-field-mediated interactions, we compare the
collectively dressed response with the bare internal response obtained by removing the
reciprocal coupling to the collective field while retaining the same internal relaxation
operator and projected driving signal. The difference
\begin{equation}
\Delta\boldsymbol{\mathcal X}_{\rm coll}(t)
=
\delta\boldsymbol{\mathcal X}_{\rm ord}(t)
-
\delta\boldsymbol{\mathcal X}_0(t)
\label{eq:num_collective_correction}
\end{equation}
then measures the contribution of the collective dynamical channel. This comparison
isolates collective dynamical dressing and should not be identified with a direct
comparison between the ordered and disordered phases.

Unless otherwise specified, the numerical parameters are expressed in dimensionless
units. The normalization $A_c=1$ and the nonlinear coefficient $u=1$ are used in
the microscopic models. Further computational details, numerical algorithms, and
implementation procedures for the numerical figures are provided in the
Supplementary Material.

\begin{figure}[t]
\centering
\paperfigure[scale=0.58, trim=0cm 6.8cm 0cm 0cm]{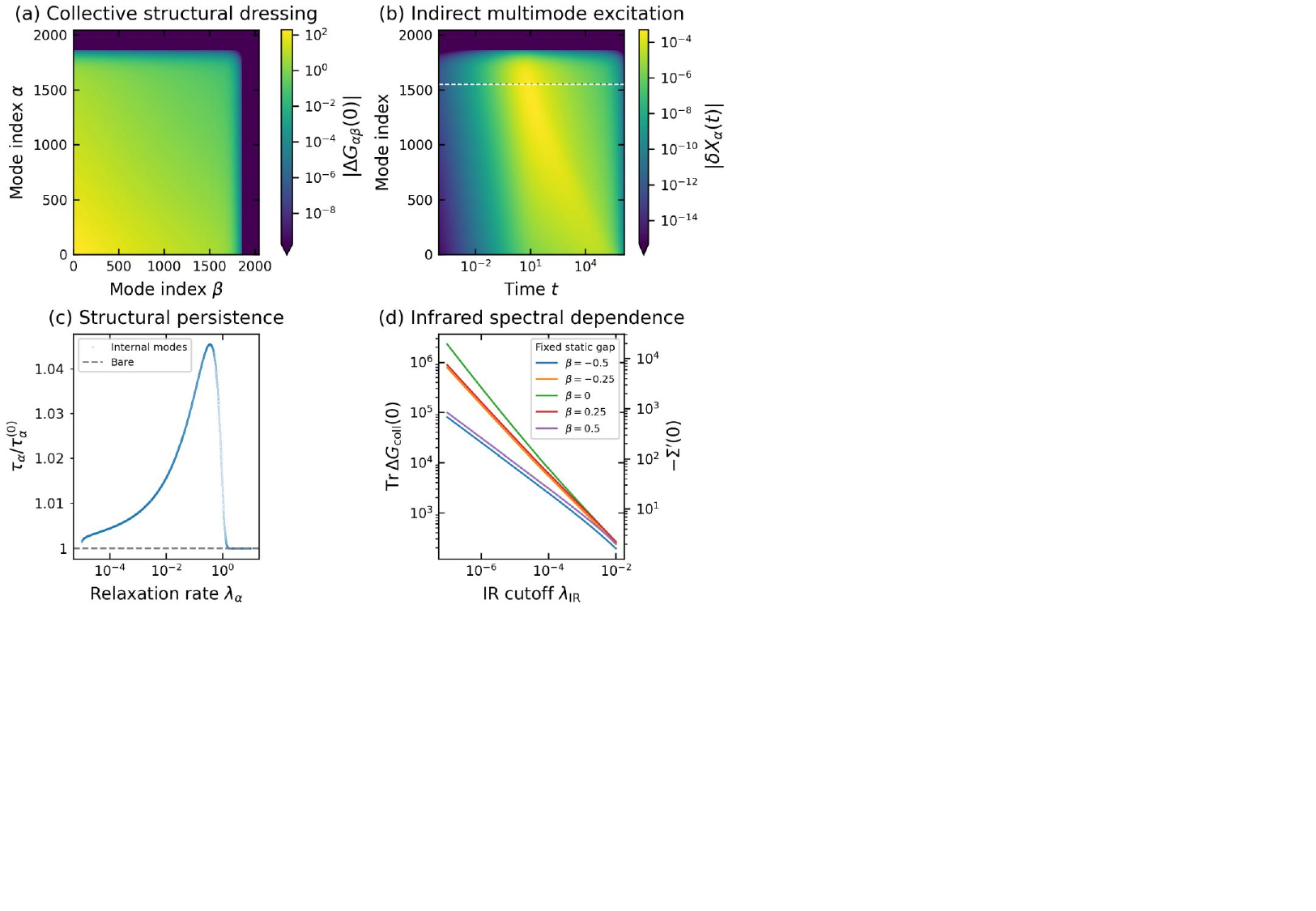}
\caption{Collective-field-mediated structural dynamics of multiple internal relaxation modes.
The microscopic system consists of $N=2048$ degrees of freedom, yielding $2047$ internal
relaxation modes. Panels (a)--(c) are obtained for a flat infrared response-weighted
spectrum ($\beta=0$), with $\lambda_{\rm IR}=10^{-5}$ and $J=1.1J_c$ in the ordered phase.
(a) Magnitude of the static structural dressing, $|\Delta G_{\alpha\beta}(0)|$,
with internal modes arranged in ascending order of their relaxation rates.
(b) Temporal evolution of indirectly excited internal modes $|\delta X_\alpha(t)|$
following the initial excitation $\delta X_A(0)=1$, with all other initial amplitudes
set to zero. The white dashed line indicates the initially excited mode $A$,
which is excluded from the displayed response.
(c) Enhancement of the integrated response time, $\tau_\alpha/\tau_\alpha^{(0)}$,
as a function of the bare internal relaxation rate $\lambda_\alpha$.
(d) Infrared-cutoff dependence of the total static structural dressing,
$\operatorname{Tr}\Delta\mathsf G_{\rm coll}(0)$, for different spectral exponents
$\beta$ at fixed static collective susceptibility $\chi_{\rm ord}(0)$.
The right vertical axis shows $-\Sigma'(0)$, related to the structural dressing by
$\operatorname{Tr}\Delta\mathsf G_{\rm coll}(0)=-\chi_{\rm ord}(0)\Sigma'(0)$.}
\label{fig:multimode_structural_dressing}
\end{figure}

\subsection{Collective dressing and coupling of internal modes}

We first consider the simplest realization of collective structural dressing, consisting
of a single internal relaxation mode coupled to the collective field. The coupled
relaxation matrix is
\begin{equation}
\mathcal M_{\rm ord}
=
\begin{pmatrix}
\kappa & -g_A\\
-g_A & \lambda_A
\end{pmatrix}.
\label{eq:num_single_mode_matrix}
\end{equation}
The bare internal relaxation rate and the collective restoring coefficient are fixed at
$\lambda_A=1$ and $\kappa=1.5$, respectively, while the coupling strength $g_A$ is
varied.

The system is initially prepared with $\delta X_A(0)=1$ and $\delta\phi(0)=0$, and its
subsequent autonomous relaxation is calculated in the absence of external driving.
The resulting dynamics is governed by the collectively dressed internal propagator
$G_A^{\rm ord}(z)=(z+\kappa)/[(z+\lambda_A)(z+\kappa)-g_A^2]$ and the corresponding
coupled relaxation rates $\gamma_\pm$ derived in Sec.~IV.B.

Figure~\ref{fig:single_mode_dressing}(a) shows the temporal evolution of the internal
mode and the induced collective field for several coupling strengths. In the absence of
collective coupling, the internal mode undergoes simple exponential relaxation. As the
coupling increases, the initially excited internal mode induces a collective response,
which subsequently feeds back into the internal mode and prolongs its relaxation.

The semilogarithmic representation in Fig.~\ref{fig:single_mode_dressing}(b) reveals the
emergence of a progressively slower relaxation component. This behavior is directly
associated with the reduction of the lower coupled relaxation rate $\gamma_-$, as shown
in Fig.~\ref{fig:single_mode_dressing}(c).

The stability boundary of the coupled linear dynamics is determined by
$g_c=\sqrt{\kappa\lambda_A}$, yielding $g_c\simeq1.225$ for the present parameters.
The slowest relaxation time and the integrated internal response time are respectively
given by
\begin{equation}
\tau_{\rm slow}
=
\frac{1}{\gamma_-},
\qquad
\tau_{\rm int}
=
\frac{\kappa}{\kappa\lambda_A-g_A^2}.
\label{eq:num_single_mode_persistence}
\end{equation}
Both quantities increase strongly as the coupling approaches the stability boundary,
as demonstrated in Fig.~\ref{fig:single_mode_dressing}(d).

For example, increasing the coupling from $g_A=0$ to $g_A=1.1$ increases the slowest
relaxation time from $1$ to approximately $8.20$, while the integrated response time
increases from $1$ to approximately $5.17$.

Within the self-consistent ordered-state theory, $\kappa=\Sigma(0)+2u\phi_0^2$, and
hence $\kappa\lambda_A-g_A^2=2u\lambda_A\phi_0^2$. The stability boundary therefore
corresponds to the vanishing of the ordered-state restoring scale, rather than to an
independent instability within a stable ordered phase. At this boundary, the linearized
description becomes insufficient for finite perturbations, and nonlinear dynamics must
be taken into account.

These results demonstrate the elementary mechanism by which reciprocal coupling to the
collective field transforms a bare internal relaxation mode into a collectively dressed
structural mode with enhanced temporal persistence.

Having established the collective dressing of an individual internal mode, we now
examine collective-field-mediated interactions between distinct internal modes. We
consider two internal relaxation modes, A and B, which relax independently in the
absence of collective coupling. The combined relaxation matrix is
\begin{equation}
\mathcal M_{\rm ord}
=
\begin{pmatrix}
\kappa & -g_A & -g_B\\
-g_A & \lambda_A & 0\\
-g_B & 0 & \lambda_B
\end{pmatrix}.
\label{eq:num_two_mode_matrix}
\end{equation}
The parameters are chosen as $\lambda_A=1$, $\lambda_B=0.5$, $\kappa=1.5$, $g_A=0.9$,
and $g_B=0.4$.

Importantly, no direct interaction between the two internal modes is introduced. Their
dynamical coupling arises entirely through their reciprocal interactions with the
collective field.

The system is initially prepared with $\delta X_A(0)=1$, $\delta X_B(0)=0$, and
$\delta\phi(0)=0$. As shown in Fig.~\ref{fig:two_mode_dressing}(a), the excitation of
mode A induces a collective response, which subsequently excites mode B despite the
absence of a direct coupling between the two modes.

Eliminating the collective field generates the retarded cross-mode interaction
$V_{BA}^{\rm ord}(t)=\Theta(t)g_Bg_Ae^{-\kappa t}$. The corresponding dressed
cross-mode propagator $G_{BA}^{\rm ord}(z)$ is given by
Eq.~(\ref{eq:associative_mode_coupling}). The induced response of mode B therefore
originates from the collective dynamical channel.

Figure~\ref{fig:two_mode_dressing}(b) shows the evolution of the induced mode-B response
as its coupling to the collective field is varied. Increasing $g_B$ enhances the
cross-mode response and, near the stability boundary, substantially prolongs its
temporal persistence.

The emergence of collective cross-mode interactions is particularly evident in the
static internal response matrices shown in Fig.~\ref{fig:two_mode_dressing}(c). For the
reference parameters, the bare and dressed static propagators are approximately
\begin{equation}
\begin{aligned}
G_0(0)
&=
\begin{pmatrix}
1 & 0\\
0 & 2
\end{pmatrix},
\\[4pt]
\mathsf G_{\rm ord}(0)
&\simeq
\begin{pmatrix}
3.189 & 1.946\\
1.946 & 3.730
\end{pmatrix}.
\end{aligned}
\label{eq:num_two_mode_static_response}
\end{equation}
The nonvanishing off-diagonal components directly reveal the collective-field-mediated
interaction between the two internal relaxation modes.

As shown in Fig.~\ref{fig:two_mode_dressing}(d), the static cross-mode response
increases strongly as $g_B$ approaches the stability boundary
\begin{equation}
g_{B,c}
=
\sqrt{
\lambda_B
\left(
\kappa-\frac{g_A^2}{\lambda_A}
\right)
}.
\label{eq:num_two_mode_stability}
\end{equation}
For the present parameters, $g_{B,c}\simeq0.587$.

These results establish the elementary dynamical mechanism of collective-field-mediated
structural association. An initially excited internal mode can induce the excitation of
another mode through the collective field, even when the bare internal relaxation
operator contains no direct interaction between them.

\subsection{Collective dressing of a broad relaxation spectrum}

The preceding examples demonstrate the elementary effects of collective structural
dressing in systems containing one or two internal relaxation modes. We now extend the
analysis to a microscopic system possessing a broad relaxation spectrum.

We construct a reference relaxation operator $L_0$ with $N=2048$ degrees of freedom and
a prescribed collective-channel-weighted spectral distribution,
\begin{equation}
\rho_O(\lambda)
=
\frac{1}{Z}
\lambda^\beta
\exp\left[
-\left(\frac{\lambda}{\Lambda_{\rm UV}}\right)^2
\right],
\label{eq:num_weighted_spectrum}
\end{equation}
defined over $\lambda_{\rm IR}\leq\lambda\leq\lambda_{\rm max}$, where $Z$ is a
normalization constant. Here $\lambda$ is the continuous spectral variable for the full
reference operator $L_0$, whose discrete rates $\lambda_\nu$ are distinguished from the
projected internal rates $\lambda_\alpha$.

For the reference calculation, we choose $\beta=0$, $\lambda_{\rm IR}=10^{-5}$,
$\lambda_{\rm max}=10$, and $\Lambda_{\rm UV}=0.5$. The reference relaxation rates are
logarithmically discretized, with their collective overlap weights determined by the
integrated spectral weight in each interval.

Following the microscopic projection introduced in Sec.~II, the internal relaxation
operator and the collective coupling vector are obtained as
$L_Q=QL_0Q\big|_{\operatorname{ran}Q}$ and $\mathbf c_Q=-QL_0\mathbf e$,
respectively. Diagonalization of $L_Q$ within the internal subspace determines the
projected relaxation rates $\lambda_\alpha$, the eigenvectors $\mathbf u_\alpha$,
and the signed collective coupling coefficients $g_\alpha=\mathbf u_\alpha^T\mathbf c_Q$.
Thus, the collective couplings are not independently assigned but are derived from the
reference microscopic relaxation operator.

The collective coupling is set to $J=1.1J_c$, yielding $r_0\simeq0.2821$,
$\Sigma(0)\simeq0.2400$, and $J_c\simeq0.04208$. The resulting ordered-state restoring
scale is $\Delta_{\rm ord}\equiv\kappa-\Sigma(0)=2u\phi_0^2\simeq8.415\times10^{-3}$.

The static collective correction to the internal propagator is given exactly by
\begin{equation}
\Delta G_{\alpha\beta}^{\rm coll}(0)
=
\frac{g_\alpha g_\beta}
{\lambda_\alpha\lambda_\beta\Delta_{\rm ord}}.
\label{eq:num_multimode_static_correction}
\end{equation}
Figure~\ref{fig:multimode_structural_dressing}(a) displays the magnitude of this
correction across the projected relaxation spectrum. Although the collective
contribution has rank at most one at each Laplace frequency, it generates a broadly
distributed matrix of effective response components among the internal modes.

Figure~\ref{fig:multimode_structural_dressing}(b) shows the temporal excitation of
initially unexcited internal modes following the excitation of a single source mode.
The collective field distributes the initial excitation across multiple internal
relaxation channels, producing a temporally extended structural response.

For an individual internal mode, the integrated diagonal response time is
$\tau_\alpha^{\rm ord}=G_{\alpha\alpha}^{\rm ord}(0)
=1/\lambda_\alpha+g_\alpha^2/(\lambda_\alpha^2\Delta_{\rm ord})$.
Relative to the bare response time $\tau_\alpha^0=1/\lambda_\alpha$, the enhancement
factor is therefore
\begin{equation}
\frac{\tau_\alpha^{\rm ord}}{\tau_\alpha^0}
=
1+
\frac{g_\alpha^2}
{\lambda_\alpha\Delta_{\rm ord}}.
\label{eq:num_multimode_persistence}
\end{equation}
As shown in Fig.~\ref{fig:multimode_structural_dressing}(c), the enhancement is
distributed nonuniformly across the internal relaxation spectrum, reflecting both the
relaxation rates and their collective coupling weights.

A global measure of collective structural dressing is provided by the trace of the
static collective correction,
\begin{equation}
\begin{aligned}
\operatorname{Tr}\Delta\mathsf G_{\rm coll}(0)
=
\frac{1}{\Delta_{\rm ord}}
\sum_\alpha\frac{g_\alpha^2}{\lambda_\alpha^2}
=
-\frac{\Sigma'(0)}{\Delta_{\rm ord}}.
\end{aligned}
\label{eq:num_trace_collective_dressing}
\end{equation}
This relation directly connects the total static structural dressing to the
low-frequency dependence of the collective memory self-energy.

Introducing the inverse-rate moments of the weighted reference spectrum,
$M_n=\int d\lambda\,\rho_O(\lambda)/\lambda^n$, the exact projected response relation
gives
\begin{equation}
-\Sigma'(0)
=
\frac{M_2}{M_1^2}-1,
\label{eq:num_memory_spectral_moment}
\end{equation}
where $A_c=1$ has been used. Equations~(\ref{eq:num_trace_collective_dressing}) and
(\ref{eq:num_memory_spectral_moment}) therefore connect the total collective structural
dressing directly to the spectral organization of the microscopic reference system.

Figure~\ref{fig:multimode_structural_dressing}(d) shows the infrared-cutoff dependence
of the total collective structural dressing for several spectral exponents $\beta$.
In this comparison, $\Delta_{\rm ord}$ is held fixed in order to isolate the
contribution of infrared spectral organization from that of the collective ordering
instability.

For an approximately flat weighted reference spectrum, $\beta=0$, the asymptotic
infrared behavior is
\begin{equation}
-\Sigma'(0)
\propto
\frac{1}
{\lambda_{\rm IR}
\ln^2(\Lambda_{\rm UV}/\lambda_{\rm IR})}.
\label{eq:num_flat_spectrum_dressing}
\end{equation}
Consequently, the collective structural correction can become large as the infrared
cutoff decreases, even when the static collective restoring scale remains finite.

These results demonstrate that the infrared organization of the microscopic relaxation
spectrum controls not only the temporal memory dynamics of the collective field but
also the collective dressing of internal structural responses. The two effects arise
from the same microscopic spectral organization.

\begin{figure*}[t]
\centering
\paperfigure[scale=0.6, trim=-0.5cm 4.0cm 0cm 0cm]{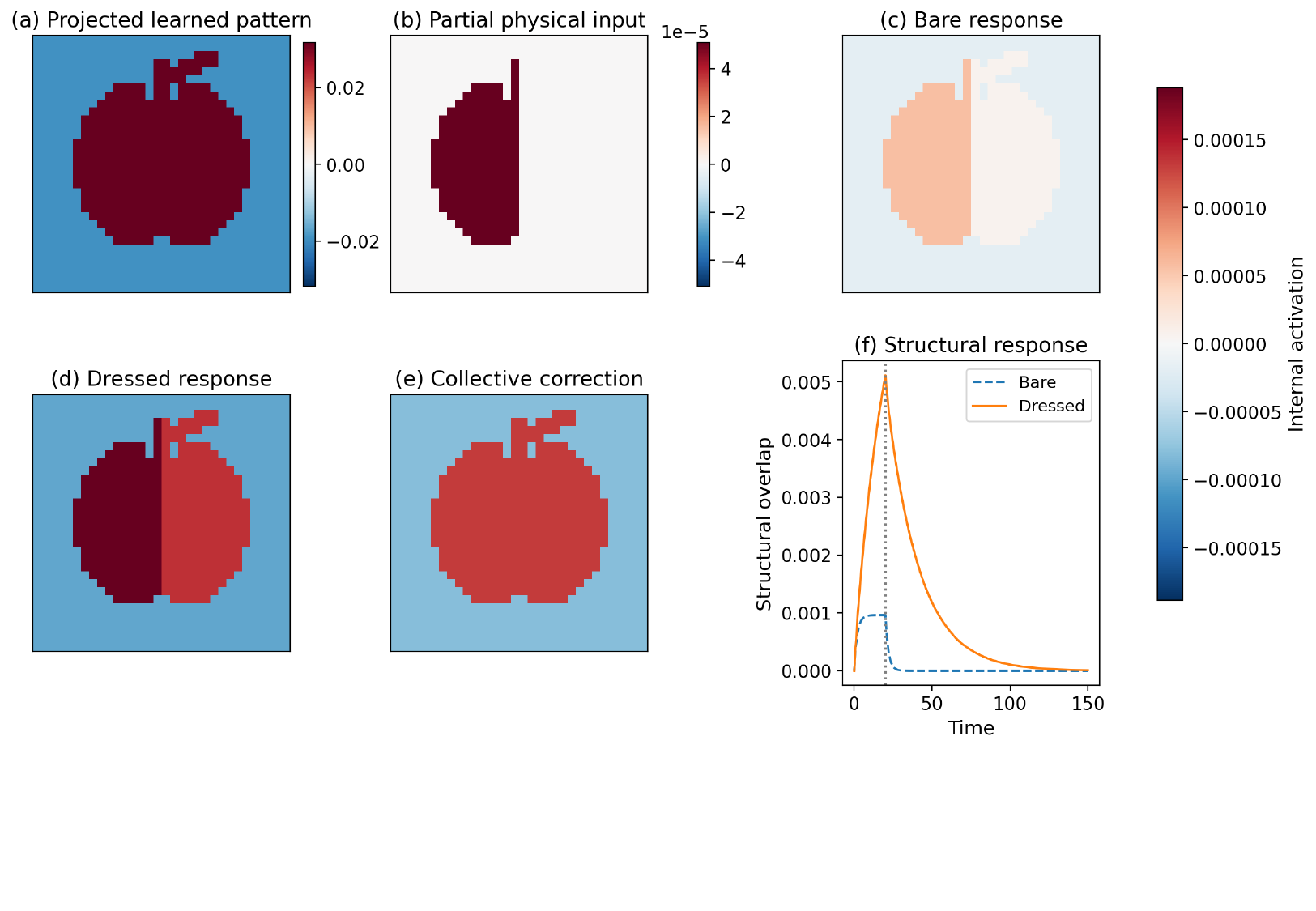}

\caption{Collective-field-mediated manifestation of a learned spatial
structure under partial sensory stimulation. The microscopic neural
system consists of $N=32\times32=1024$ degrees of freedom, with a learned
relaxation operator constructed through a rank-one Hebbian interaction.
The baseline relaxation rate and learning strength are fixed at
$\gamma=1$ and $J_A=0.8$, respectively, with the collective coupling
$J=1.1J_c$ in the ordered phase.
(a) Projected learned spatial structure $Q\mathbf s$ corresponding to
an apple-shaped pattern.
(b) Partial sensory input applied only to the left half of the learned
structure.
(c) Bare internal structural response
$\delta\boldsymbol{\mathcal X}_0(t)$ in the absence of collective-mediated
feedback.
(d) Collectively dressed internal structural response
$\delta\boldsymbol{\mathcal X}_{\rm ord}(t)
=\delta\boldsymbol{\mathcal X}_0(t)
+\Delta\boldsymbol{\mathcal X}_{\rm coll}(t)$.
(e) Collective-mediated structural correction
$\Delta\boldsymbol{\mathcal X}_{\rm coll}(t)
=\int_0^t ds\,\mathbf K_W(t-s)\delta\phi(s)$,
reconstructed directly from the vector memory kernel $\mathbf K_W(t)$
and the collective field perturbation $\delta\phi(t)$.
The spatial responses in panels (c)--(e) are evaluated at the input
removal time $T=20$.
(f) Temporal evolution of the structural overlap $q_A(t)$ for the bare
and collectively dressed responses.
The collective field dynamics is calculated using the scalar memory
kernel $K_\Sigma(t)$, and the spatial structural response is reconstructed
through the vector memory kernel $\mathbf K_W(t)$, without an additional
image reconstruction algorithm.}
\label{fig:spatial_structural_manifestation}
\end{figure*}

\begin{figure}[t]
\centering
\paperfigure[scale=0.75, trim=0cm 6.0cm 0cm 0cm]{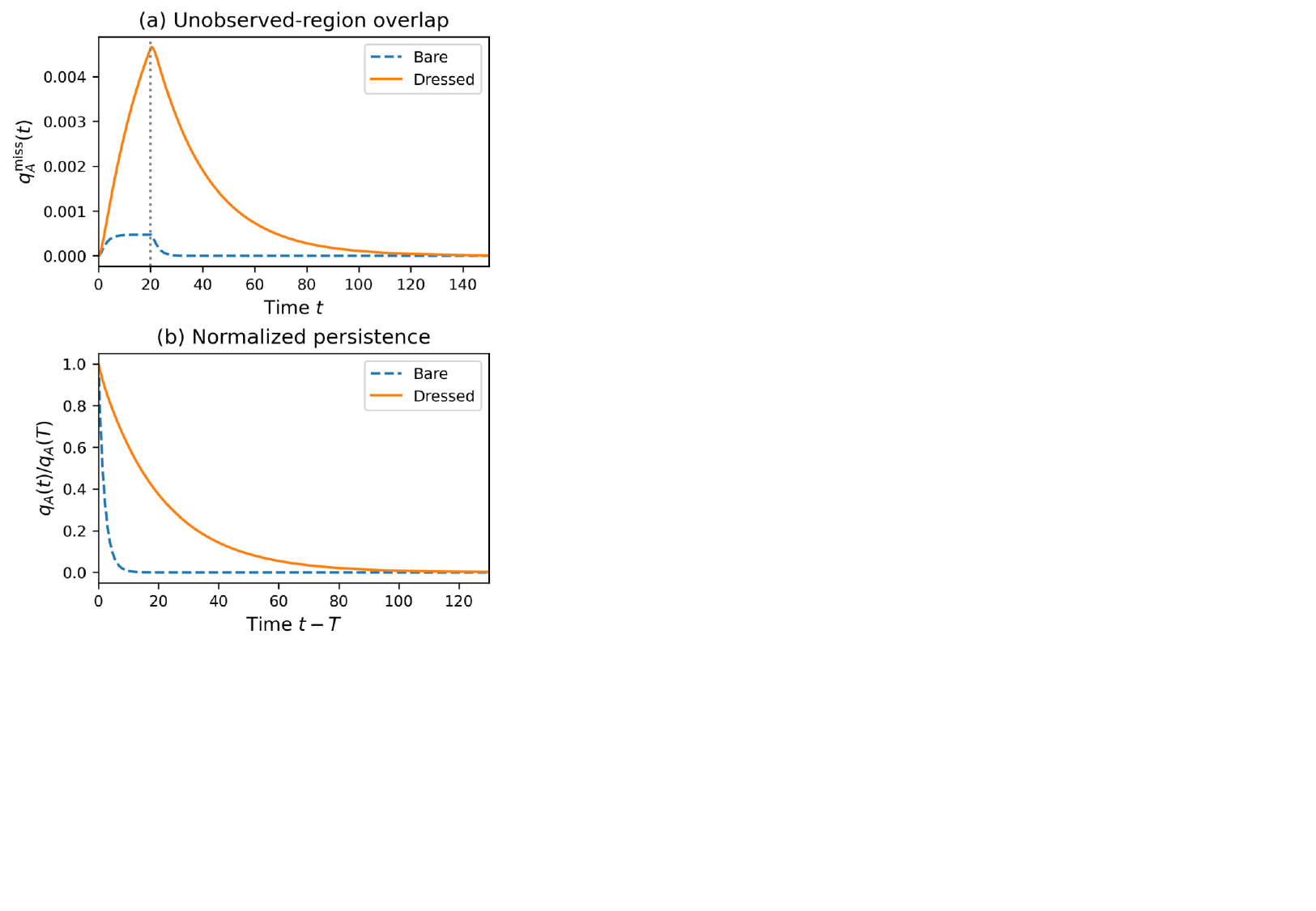}
\caption{Collective-field-mediated structural completion and temporal
persistence of a learned spatial neural structure. The microscopic
neural system and learning parameters are identical to those in
Fig.~\ref{fig:spatial_structural_manifestation}. The partial sensory
input is applied during $0\leq t<T$, with $T=20$, and is completely
removed thereafter. The blue dashed and orange solid curves represent
the bare and collectively dressed internal responses, respectively.
(a) Temporal evolution of the structural overlap $q_A^{\rm miss}(t)$
within the spatial region receiving no direct sensory input. The gray
vertical dotted line indicates the time of input removal.
(b) Normalized structural relaxation $q_A(t)/q_A(T)$ as a function
of the elapsed time $t-T$ following input removal.
The collectively dressed responses are calculated directly using
the scalar and vector memory kernels, $K_\Sigma(t)$ and
$\mathbf K_W(t)$, respectively. The integrated structural persistence
time, $\tau_A^{\rm str}=\int_T^\infty dt\,q_A(t)/q_A(T)$,
increases from $1.99$ for the bare response to $20.39$ for the
collectively dressed response.}
\label{fig:structural_persistence}
\end{figure}

\subsection{Spatial manifestation and persistence of learned neural structures}

We now examine how the collective dressing of internal relaxation modes affects
the manifestation of a concrete spatial neural structure. The microscopic neural
system consists of $N=32\times32$ neural degrees of freedom arranged on a
two-dimensional grid. A learned spatial structure representing an elementary
visual object is encoded by a normalized vector $\mathbf s_A$, with
$\mathbf s_A^T\mathbf s_A=1$.

The reference microscopic relaxation operator is constructed as
\begin{equation}
L_0
=
\gamma I-J_A\mathbf s_A\mathbf s_A^T,
\label{eq:num_spatial_microscopic_model}
\end{equation}
where $\gamma=1$ and $J_A=0.8$. This Hebbian-type construction represents an
idealized learned neural organization rather than an explicit simulation of
synaptic learning.

The collective direction is chosen as
$\mathbf e=(1,1,\ldots,1)^T/\sqrt N$, and the projected learned structure is
$\mathbf s_A^Q=Q\mathbf s_A$. For the single-pattern microscopic model considered
here, the collective coupling is confined to one active internal structural
direction. Defining $p_A=\mathbf e^T\mathbf s_A$ and
$\mathbf u_A=Q\mathbf s_A/\sqrt{1-p_A^2}$, the active internal relaxation rate
and collective coupling are obtained exactly as
\begin{equation}
\begin{aligned}
\lambda_A
&=\gamma-J_A(1-p_A^2),
\\
g_A
&=J_Ap_A\sqrt{1-p_A^2}.
\end{aligned}
\label{eq:num_spatial_active_mode}
\end{equation}
All remaining internal directions are orthogonal to the active structural
mode, relax with the bare rate $\gamma$, and do not couple directly to the
collective field.

The collective--internal coupling vector follows directly from the learned
microscopic relaxation operator as
$\mathbf c_Q=-QL_0\mathbf e=J_Ap_AQ\mathbf s_A$.
Consequently, the scalar and vector memory kernels reduce to
\begin{equation}
\begin{aligned}
K_\Sigma(t)
&=\Theta(t)g_A^2e^{-\lambda_A t},
\\
\mathbf K_W(t)
&=\Theta(t)J_Ap_AQ\mathbf s_A e^{-\lambda_A t}.
\end{aligned}
\label{eq:num_spatial_memory_kernels}
\end{equation}
These expressions explicitly separate the temporal memory feedback governing
the collective field from the spatially resolved memory feedback acting on
the learned internal structure.

To examine structural manifestation from incomplete sensory information,
a partial physical input is applied,
\begin{equation}
\mathbf F_{\rm ext}(t)
=
h_A(t)P_{\rm obs}\mathbf s_A,
\label{eq:num_partial_sensory_input}
\end{equation}
where $P_{\rm obs}$ selects the observed half of the spatial structure.
The driving amplitude is $h_A=10^{-3}$ during $0\leq t<T$, with $T=20$,
and vanishes thereafter. The collective coupling is set to $J=1.1J_c$.

The collective field perturbation is calculated directly from the
linearized memory-dressed collective equation derived in Sec.~III,
\begin{equation}
\begin{aligned}
\partial_t\delta\phi(t)
={}&-\kappa\delta\phi(t)
\\
&+\int_0^t ds\,K_\Sigma(t-s)\delta\phi(s)
+I_{\rm eff}(t),
\end{aligned}
\label{eq:num_spatial_collective_memory}
\end{equation}
where the effective input includes both the direct collective projection
and the contribution mediated by the internal structural mode. The initial
perturbations of the collective field and internal modes are set to zero.

The collective-mediated spatial response is subsequently reconstructed
from the vector memory kernel,
\begin{equation}
\begin{aligned}
\Delta\boldsymbol{\mathcal X}_{\rm coll}(t)
&=\int_0^t ds\,\mathbf K_W(t-s)\delta\phi(s)
\\
&=J_Ap_AQ\mathbf s_A
\int_0^t ds\,e^{-\lambda_A(t-s)}\delta\phi(s).
\end{aligned}
\label{eq:num_spatial_memory_reconstruction}
\end{equation}
The complete internal structural response is then obtained as
$\delta\boldsymbol{\mathcal X}_{\rm ord}(t)
=\delta\boldsymbol{\mathcal X}_0(t)
+\Delta\boldsymbol{\mathcal X}_{\rm coll}(t)$.

For numerical evaluation, the exponential memory integrals are represented
by equivalent auxiliary differential equations. This procedure permits
direct calculation of the collective field dynamics and the subsequent
spatial reconstruction without diagonalizing the full coupled dynamical
operator. The reconstructed response is independently verified against
the full coupled dynamics, with a relative discrepancy of approximately
$2\times10^{-12}$ for the collective-mediated spatial correction.

Figures~\ref{fig:spatial_structural_manifestation}(a) and (b) show the
projected learned structure and the partial physical input, respectively.
The bare internal response in Fig.~\ref{fig:spatial_structural_manifestation}(c)
already contains a contribution from the learned neural organization,
including a response outside the directly stimulated region.

When reciprocal coupling to the collective field is included, the
manifestation of the learned structure is substantially enhanced, as shown
in Fig.~\ref{fig:spatial_structural_manifestation}(d). The collective
correction displayed in Fig.~\ref{fig:spatial_structural_manifestation}(e)
is obtained directly from the convolution in
Eq.~(\ref{eq:num_spatial_memory_reconstruction}). The spatial configurations
in panels (c)--(e) are evaluated at the input removal time $T=20$.

To quantify structural manifestation, we define the normalized structural
projection
\begin{equation}
q_A(t)
=
\frac{
(\mathbf s_A^Q)^T\delta\boldsymbol{\mathcal X}(t)
}{
(\mathbf s_A^Q)^T\mathbf s_A^Q
}.
\label{eq:num_spatial_overlap}
\end{equation}
Figure~\ref{fig:spatial_structural_manifestation}(f) shows the temporal
evolution of this quantity for the bare and collectively dressed responses.
At the time of input removal, the structural projection increases from
approximately $9.61\times10^{-4}$ in the bare system to $5.11\times10^{-3}$
in the collectively dressed system, corresponding to an enhancement by a
factor of approximately $5.32$.

To quantify structural manifestation outside the directly stimulated region,
we define
\begin{equation}
q_A^{\rm miss}(t)
=
\frac{
(\mathbf s_A^Q)^TP_{\rm miss}
\delta\boldsymbol{\mathcal X}(t)
}{
(\mathbf s_A^Q)^TP_{\rm miss}\mathbf s_A^Q
},
\label{eq:num_unobserved_structural_overlap}
\end{equation}
where $P_{\rm miss}=I-P_{\rm obs}$. As shown in
Fig.~\ref{fig:structural_persistence}(a), the collective dressing substantially
enhances the manifestation of the learned structure in the unobserved
region. At $t=T$, the corresponding structural projection increases from
approximately $4.68\times10^{-4}$ to $4.61\times10^{-3}$, corresponding to
an enhancement by a factor of approximately $9.85$.

For the present rank-one microscopic model, the collective correction is
parallel to the projected learned structure, as follows directly from
Eq.~(\ref{eq:num_spatial_memory_reconstruction}). Consequently, the
collective-mediated increments of the two normalized structural projections
satisfy
\begin{equation}
\begin{aligned}
\Delta q_A^{\rm miss}(t)
&=\Delta q_A(t)
\\
&=J_Ap_A\int_0^t ds\,
e^{-\lambda_A(t-s)}\delta\phi(s),
\end{aligned}
\label{eq:num_spatial_overlap_correction}
\end{equation}
where each increment denotes the difference between the collectively
dressed and bare responses. The larger relative enhancement in the
unobserved region therefore reflects its smaller bare structural response,
rather than a preferential collective coupling to that region.

The spatial alignment of the manifested configuration with the learned
structure is further quantified by
\begin{equation}
C_A(t)
=
\frac{
(\mathbf s_A^Q)^T\delta\boldsymbol{\mathcal X}(t)
}{
\|\mathbf s_A^Q\|
\|\delta\boldsymbol{\mathcal X}(t)\|
}.
\label{eq:num_structural_alignment}
\end{equation}
At $t=T$, the structural alignment increases from approximately $0.835$
for the bare response to $0.992$ for the collectively dressed response.
Thus, collective feedback enhances not only the amplitude of the learned
structural component but also the spatial alignment of the manifested
configuration with the learned pattern.

These results illustrate how the collective field enhances the
manifestation of a learned internal neural structure from incomplete
sensory information. The structural information itself is encoded in
the learned microscopic neural organization, whereas the collective
field modifies its dynamical expression. No additional image
reconstruction procedure is required, since the collective-mediated
spatial configuration follows directly from the vector memory kernel.

Having examined the manifestation of the learned spatial structure during
sensory stimulation, we now investigate its subsequent temporal
persistence using the same microscopic model and partial sensory driving.
After the removal of the external input at $t=T$, the combined dynamical
state evolves autonomously as
$\delta\mathbf Y(t)=e^{-\mathcal M_{\rm ord}(t-T)}\delta\mathbf Y(T)$
for $t\geq T$, following Eq.~(\ref{eq:num_exact_time_evolution}).

In the equivalent memory-kernel representation, the subsequent evolution
is governed by the collective field and the memory variables accumulated
during the preceding sensory stimulation. Although the external input
vanishes, the memory-mediated feedback remains dynamically active.

Structural alignment alone does not measure memory persistence, since a
configuration of vanishing amplitude can remain aligned with the learned
structure. Indeed, the bare structural alignment approaches unity during
post-stimulus relaxation because the active structural mode relaxes more
slowly than the remaining internal modes, with $\lambda_A<\gamma$.
Nevertheless, its structural amplitude ultimately vanishes.

Following the integrated structural persistence measure introduced in
Sec.~IV.C, we quantify temporal persistence after input removal through
\begin{equation}
\tau_A^{\rm str}
=
\int_T^\infty dt\,
\frac{q_A(t)}{q_A(T)}.
\label{eq:num_integrated_structural_persistence}
\end{equation}
This normalization separates the enhancement of temporal persistence
from the initial amplification of the structural response.

Figure~\ref{fig:structural_persistence}(b) compares the normalized
post-stimulus relaxation of the bare and collectively dressed structures
as a function of the elapsed time $t-T$. Both responses start from unity
at the time of input removal. For the bare internal response, the
normalized structural relaxation is exactly
$q_A^{(0)}(t)/q_A^{(0)}(T)=e^{-\lambda_A(t-T)}$ for $t\geq T$,
giving the integrated persistence time
$\tau_A^0=1/\lambda_A\simeq1.99$.

In contrast, the collectively dressed structural response contains the
slow relaxation mode generated by reciprocal coupling between the
collective field and the active internal structural mode. Its long-time
relaxation is governed by the smaller dressed relaxation rate $\gamma_-$
derived in Sec.~IV.B and used in the single-mode numerical analysis of
Sec.~V.B. For the present parameters, $\gamma_-\simeq0.0480$,
substantially smaller than the bare structural relaxation rate
$\lambda_A\simeq0.502$.

The integrated structural persistence time increases from
$\tau_A^0\simeq1.99$ to $\tau_A^{\rm ord}\simeq20.39$, corresponding to
an enhancement by a factor of approximately $10.23$. In contrast to a
permanent storage mechanism, the manifested structure eventually relaxes
in the present stable finite-dimensional system.

These results provide a controlled illustration of how collective memory
dynamics can be transferred to the spatial manifestation and temporal
persistence of a concrete internal neural configuration, thereby providing
a possible physical mechanism for transient structural memory.

\begin{figure*}[t]
\centering
\paperfigure[scale=0.6, trim=-0.8cm 4.0cm 0cm 0cm]{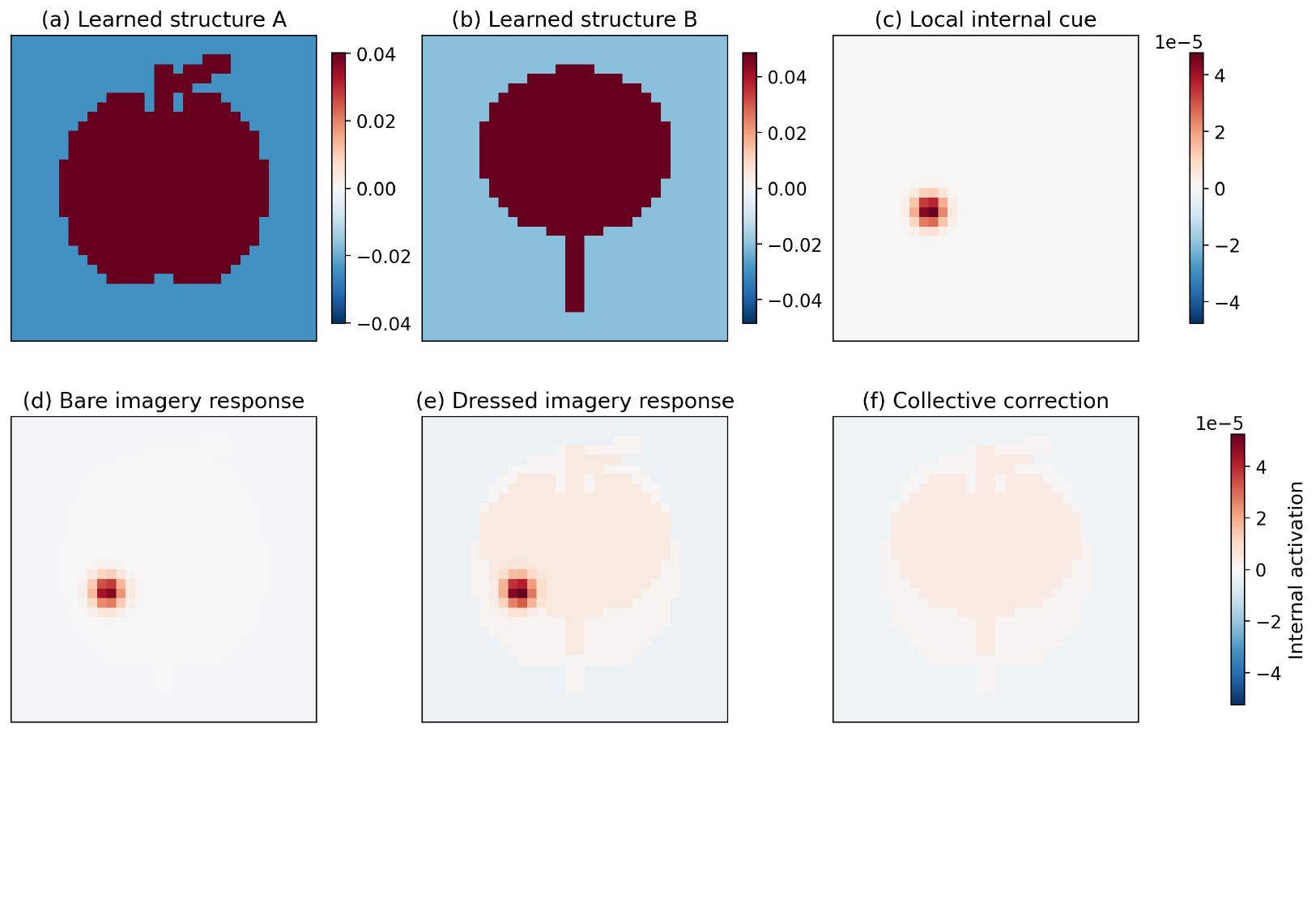}
\caption{Internally driven manifestation of learned spatial neural
structures in the absence of external sensory stimulation. The microscopic
neural system consists of $N=32\times32=1024$ neural degrees of freedom
with two learned spatial structures, constructed using Hebbian interactions
with learning strengths $J_A=0.45$ and $J_B=0.35$. The baseline relaxation
rate is $\gamma=1$, and the collective coupling is set to $J=1.1J_c$.
(a) Projected learned structure A (apple).
(b) Projected learned structure B (tree).
(c) Spatially localized internal neural cue applied during $0\leq t<T$,
with $T=20$, in the absence of external sensory input.
(d) Bare internal structural response
$\delta\boldsymbol{\mathcal X}_0(t)$.
(e) Collectively dressed internal structural response
$\delta\boldsymbol{\mathcal X}_{\rm ord}(t)
=\delta\boldsymbol{\mathcal X}_0(t)
+\Delta\boldsymbol{\mathcal X}_{\rm coll}(t)$.
(f) Collective-field-mediated structural correction
$\Delta\boldsymbol{\mathcal X}_{\rm coll}(t)
=\int_0^t ds\,\mathbf K_W(t-s)\delta\phi(s)$,
reconstructed directly from the vector memory kernel $\mathbf K_W(t)$
and the collective field perturbation $\delta\phi(t)$.
The spatial responses in panels (d)--(f) are evaluated at $t=T$
and displayed using a common color scale.
The collective field dynamics is calculated using the scalar memory
kernel $K_\Sigma(t)$, and the spatial structural response is reconstructed
through the vector memory kernel $\mathbf K_W(t)$, without an additional
image reconstruction algorithm. The structural overlap with pattern A
is enhanced by approximately a factor of $4.21$ relative to the bare
response.}
\label{fig:internally_driven_manifestation}
\end{figure*}

\begin{figure*}[t]
\centering
\paperfigure[scale=0.6, trim=0cm 3.5cm 0cm 0cm]{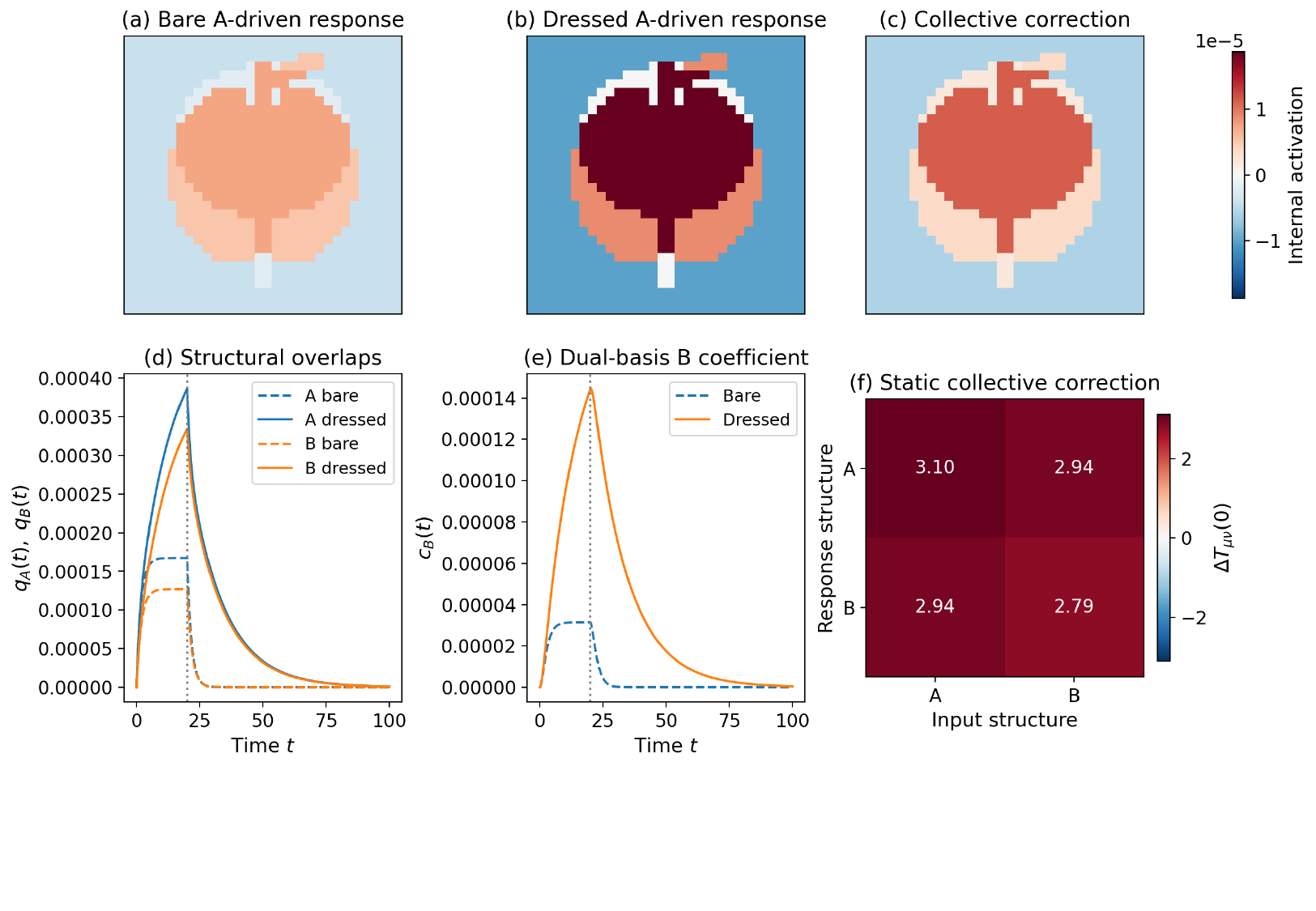}
\caption{Collective-field-mediated associative dynamics between two
learned spatial neural structures. The microscopic neural system and
learning parameters are identical to those in
Fig.~\ref{fig:internally_driven_manifestation}.
An internal driving signal aligned with the projected learned structure
A is applied during $0\leq t<T$, with $T=20$, without direct collective
forcing or an independent driving signal for structure B.
(a) Bare internal structural response
$\delta\boldsymbol{\mathcal X}_0(t)$ to the driving of structure A.
(b) Collectively dressed internal structural response
$\delta\boldsymbol{\mathcal X}_{\rm ord}(t)
=\delta\boldsymbol{\mathcal X}_0(t)
+\Delta\boldsymbol{\mathcal X}_{\rm coll}(t)$.
(c) Collective-field-mediated structural correction
$\Delta\boldsymbol{\mathcal X}_{\rm coll}(t)
=\int_0^t ds\,\mathbf K_W(t-s)\delta\phi(s)$,
reconstructed directly from the vector memory kernel $\mathbf K_W(t)$
and the collective field perturbation $\delta\phi(t)$.
The spatial responses in panels (a)--(c) are evaluated at $t=T$
and displayed using a common color scale.
(d) Temporal evolution of the structural overlaps $q_A(t)$ and
$q_B(t)$ for the bare and collectively dressed responses.
(e) Temporal evolution of the dual-basis coefficient $c_B(t)$,
obtained by accounting for the nonorthogonality of the two learned
structures through the Gram matrix.
(f) Static collective correction to the associative response matrix,
$\Delta\mathcal T_{\mu\nu}^{\rm coll}(0)$, with $\mu,\nu\in\{A,B\}$.
The vertical dotted lines in panels (d) and (e) indicate the time
of input removal.
The collective field dynamics is calculated using the scalar memory
kernel $K_\Sigma(t)$, and the spatial structural response is reconstructed
through the vector memory kernel $\mathbf K_W(t)$.
At $t=T$, the structural overlap with pattern B and its dual-basis
coefficient are enhanced by factors of approximately $2.63$ and $4.59$,
respectively, relative to the corresponding bare responses.}
\label{fig:collective_associative_dynamics}
\end{figure*}

\subsection{Internally driven manifestation and associative dynamics}

We next investigate the manifestation of learned internal neural structures in the
absence of external sensory stimulation. To this end, the spatial microscopic model
is extended to include two learned structures, $\mathbf s_A$ and $\mathbf s_B$,
representing an apple and a tree, respectively.

The reference microscopic relaxation operator is constructed as
\begin{equation}
L_0=\gamma I
-J_A\mathbf s_A\mathbf s_A^T
-J_B\mathbf s_B\mathbf s_B^T,
\label{eq:num_two_pattern_microscopic_model}
\end{equation}
where $\gamma=1$, $J_A=0.45$, and $J_B=0.35$. Both learned vectors are normalized
in the full neural space. The collective direction and the number of neural degrees
of freedom are identical to those in the preceding spatial calculations, and the
collective coupling is again set to $J=1.1J_c$.

For the structural analysis, the normalized projected learned directions are defined
as $\widehat{\mathbf s}_\mu^Q=Q\mathbf s_\mu/\|Q\mathbf s_\mu\|$, with
$\mu\in\{A,B\}$. Defining the collective overlaps $p_\mu=\mathbf e^T\mathbf s_\mu$,
the collective--internal coupling vector follows directly from the microscopic
relaxation operator as
$\mathbf c_Q=-QL_0\mathbf e=J_Ap_AQ\mathbf s_A+J_Bp_BQ\mathbf s_B$.

Unlike the single-pattern model considered in the preceding subsection, the collective
coupling now acts within a two-dimensional internal structural subspace spanned by
$Q\mathbf s_A$ and $Q\mathbf s_B$. Since these learned directions are not mutually
orthogonal, they do not individually constitute internal relaxation eigenmodes.
Diagonalization of the projected relaxation operator within this subspace yields two
orthonormal internal eigenvectors $\mathbf u_\alpha$ and their corresponding relaxation
rates $\lambda_\alpha$, with $\alpha=1,2$. The collective coupling coefficients are
$g_\alpha=\mathbf u_\alpha^T\mathbf c_Q$. All remaining internal directions relax
with the bare rate $\gamma$ and are decoupled from the collective field.

The scalar and vector memory kernels are therefore given exactly by
\begin{equation}
\begin{aligned}
K_\Sigma(t)
&=\Theta(t)\sum_{\alpha=1}^{2}
g_\alpha^2e^{-\lambda_\alpha t},
\\
\mathbf K_W(t)
&=\Theta(t)\sum_{\alpha=1}^{2}
g_\alpha\mathbf u_\alpha e^{-\lambda_\alpha t}.
\end{aligned}
\label{eq:num_two_pattern_memory_kernels}
\end{equation}
These kernels constitute the two-mode generalization of the single-pattern memory
kernels derived in the preceding subsection.

The collective field perturbation is calculated directly from the memory-dressed
collective equation, Eq.~(\ref{eq:num_spatial_collective_memory}). For a neural
driving signal $\mathbf F(t)$, the input projections are
$I_\phi(t)=\mathbf e^T\mathbf F(t)$ and
$b_\alpha(t)=\mathbf u_\alpha^T\mathbf F(t)$.
Introducing the auxiliary memory variables
\begin{equation}
\begin{aligned}
B_\alpha(t)
&=\int_0^t ds\,
e^{-\lambda_\alpha(t-s)}\delta\phi(s),
\\
D_\alpha(t)
&=\int_0^t ds\,
e^{-\lambda_\alpha(t-s)}b_\alpha(s),
\end{aligned}
\end{equation}
the collective memory dynamics is evaluated through the equivalent system
\begin{equation}
\begin{aligned}
\partial_t\delta\phi
={}&-\kappa\delta\phi
+\sum_{\alpha=1}^{2}g_\alpha^2B_\alpha
+\sum_{\alpha=1}^{2}g_\alpha D_\alpha+I_\phi,
\\
\partial_t B_\alpha
={}&\delta\phi-\lambda_\alpha B_\alpha,
\\
\partial_t D_\alpha
={}&b_\alpha-\lambda_\alpha D_\alpha.
\end{aligned}
\label{eq:num_two_pattern_memory_dynamics}
\end{equation}
Thus, the collective memory dynamics of the present microscopic model can be evaluated
exactly within the linearized regime using five dynamical variables. All five variables
are initially set to zero.

The collective-mediated spatial correction is reconstructed directly from the vector
memory kernel,
\begin{equation}
\begin{aligned}
\Delta\boldsymbol{\mathcal X}_{\rm coll}(t)
=\int_0^t ds\,\mathbf K_W(t-s)\delta\phi(s)
=\sum_{\alpha=1}^{2}
g_\alpha\mathbf u_\alpha B_\alpha(t).
\end{aligned}
\label{eq:num_two_pattern_memory_reconstruction}
\end{equation}
The bare internal structural response is
\begin{equation}
\begin{aligned}
\delta\boldsymbol{\mathcal X}_0(t)
=\sum_{\alpha=1}^{2}\mathbf u_\alpha D_\alpha(t)
+\int_0^t ds\,e^{-\gamma(t-s)}
\mathbf F_\perp(s),
\end{aligned}
\end{equation}
where $\mathbf F_\perp(t)=Q\mathbf F(t)
-\sum_{\alpha=1}^{2}\mathbf u_\alpha b_\alpha(t)$ denotes the internal driving
component orthogonal to the active structural subspace.

The collectively dressed response is then obtained as
$\delta\boldsymbol{\mathcal X}_{\rm ord}(t)
=\delta\boldsymbol{\mathcal X}_0(t)+\Delta\boldsymbol{\mathcal X}_{\rm coll}(t)$.
This memory-kernel representation is used directly to calculate the spatial and
temporal responses in Figs.~\ref{fig:internally_driven_manifestation} and
\ref{fig:collective_associative_dynamics}, while the full coupled dynamical operator
is retained only for independent numerical verification.

Figures~\ref{fig:internally_driven_manifestation}(a) and (b) show the two projected
learned structures. Instead of applying an external sensory input, a spatially localized
internal neural cue is introduced, as shown in
Fig.~\ref{fig:internally_driven_manifestation}(c). The internal driving signal is
chosen as $\mathbf F_{\rm int}(t)=h_{\rm int}(t)\mathbf f_{\rm loc}$, with a normalized
Gaussian spatial profile
$f_{\rm loc}(\mathbf r)\propto\exp[-|\mathbf r-\mathbf r_c|^2/\sigma^2]$,
where $\|\mathbf f_{\rm loc}\|=1$, $\mathbf r_c=(-0.38,0.15)$, and $\sigma=0.1$
in the normalized spatial coordinates. The internal driving amplitude is $10^{-4}$
during $0\leq t<T$, with $T=20$, and vanishes thereafter. The external sensory input
and the initial perturbations are set to zero.

Figures~\ref{fig:internally_driven_manifestation}(d) and (e) compare the bare and
collectively dressed internal structural responses at $t=T$. Although the applied
internal cue contains no complete spatial representation of the learned objects, the
collectively dressed response exhibits an extended configuration reflecting the
learned neural organization. The collective correction shown in
Fig.~\ref{fig:internally_driven_manifestation}(f) is reconstructed directly from
Eq.~(\ref{eq:num_two_pattern_memory_reconstruction}), isolating the spatial
contribution generated by the collective dynamical channel.

For the two-pattern model, the structural overlaps are defined as
$q_\mu(t)=(\widehat{\mathbf s}_\mu^Q)^T\delta\boldsymbol{\mathcal X}(t)$,
with $\mu\in\{A,B\}$. Unlike the normalized structural projection used in the
preceding single-pattern calculation, the present structural overlaps are defined
with respect to unit projected learned directions.

At the time of input removal, the structural overlap with learned direction A increases
from approximately $2.71\times10^{-5}$ in the bare system to $1.14\times10^{-4}$
in the collectively dressed system, corresponding to an enhancement by a factor of
approximately $4.21$.

These results illustrate that the same collective memory dynamics governing externally
driven sensory manifestation can also support the manifestation of learned neural
configurations through internal neural driving. No additional image reconstruction
procedure is required, since the collective-mediated spatial response is generated
directly through the vector memory kernel.

The present calculation illustrates a possible dynamical mechanism underlying mental
imagery. It does not, however, address the spontaneous generation of the internal
driving signal itself, nor does it establish a direct correspondence between the
manifested neural configuration and subjective visual experience.

Using the same two-pattern microscopic model, we now examine how the collective field
mediates dynamical interactions between different learned structures. An internal
driving signal aligned with the normalized projected learned direction A is applied
as $\mathbf F(t)=h_A(t)\widehat{\mathbf s}_A^Q$. The driving amplitude is $10^{-4}$
during $0\leq t<T$, with $T=20$, and vanishes thereafter. Since the driving direction
lies entirely within the internal subspace, $I_\phi(t)=\mathbf e^T\mathbf F(t)=0$.
The collective field is therefore excited indirectly through the effective driving
signal $I_{\rm eff}(t)=\sum_{\alpha=1}^{2}g_\alpha D_\alpha(t)$, with
$b_\alpha(t)=h_A(t)\mathbf u_\alpha^T\widehat{\mathbf s}_A^Q$.

The collective field generated by this internal driving subsequently feeds back into
the learned structural subspace through the vector memory kernel. In particular, the
collective-mediated response of learned direction B is
\begin{equation}
\begin{aligned}
\Delta q_B(t)
&=(\widehat{\mathbf s}_B^Q)^T
\Delta\boldsymbol{\mathcal X}_{\rm coll}(t)
\\
&=\int_0^t ds\,
(\widehat{\mathbf s}_B^Q)^T
\mathbf K_W(t-s)\delta\phi(s).
\end{aligned}
\label{eq:num_associative_memory_response}
\end{equation}
This expression provides the direct time-domain counterpart of the collective-mediated
associative response derived in Sec.~IV.D.

Figures~\ref{fig:collective_associative_dynamics}(a) and (b) show the bare and
collectively dressed spatial responses to the driving of structure A. The collective
correction in Fig.~\ref{fig:collective_associative_dynamics}(c) is reconstructed
directly from the vector memory kernel, as in the internally driven manifestation
calculation.

The temporal evolution of the structural overlaps $q_A(t)$ and $q_B(t)$ is shown in
Fig.~\ref{fig:collective_associative_dynamics}(d). The collectively dressed response
exhibits enhanced activation of both learned structures and prolonged temporal
persistence following the removal of the driving signal.

In contrast to the orthogonal internal eigenmodes considered in
Fig.~\ref{fig:two_mode_dressing}, the two spatial learned structures are not mutually
orthogonal. Their normalized projected overlap is approximately $0.6505$. Consequently,
driving structure A also produces a nonzero input projection onto structure B, even
in the absence of an independent driving signal for B. The structural overlap $q_B(t)$
alone therefore does not uniquely distinguish the contribution of structure B from
that of structure A.

Following the dual-basis construction introduced in Sec.~IV.D, we define the structural
matrix $\mathsf S=(\widehat{\mathbf s}_A^Q,\widehat{\mathbf s}_B^Q)$ and its Gram
matrix $\mathsf D=\mathsf S^T\mathsf S$. The coefficients of the least-squares
projection onto the two learned structural directions are then
\begin{equation}
\begin{pmatrix}
c_A(t)\\
c_B(t)
\end{pmatrix}
=
\mathsf D^{-1}\mathsf S^T
\delta\boldsymbol{\mathcal X}(t).
\label{eq:num_dual_structural_projection}
\end{equation}
These dual-basis coefficients distinguish the contributions of the two nonorthogonal
templates within their common structural subspace.

Figure~\ref{fig:collective_associative_dynamics}(e) shows the temporal evolution of
the coefficient $c_B(t)$. At the time of input removal, the collective dressing
enhances the structural overlap $q_B$ by a factor of approximately $2.63$, while the
corresponding dual-basis coefficient is enhanced by a factor of approximately $4.59$.
The enhancement of the dual-basis coefficient indicates that the collective
contribution is not merely an amplification of structure A projected onto the
nonorthogonal direction B.

The static associative response matrices provide a complementary quantitative
characterization of the collective contribution. Introducing the integrated vector
memory kernel projected onto each learned direction as
$a_\mu=(\widehat{\mathbf s}_\mu^Q)^T\int_0^\infty dt\,\mathbf K_W(t)
=\sum_{\alpha=1}^{2}(g_\alpha/\lambda_\alpha)
(\widehat{\mathbf s}_\mu^Q)^T\mathbf u_\alpha$,
the static collective correction derived in Sec.~IV.D reduces to
\begin{equation}
\Delta\mathcal T_{\mu\nu}^{\rm coll}(0)
=
\chi_{\rm ord}(0)a_\mu a_\nu.
\label{eq:num_static_memory_association}
\end{equation}
Thus, the static associative correction is determined by the collective susceptibility
and the integrated vector memory kernel projected onto the learned structural
directions.

For the present microscopic model, the bare structural response, the collective
correction, and the resulting dressed associative response are approximately
\begin{equation}
\begin{aligned}
\mathcal T^0(0)
&\simeq
\begin{pmatrix}
1.674 & 1.270\\
1.270 & 1.637
\end{pmatrix},
\\[4pt]
\Delta\mathcal T^{\rm coll}(0)
&\simeq
\begin{pmatrix}
3.104 & 2.941\\
2.941 & 2.788
\end{pmatrix},
\\[4pt]
\mathcal T^{\rm ord}(0)
&\simeq
\begin{pmatrix}
4.777 & 4.211\\
4.211 & 4.424
\end{pmatrix}.
\end{aligned}
\label{eq:num_static_collective_association}
\end{equation}
The nonvanishing off-diagonal collective correction shown in
Fig.~\ref{fig:collective_associative_dynamics}(f) quantifies the additional associative
response generated by reciprocal coupling through the collective field. Both the
time-dependent spatial correction and the static associative response are therefore
determined by the same vector memory kernel.

The static collective contribution retains the rank-one structure derived in
Secs.~III and IV. Thus, although a single collective channel can mediate interactions
among multiple learned structures, it cannot generate arbitrary independent associative
relations. More general context-dependent and selective associative dynamics may
require multiple collective channels or nonlinear state-dependent interactions.

Taken together, the numerical results in Figs.~\ref{fig:single_mode_dressing}--
\ref{fig:collective_associative_dynamics} illustrate a continuous progression from the
elementary collective dressing of individual relaxation modes to the collective
organization of concrete spatial neural structures.

The same microscopic coupling coefficients generate both the scalar memory kernel
governing the collective field dynamics and the vector memory kernel governing the
collective-mediated structural response. Consequently, structural manifestation,
temporal persistence, internally driven reactivation, and associative responses can
be examined within a common dynamical framework without introducing independent
phenomenological mechanisms for each process.

The learned microscopic interactions determine the available structural configurations
and their coupling to neural driving, whereas the collective field modifies their
dynamical manifestation, persistence, and mutual interactions through reciprocal
memory feedback.

These controlled calculations establish the internal consistency and physical
consequences of the proposed collective structural dynamics. The numerical
equivalence of the memory-kernel reconstruction and the full coupled dynamics,
as well as the validity of the linear-response approximation for the spatial
models, are examined in the Supplementary Material (Figs.~S1 and S2).
The identification of these mechanisms with cognitive phenomena in biological
or artificial neural systems remains a subject for further quantitative investigation.

\section{Discussion}
\label{sec:discussion}

\textit{Cognitivity as an emergent collective physical property.---}
The central proposition of the present work is that cognition is a manifestation
of an emergent collective physical property of interacting neural systems, which
we term cognitivity. This physical interpretation distinguishes the emergence
of the collective property itself from the particular phenomena manifested within
the collectively organized system.

A corresponding distinction is fundamental in condensed matter physics.
Superconductivity is not identical to zero electrical resistance or the Meissner
effect. Rather, these phenomena are physical manifestations of the collective
state established through the organization of microscopic electronic degrees of
freedom. The superconducting order parameter characterizes this collective state,
while its observable manifestations are determined by the dynamics and responses
of the underlying physical system.

Analogously, the macroscopic cognitive field is not itself a visual image, a
sensory object, or a particular thought. It characterizes the collective
organization of the neural system, whereas the particular content of cognition
arises from the dynamical manifestation of its internal neural structures.
The formation of collective order does not introduce a separate source of
sensory information but modifies the physical response through which learned
neural structures are excited, maintained, and reorganized.

The present framework therefore does not replace established neuroscientific
descriptions of sensory processing, neural representations, or synaptic plasticity.
Rather, these microscopic and mesoscopic structures constitute the physical basis
from which collective cognitive phenomena may emerge. Within the proposed
interpretation, sensory perception is the dynamical manifestation of sensory
neural structures within a system possessing cognitivity, rather than the
presentation of neural representations to an additional internal observer.

\medskip
\textit{Complementary collective and structural dynamics.---}
A central theoretical result of the present work is that the memory dynamics
of the collective field and the structural dynamics of the internal neural
degrees of freedom arise from two complementary reductions of the same coupled
dynamical system. Eliminating the internal relaxation modes generates the scalar
memory self-energy $\Sigma(z)=\mathbf{g}^{T}G_0(z)\mathbf{g}$, whereas eliminating
the collective field perturbation around the established ordered state generates
the matrix-valued dynamical interaction
$V_{\mathrm{ord}}(z)=\mathbf{g}\mathbf{g}^{T}/(z+\kappa)$.

The physical connection between these complementary descriptions is expressed
by the collectively dressed internal propagator,
\begin{equation}
\begin{aligned}
\mathsf G_{\mathrm{ord}}(z)
=G_0(z)+G_0(z)\mathbf{g}\chi_{\mathrm{ord}}(z)
\mathbf{g}^{T}G_0(z).
\end{aligned}
\label{eq:discussion_collective_structure}
\end{equation}
The same memory-dressed collective susceptibility that governs the temporal
response of the macroscopic field thus mediates effective dynamical interactions
between the internal neural modes. Temporal memory and structural manifestation
are not independent mechanisms introduced into the neural system but complementary
consequences of its underlying collective dynamics.

The distinction between the two descriptions is nevertheless essential. The
scalar memory self-energy contracts the internal mode structure into a weighted
relaxation-rate spectrum, whereas the structural propagator retains the
mode-resolved dynamics and, upon reconstruction in the original neural space,
the corresponding eigenvector organization. Consequently, the existence of
long-time memory alone does not determine which neural structures persist or
become manifested.

The resulting cognitive manifestation equation,
\begin{equation}
\delta\boldsymbol{\mathcal X}(z)
=
\mathsf R_{\mathrm{ord}}(z)\mathbf{I}(z),
\label{eq:discussion_cognitive_manifestation}
\end{equation}
provides a direct connection between the established collective state and the
dynamical response of learned internal neural structures. The decomposition
$\mathsf R_{\mathrm{ord}}=\mathsf R_0+\Delta\mathsf R_{\mathrm{coll}}$
distinguishes the intrinsic learned neural response from the additional response
mediated by collective feedback.

Learning reorganizes the internal relaxation spectrum, eigenvectors, and
couplings to the collective field, while collective dynamics modifies the
physical response through which these learned structures are manifested.
The macroscopic collective state can therefore remain established while its
internal neural configurations undergo continuous dynamical changes.

The numerical results presented in Sec.~\ref{sec:numerical_structural_dynamics}
illustrate how collective coupling can modify the amplitude, temporal persistence,
and cross-mode organization of internal neural structures. In particular,
infrared spectral organization can substantially enhance the collective
contribution to the structural response even when the static restoring
coefficient of the ordered collective state remains finite.

Within this framework, sensory perception, structural persistence, mental
imagery, and associative dynamics can be investigated through the same underlying
structural response theory, with their distinctions arising from the origin
of the excitation, the initial neural configuration, and the organization of
the internal degrees of freedom. A complete theory of higher cognition,
however, additionally requires a description of nonlinear internal dynamics,
the generation of internal driving signals, and the adaptive reorganization
of neural connectivity.

\medskip
\textit{Relation to artificial neural systems.---}
Related dynamical structures have been observed in artificial neural systems.
Our spectral studies of Transformers and Mamba revealed infrared organization
of relaxation modes and broad distributions of computational relaxation scales
\cite{chae2026}. These observations indicate that complex
neural architectures can develop distributed slow dynamical modes through
learning, providing a possible dynamical basis for temporal persistence across
a broad range of scales.

Furthermore, the implementation of recurrent collective feedback in Cognitive
Field Networks demonstrated the possibility of content-dependent persistence
within the internal dynamics of artificial neural systems. The
present theory provides a structural interpretation of such feedback processes.
In addition to modifying the temporal response of a collective variable,
collective feedback can modify the dynamical response of the internal degrees
of freedom that carry particular information structures.

This distinction is important because the persistence of information requires
not merely a slowly relaxing collective amplitude but the preservation or
reconstruction of the internal structures associated with that information.
The spectral organization and recurrent feedback investigated in artificial
neural systems are therefore relevant to the complementary temporal and
structural mechanisms developed in the present theory.

Nevertheless, computational relaxation scales should be distinguished from
physical relaxation times in biological neural systems. Moreover, the observation
of infrared spectral organization or content-dependent persistence does not
by itself establish spontaneous collective order, cognitivity, or sensory
experience. Establishing such collective physical properties requires additional
measurements of the collective response, the mode-resolved structural dynamics,
and their mutual coupling.

\medskip
\textit{Physical implications and experimental directions.---}
The present framework suggests a direction for experimental investigations
of biological neural systems. Rather than examining neural activation patterns
alone, one may investigate how these patterns are dynamically modified by the
collective organization of the neural system. The theory identifies three
complementary physical quantities: the collective order parameter, the
memory-dressed collective susceptibility, and the mode-resolved structural
response.

A specific prediction of the present single-channel reciprocal model is the
factorized structure of the collective contribution to the internal propagator
in Eq.~(\ref{eq:discussion_collective_structure}). At each frequency, this
contribution has rank at most one and connects the collective susceptibility
to the effective interactions between internal neural modes. This relationship
provides a quantitative signature of collective-field-mediated structural
dynamics within the assumptions of the model.

Controlled perturbations of neural activity, combined with measurements of
the collective response and the subsequent evolution of internal neural
configurations, may provide a means of investigating this relationship.
Comparisons under controlled modifications of collective feedback, while
accounting for changes in the intrinsic neural dynamics, may help distinguish
the learned structural response from its collective contribution.

The present analysis is developed primarily within a scalar collective-field
description with reciprocal internal dynamics and a linear structural response
around an established ordered state. Biological neural systems may require
multiple collective channels, nonreciprocal interactions, spatially distributed
fields, and nonlinear internal dynamics. Extending the present formulation to
these more general conditions, and establishing the physical relationship
between collective neural organization and sensory phenomena, constitute
important directions for future investigations.

Sensory perception is not a phenomenon that emerged with higher intelligence,
but one of the most elementary cognitive phenomena in nature. Its physical
origin may be sought in the collective organization of interacting neural
degrees of freedom, just as the origins of other emergent physical properties
are sought in the collective organization of their microscopic constituents.

Within this perspective, cognitivity is the proposed emergent collective
physical property, the cognitive field is its macroscopic order parameter,
and cognition is its dynamical manifestation. Sensory perception, imagery,
memory, and higher cognitive phenomena may thus be investigated within a
unified physical framework. The ultimate objective of Cognitive Field Theory
is not merely to describe the collective dynamics of neural systems, but to
understand cognition itself as a natural physical phenomenon.

\section{Conclusion}
\label{sec:conclusion}

In the present work, we have developed a physical framework for understanding cognition
as the dynamical manifestation of an emergent collective physical property of interacting
neural systems, termed cognitivity. Starting from the microscopic collective organization
established in Part I, we distinguished the emergence of collective order from the
manifestation of concrete cognitive phenomena within the established collective state.

The theoretical framework is based on two complementary reductions of the coupled
dynamics between the macroscopic collective field and the internal relaxation modes.
Eliminating the internal modes yields the memory-dressed collective field dynamics,
whereas eliminating the collective field perturbation generates effective dynamical
interactions between the internal modes. The latter reduction leads to a collectively
dressed structural propagator and the cognitive manifestation equation,
\(
\delta\boldsymbol{\mathcal X}(z)
=
\mathsf R_{\mathrm{ord}}(z)\mathbf{I}(z).
\)
This equation establishes a physical connection between the learned internal organization
of the neural system, its collective dynamics, and the dynamical manifestation of
particular neural structures.

The numerical results demonstrate, within the models considered here, that collective
coupling can enhance the structural response, extend its temporal persistence, and
mediate dynamical interactions between distinct learned structures. Furthermore,
infrared spectral organization can substantially enhance the collective contribution
to the internal structural response without requiring the static restoring coefficient
of the ordered collective state to vanish. These results connect the temporal organization
established in Part I to the structural dynamics developed in Part II.

Within the proposed physical interpretation, cognitivity is the emergent collective
physical property, the cognitive field is its macroscopic order parameter, and cognition
is its dynamical manifestation through the internal neural degrees of freedom. Sensory
perception, structural persistence, mental imagery, and associative dynamics can thus
be investigated within a unified physical framework. Establishing the correspondence
between these collective structural dynamics and biological cognitive phenomena remains
an essential direction for experimental investigation.

The ultimate objective of Cognitive Field Theory is to understand cognition itself
as a natural physical phenomenon.

\medskip
\emph{Acknowledgements}---This work was partially supported by the Institute of Information
\& Communications Technology Planning \& Evaluation (IITP) grant 
funded by the Korea government (MSIT) (IITP-RS-2025-02214780).


\clearpage
\onecolumngrid

\setcounter{section}{0}
\setcounter{subsection}{0}
\setcounter{equation}{0}
\setcounter{figure}{0}
\setcounter{table}{0}

\renewcommand{\thesection}{S\arabic{section}}

\renewcommand{\thesubsection}{\thesection.\arabic{subsection}}

\numberwithin{equation}{section}
\renewcommand{\theequation}{S\arabic{section}.\arabic{equation}}

\renewcommand{\thefigure}{S\arabic{figure}}
\renewcommand{\thetable}{S\arabic{table}}

\setcounter{secnumdepth}{2}

\begin{center}
{\large\bfseries
Supplementary Materials
}
\end{center}

\section{Microscopic construction and numerical projection}
\label{app:construction}

This supplement documents the computational procedures underlying Figs.~5--11 of Part II.
The theoretical reductions are given in Secs.~II and III of the main text, and the numerical
models and physical results in Sec.~V. Here we retain only the formulas needed to specify
implementation, numerical stability, and reproducibility. Code excerpts use NumPy and SciPy;
plotting, command-line parsing, and file output are omitted.

\subsection{Discretization of the reference relaxation spectrum}

For Fig.~7, the normalized spectral density of main-text Eq.~(141) is discretized using
$N=2048$, $\beta=0$, $\lambda_{\rm IR}=10^{-5}$, $\lambda_{\max}=10$, and
$\Lambda_{\rm UV}=0.5$. A logarithmic integration grid of 30001 points is used to construct
the cumulative spectral weight. In the weighted discretization used for the figure, each
logarithmic bin is represented by its geometric midpoint and its integrated weight $A_\nu$.
The alternative equal-weight discretization places the rates at midpoint quantiles of the
same cumulative distribution. The following routine implements both choices.

\begin{lstlisting}
def modes(n, lo, hi, beta, uv, power=2, weighted=True):
    grid = np.geomspace(lo, hi, 30001)
    f = grid**beta * np.exp(-(grid/uv)**power)
    cdf = np.r_[0., cumulative_trapezoid(f, grid)]
    cdf /= cdf[-1]
    if weighted:
        edges = np.geomspace(lo, hi, n+1)
        return (np.sqrt(edges[:-1]*edges[1:]),
                np.diff(np.interp(edges, grid, cdf)))
    return (np.interp((np.arange(n)+.5)/n, cdf, grid),
            np.full(n, 1/n))
\end{lstlisting}

In the reference eigenbasis, $L_0=\operatorname{diag}(\lambda_\nu)$ and
$e_\nu=\sqrt{A_\nu/A_c}$, where $A_c=\sum_\nu A_\nu=1$ in this construction.
This realizes the prescribed collective-channel spectral measure without assuming that the
projected rates or couplings coincide with the reference rates or weights.

\subsection{Householder projection and microscopic coupling}

Rather than diagonalizing the embedded matrix $QL_0Q$, which contains an artificial zero
eigenvalue along $\bm e$, we construct an orthonormal basis $H$ of the complementary
subspace. For the collective directions used here, the Householder vector is
$\bm v=(\bm e+\bm e_1)/\|\bm e+\bm e_1\|$, where $\bm e_1$ is the first coordinate
unit vector. The last $N-1$ columns of $I-2\bm v\bm v^{\mathsf T}$ form $H$.
The following implementation applies to a dense reference operator; for Fig.~7 the product
$L_0H$ is evaluated by row-wise multiplication with the reference rates.

\begin{lstlisting}
def project(L0, e):
    v = e.copy()
    v[0] += 1
    v /= np.linalg.norm(v)
    H = -2*np.outer(v, v[1:])
    H[1:, :] += np.eye(len(e)-1)
    lam, R = eigh(H.T @ L0 @ H)
    U = H @ R
    g = -U.T @ L0 @ e
    return lam, g, U
\end{lstlisting}

The identities $H^{\mathsf T}H=I_Q$, $HH^{\mathsf T}=Q$, and $U^{\mathsf T}U=I_Q$
provide basis checks. The coupling norm satisfies the independent sum rule
\begin{equation}
 \bm g^{\mathsf T}\bm g=\bm e^{\mathsf T}L_0^2\bm e-r_0^2.
\end{equation}
For a general collective direction close to $-\bm e_1$, the sign of the Householder shift
should be chosen to avoid cancellation; the positive directions used in these calculations
do not encounter this case.

\subsection{Spatial templates and prescribed learned interactions}

The spatial models use a $32\times32$ grid with coordinates in $[-1,1]$. The apple and tree
are binary masks, flattened in row-major order and normalized to unit Euclidean norm.
The following excerpt reproduces the geometrical construction used in Figs.~8--11.

\begin{lstlisting}
y, x = np.mgrid[-1:1:complex(32), -1:1:complex(32)]
body = ((((x-.22)/.48)**2+(y/.65)**2 < 1) |
        (((x+.22)/.48)**2+(y/.65)**2 < 1))
body &= ~((abs(x)<.12) & (y<-.51))
stem = (abs(x)<.045) & (y<-.48) & (y>-.85)
leaf = ((x-.22)/.24)**2+((y+.77+.35*(x-.22))/.09)**2 < 1
apple = (body | stem | leaf).astype(float)
tree = (((abs(x)<.09) & (y>.05) & (y<.85)) |
        ((x/.65)**2+((y+.25)/.57)**2 < 1))
def unit(a):
    a = np.asarray(a, dtype=float).ravel()
    return a/np.linalg.norm(a)
sA, sB = unit(apple), unit(tree)
e = np.ones(sA.size)/np.sqrt(sA.size)
L0 = np.eye(sA.size)-.8*np.outer(sA,sA)
# Two-pattern model:
L02 = (np.eye(sA.size)-.45*np.outer(sA,sA)
       -.35*np.outer(sB,sB))
\end{lstlisting}

The interactions include diagonal entries and are prescribed Hebbian operators, not the
outcome of an iterative learning simulation. The collective interaction is separate from
these reference operators. The physical input is projected only after the spatial mask or
internal cue has been applied.

\section{Numerical algorithms for collective structural dressing}
\label{app:algorithms}

\subsection{Single-mode impulse response}

For Fig.~5, the analytic two-dimensional response is evaluated directly. Close to the
stability boundary, subtracting the discriminant from the trace can lose precision.
The smaller rate is instead obtained from the determinant divided by the larger rate.
This avoids cancellation in the eigenvalue subtraction, although the determinant itself
can still lose relative accuracy extremely close to the boundary.

\begin{lstlisting}
def response(t, lam, kappa, g):
    d = np.hypot(kappa-lam, 2*g)
    gp = (kappa+lam+d)/2
    gm = (kappa*lam-g*g)/gp
    if d == 0:
        return np.exp(-lam*t), np.zeros_like(t), gm, gp
    cm = (gp-lam)/d
    slow, fast = np.exp(-gm*t), np.exp(-gp*t)
    return cm*slow+(1-cm)*fast, g/d*(slow-fast), gm, gp
\end{lstlisting}

The first two returned arrays are the internal and collective responses to a unit initial
internal excitation. The rates are positive for the stable couplings used in the figure.
An independent DOP853 integration of the two coupled equations provides a time-domain check.

\subsection{Two-mode response and resolvent verification}

For Fig.~6, the symmetric three-dimensional relaxation matrix is diagonalized once for
each coupling. The response to the initial condition $(0,1,0)^{\mathsf T}$ is evaluated
by spectral exponentiation. The rank-one formula of main-text Eq.~(58) is implemented
without iterating a Dyson series.

\begin{lstlisting}
M = np.diag([kappa, la, lb])
g = np.array([ga, gb])
M[0,1:] = M[1:,0] = -g
rates, V = eigh(M)
Y = V @ (V[1,:,None]*np.exp(-rates[:,None]*t))

def propagators(z, lam, g, kappa):
    D = 1/(z+lam)
    chi = 1/(z+kappa-np.dot(g*g,D))
    w = D*g
    return np.diag(D), np.diag(D)+chi*np.outer(w,w)

inv_err = 0.
for z in np.r_[0., np.geomspace(1e-4,100.,80),
               1j*np.geomspace(1e-4,100.,80)]:
    _, G = propagators(z,np.array([la,lb]),g,kappa)
    direct = np.linalg.inv(z*np.eye(3)+M)[1:,1:]
    inv_err = max(inv_err,np.max(np.abs(G-direct)))
\end{lstlisting}

The test samples 161 Laplace arguments, including zero and imaginary arguments. The outer
product is bilinear, not Hermitian: the resolvent of a real symmetric relaxation operator
is complex symmetric at complex $z$. A separate DOP853 integration checks the impulse
trajectory. These checks test the implementation of the resummation rather than its
physical applicability.

\subsection{Multimode structural dressing and integrated response}

For Fig.~7, the static correction and diagonal integrated response times in main-text
Eqs.~(142)--(144) are evaluated by elementwise operations and a rank-one outer product.
The static restoring coefficient is denoted by \texttt{gap} in the code; it is not the
smallest eigenvalue of the full relaxation matrix.

\begin{lstlisting}
Sigma0 = np.sum(g*g/lam)
gap = kappa-Sigma0
h = g/lam
moment = h @ h
delta = np.outer(h,h)/gap
tau = 1/lam+h*h/gap
M = np.diag(np.r_[kappa,lam])
M[0,1:] = M[1:,0] = -g
rates,V = eigh(M)
A = int(np.argmax(g*g/lam))
Y = V @ (V[A+1,:,None]*np.exp(-rates[:,None]*t))
tau_eig = (V[1:]**2) @ (1/rates)
err_tau = np.max(abs(tau_eig-tau)/tau)
\end{lstlisting}

The source mode is selected by the largest contribution to the static self-energy, not
by the smallest rate. The integrated diagonal response is independently evaluated from
the full dressed eigenbasis, as shown in the final two lines. The implementation also
compares two columns of the full resolvent at zero and at three imaginary arguments with
the rank-one formula, and checks the static restoring coefficient against $2u\phi_0^2$.

\subsection{Infrared scan without repeated matrix diagonalization}

The reference spectral moments $M_j=\sum_\nu A_\nu/\lambda_\nu^j$ permit the trace of
the static correction to be computed without constructing the projected operator for
each cutoff. Differentiating the reference susceptibility identity at zero gives
\begin{equation}
 -\Sigma'(0)=\frac{A_c M_2}{M_1^2}-1
 =\frac{\operatorname{Var}_p(1/\lambda_\nu)}
 {\langle1/\lambda_\nu\rangle_p^2},\qquad p_\nu=A_\nu/A_c.
\end{equation}
This identity also supplies an independent check of the projected sum
$\sum_\alpha g_\alpha^2/\lambda_\alpha^2$. In the scan, the static inverse susceptibility
is held fixed at the value of the reference $\beta=0$ model, rather than recomputed at
fixed $J/J_c$ for every spectrum.

\begin{lstlisting}
cuts = np.geomspace(1e-7,1e-2,32)
scan = []
for beta in [-.5,-.25,0.,.25,.5]:
    for lo in cuts:
        l,w = modes(2048,lo,10.,beta,.5)
        m1 = np.sum(w/l)
        m2 = np.sum(w/l**2)
        q = max(0.,w.sum()*m2/m1**2-1)
        scan.append((beta,lo,q,q/gap,1/m1))
\end{lstlisting}

The nonnegative clipping guards against roundoff in the variance identity. The continuum
infrared scaling discussed in the main text is asymptotic; the scan does not establish
that $\beta=0$ maximizes the correction at every finite cutoff.

\section{Direct solution of the coupled dynamics}
\label{app:direct}

We provide numerical validation of the memory-kernel representation used in Figs.~8--11 of
Part II. The comparison concerns the same learned microscopic operators, stationary ordered
states, and driving protocols. It tests the numerical implementation of the exact linear
reduction and, separately, the accuracy of linearization about the ordered state.

\subsection{Microscopic models and driving protocols}

The spatial operators are those constructed in Sec.~\ref{app:construction}, with
$\gamma=A_c=u=1$, $J=1.1J_c$, and the positive stationary branch of main-text Eq.~(20).
The restoring coefficient is evaluated from main-text Eq.~(26). Both numerical methods
use the same ordered-state parameters.
All perturbations initially vanish. The force is $\bm F(t)=h\bm f\,\mathbf 1_{[0,T)}(t)$,
with $T=20$. The three choices of $\bm f$ are the left-half masked apple template,
a unit-normalized Gaussian centered at $(-0.38,0.15)$ with width parameter $0.10$
(in the convention $\exp[-|\bm r-\bm r_c|^2/0.10^2]$), and the normalized projected
apple template $Q\bm s_A/\|Q\bm s_A\|$, respectively. The original amplitudes are
$10^{-3}$, $10^{-4}$, and $10^{-4}$. The time grids contain 1001 uniformly spaced
samples over $[0,150]$ or $[0,100]$ for the single- or two-pattern models, respectively,
with the switching time inserted when necessary.

\subsection{Full coupled matrix solution}

The direct reference calculation uses the full $N$-dimensional matrix of main-text
Eq.~(56) and the exact pulse solution of Eq.~(134). With $V_{\rm ord}$ its orthogonal
eigenvector matrix and $\gamma_n$ its positive eigenvalues, the pulse factor is
\begin{equation}
 a(\gamma_n,t)=\frac{1-e^{-\gamma_n\min(t,T)}}{\gamma_n}
 e^{-\gamma_n\max(t-T,0)}.
\end{equation}
The use of \texttt{expm1} avoids subtractive cancellation for small $\gamma_n t$.

\begin{lstlisting}
def pulse_response(t,rates,V,force,T):
    f = -np.expm1(-rates[:,None]*np.minimum(t,T))
    f /= rates[:,None]
    f *= np.exp(-rates[:,None]*np.maximum(t-T,0))
    return V @ ((V.T @ force)[:,None]*f)
\end{lstlisting}

With $\bm b=U^{\mathsf T}h\bm f$, $I_\phi=\bm e^{\mathsf T}h\bm f$, and $\delta\bm X^{\rm dir}$
 the internal components of the direct pulse solution, the bare and dressed internal responses and their difference are
\begin{align}
 \delta\boldsymbol{\mathcal X}_0^{\rm dir}&=U\operatorname{diag}[a(\lambda_\alpha,t)]\bm b,\\
 \delta\boldsymbol{\mathcal X}_{\rm ord}^{\rm dir}&=U\delta\bm X^{\rm dir},\\
 \Delta\boldsymbol{\mathcal X}_{\rm coll}^{\rm dir}&=
 \delta\boldsymbol{\mathcal X}_{\rm ord}^{\rm dir}-\delta\boldsymbol{\mathcal X}_0^{\rm dir}.
\end{align}
This reference calculation uses the full $N$-dimensional coupled eigensystem and does not
require a time-stepping approximation to the linear pulse response.

\section{Reduced memory dynamics and structural reconstruction}
\label{app:memory}

\subsection{Exact active-subspace reduction}

For these low-rank Hebbian operators, the active internal subspace is
$\mathcal H=\operatorname{span}\{Q\bm s_\mu\}$. Indeed, on the range of $Q$,
\begin{align}
 L_Q&=\gamma I_Q-\sum_\mu J_\mu(Q\bm s_\mu)(Q\bm s_\mu)^{\mathsf T},\\
 \bm c_Q&=\sum_\mu J_\mu(\bm e^{\mathsf T}\bm s_\mu)Q\bm s_\mu.
\end{align}
The orthogonal complement of $\mathcal H$ within the internal space has relaxation rate
$\gamma$ and zero collective coupling. An orthonormal basis of $\mathcal H$ is obtained
by singular-value decomposition of the normalized projected templates, retaining singular
values greater than $10^{-12}$ times the largest singular value. Diagonalizing the restricted
operator yields $m=1$ or $2$ active eigenvectors, collected in $U_m$, with rates
$\lambda_\alpha$ and couplings $g_\alpha$. The reduced static self-energy is calculated
independently from these active modes and checked against the full result.

\subsection{Auxiliary-variable representation of the memory integrals}

For zero initial perturbations the scalar and vector kernels are
\begin{align}
 K_\Sigma(t)&=\Theta(t)\sum_{\alpha=1}^m g_\alpha^2e^{-\lambda_\alpha t},\\
 \bm K_W(t)&=\Theta(t)\sum_{\alpha=1}^m g_\alpha\bm u_\alpha e^{-\lambda_\alpha t}.
\end{align}
Define the two sets of auxiliary integrals
\begin{align}
 B_\alpha(t)&=\int_0^t e^{-\lambda_\alpha(t-s)}\delta\phi(s)\,\dd s,\\
 D_\alpha(t)&=\int_0^t e^{-\lambda_\alpha(t-s)}b_\alpha(s)\,\dd s.
\end{align}
The reduced memory equation is exactly equivalent to
\begin{align}
 \partial_t\delta\phi&=-\kappa\delta\phi+\sum_{\alpha=1}^m
 (g_\alpha^2 B_\alpha+g_\alpha D_\alpha)+I_\phi(t),\\
 \partial_t B_\alpha&=\delta\phi-\lambda_\alpha B_\alpha,\\
 \partial_t D_\alpha&=b_\alpha(t)-\lambda_\alpha D_\alpha.
\end{align}
The initial values of all auxiliary variables vanish. The system contains $1+2m$ variables
and is integrated with the adaptive RK45 solver in SciPy, separately before and after the
switching time. The relative tolerance is $10^{-11}$, and the absolute tolerance is
$10^{-14}$ for restoration and $10^{-15}$ for the two-pattern model.
The uncoupled complement is retained analytically, with
$\bm F_\perp=Qh\bm f-U_mU_m^{\mathsf T}h\bm f$. The reconstructed responses are
\begin{align}
 \delta\boldsymbol{\mathcal X}_0^{\rm mem}(t)&=U_m\bm D(t)+\bm F_\perp a(\gamma,t),\\
 \Delta\boldsymbol{\mathcal X}_{\rm coll}^{\rm mem}(t)&=
 U_m\operatorname{diag}(g_\alpha)\bm B(t)
 =\int_0^t\bm K_W(t-s)\delta\phi(s)\,\dd s,\\
 \delta\boldsymbol{\mathcal X}_{\rm ord}^{\rm mem}(t)&=
 \delta\boldsymbol{\mathcal X}_0^{\rm mem}(t)+\Delta\boldsymbol{\mathcal X}_{\rm coll}^{\rm mem}(t).
\end{align}
Unlike the direct calculation, the collective correction is reconstructed without subtracting
two spatial responses. The small auxiliary dimension is exact for the specified low-rank
models; it is not a generic bound on the number of memory variables in learned networks.

\subsection{Implementation of the memory integration and structural observables}

The following common form of the auxiliary-variable algorithm uses the active projected
rates and couplings, denoted by \texttt{lm} and \texttt{gm}. The pulse is integrated in two
intervals to avoid stepping across the discontinuity in the driving force.

\begin{lstlisting}
m = len(lm)
def rhs(t,state,on):
    ph = state[0]
    B = state[1:1+m]
    D = state[1+m:]
    return np.r_[-kappa*ph+(gm**2)@B+gm@D+on*Iphi,
                 ph-lm*B, on*bm-lm*D]
# t includes T; integrate separately on either side.
k = np.searchsorted(t,T)
opts = dict(rtol=1e-11,atol=atol)
a = solve_ivp(lambda t,y: rhs(t,y,1.),(0,T),
              np.zeros(1+2*m),t_eval=t[:k+1],**opts)
b = solve_ivp(lambda t,y: rhs(t,y,0.),(T,t[-1]),
              a.y[:,-1],t_eval=t[k:],**opts)
assert a.success and b.success
mem = np.c_[a.y,b.y[:,1:]]
pulse = -np.expm1(-np.minimum(t,T))*np.exp(-np.maximum(t-T,0))
bare = Um @ mem[1+m:] + Fperp[:,None]*pulse
correction = Um @ (gm[:,None]*mem[1:1+m])
dressed = bare+correction
\end{lstlisting}

Here the complement pulse factor uses $\gamma=1$, as in the spatial models. The
reconstruction is performed before evaluating structural overlaps. For Figs.~8--9,
\texttt{target} is the unnormalized projected apple template $Q\bm s_A$.

\begin{lstlisting}
target = sA-e*(e@sA)
miss = x.ravel() >= 0

def overlap(Z,mask):
    q = target[mask]
    return q @ Z[mask]/(q@q)

qb = overlap(bare,slice(None))
qd = overlap(dressed,slice(None))
mb = overlap(bare,miss)
md = overlap(dressed,miss)
\end{lstlisting}

The missing-region overlap is evaluated on the internal response, not on the full
configuration including the uniform collective component. For Fig.~11 the normalized
projected templates form the columns of $S$. The dual coefficients are computed by
solving the Gram system, rather than treating nonorthogonal template overlaps as independent
amplitudes.

\begin{lstlisting}
S = np.column_stack((unit(sA-e*(e@sA)),
                     unit(sB-e*(e@sB))))
q = S.T @ dressed
coeff = np.linalg.solve(S.T @ S,q)
\end{lstlisting}

\subsection{Exact infinite-time structural persistence}

The signed persistence of Fig.~9 is not truncated at the last plotted time. For the
single-pattern memory state $\bm y=(\delta\phi,B_A,D_A)^{\mathsf T}$, after switch-off
$\dot{\bm y}=-A_{\rm mem}\bm y$. Its exact time integral is obtained by solving
$A_{\rm mem}\bm y_{\rm int}=\bm y(T)$. Since the target is proportional to the active
internal eigenvector, the orthogonal complement does not contribute to the full-pattern
overlap. The code evaluates the normalized tail integral as follows.

\begin{lstlisting}
A_mem = np.array([[kappa,-g_A**2,-g_A],
                  [-1.,lambda_A,0.],
                  [0.,0.,lambda_A]])
integrated = np.linalg.solve(A_mem,mem[:,k])
tau_b = 1/lambda_A
tau_d = (g_A*integrated[1]+integrated[2])/(np.linalg.norm(target)*qd[k])
\end{lstlisting}

This is algebraically equivalent to the full-matrix inverse calculation for a stable
ordered state and nonzero overlap at switch-off. It is a signed response integral, not
an integral of the absolute value or a fit to a single exponential.

\subsection{Numerical evaluation of associative structural responses}
\label{app:associative_structural_response}

The static structural response matrices in Fig.~11 are evaluated directly in the
projected relaxation-mode basis. Let $S$ contain the normalized projected learned
templates as its columns, as defined in the preceding subsection. Their representations
in the internal eigenmode basis are obtained from
\begin{equation}
C=U^{\mathsf T}S.
\end{equation}
Using the diagonal bare propagator and the rank-one collective correction derived in
the main text, the static response matrices can be evaluated without explicitly
constructing the full dressed internal propagator. Defining
\begin{equation}
\bm h=\Lambda^{-1}\bm g,
\qquad
\bm f=C^{\mathsf T}\bm h,
\end{equation}
the numerical implementation is given by

\begin{lstlisting}
C = U.T @ S
G0C = C / lam[:, None]
h = g / lam

T0 = C.T @ G0C
f = C.T @ h

delta = np.outer(f, f)/(kappa-sigma)
Td = T0 + delta
\end{lstlisting}

Here, \texttt{sigma} denotes the zero-frequency memory self-energy $\Sigma(0)$,
and \texttt{T0}, \texttt{delta}, and \texttt{Td} correspond to the bare structural
response $\mathsf T_0(0)$, the collective correction
$\Delta\mathsf T_{\rm coll}(0)$, and the dressed structural response
$\mathsf T_{\rm ord}(0)$, respectively. The matrix \texttt{delta} is used to
generate the static collective correction shown in Fig.~11(f).

As an independent numerical check, the dressed structural response is also
evaluated by directly solving the static internal response equation,
\begin{equation}
\mathsf T_{\rm direct}(0)
=
C^{\mathsf T}
\left(
\Lambda-\frac{\bm g\bm g^{\mathsf T}}{\kappa}
\right)^{-1}C.
\label{eq:supp_direct_associative_response}
\end{equation}
The corresponding implementation is

\begin{lstlisting}
direct = C.T @ np.linalg.solve(
    np.diag(lam)-np.outer(g,g)/kappa, C
)

assert np.allclose(
    Td, direct, rtol=1e-9, atol=1e-10
)
\end{lstlisting}

This comparison verifies the numerical implementation of the rank-one collective
correction independently of its factorized representation. The structural response
matrices quantify projections onto the learned template directions, whereas the
dual-basis coefficients introduced above quantify the corresponding expansion
amplitudes in the nonorthogonal learned subspace. These two observables are therefore
evaluated separately in the associative dynamics of Fig.~11.

\section{Numerical equivalence and reconstruction errors}
\label{app:errors}

For each scalar or vector observable $Z$, the peak-normalized error on the sampled grid is
\begin{equation}
 E_Z(t_j)=\frac{\max_i|Z_i^{\rm mem}(t_j)-Z_i^{\rm dir}(t_j)|}
 {\max_{i,k}|Z_i^{\rm dir}(t_k)|},\qquad \epsilon_Z=\max_j E_Z(t_j).
\end{equation}
For the collective field the component index is omitted. The implementation protects the
denominator with a floor of $10^{-30}$, which is inactive for the reported responses.
A fixed peak normalization avoids artificial divergences as the response approaches zero.

For comparison, the vector convolution is also evaluated using composite trapezoidal
quadrature on the sampled direct collective trajectory. For each active mode,
\begin{align}
 B_\alpha^{\rm trap}(t_j)&=\sum_{k=0}^{j-1}\frac{t_{k+1}-t_k}{2}
 [e^{-\lambda_\alpha(t_j-t_k)}\delta\phi^{\rm dir}(t_k)\nonumber\\
 &\hspace{20mm}+e^{-\lambda_\alpha(t_j-t_{k+1})}\delta\phi^{\rm dir}(t_{k+1})],\\
 \Delta\boldsymbol{\mathcal X}_{\rm coll}^{\rm trap}&=
 U_m\operatorname{diag}(g_\alpha)\bm B^{\rm trap}.
\end{align}
This quadrature test uses the direct field as input and therefore is not an independent
solution of the scalar memory equation. Its error is measured relative to the direct
collective correction with the same normalization.

\begin{table}[htbp]
\caption{Maximum peak-normalized errors for the three driving protocols. The first four
rows compare the independent reduced memory integration with the full coupled matrix
solution. The final row measures the sampled trapezoidal reconstruction error.}
\label{tab:memory_errors}
\begin{ruledtabular}
\begin{tabular}{lccc}
Observable & Restoration & Internal manifestation & Association \\
\hline
$\delta\phi$ & $1.34\times10^{-12}$ & $3.70\times10^{-12}$ & $2.19\times10^{-12}$\\
Bare response & $7.43\times10^{-12}$ & $4.85\times10^{-13}$ & $6.09\times10^{-12}$\\
Dressed response & $1.66\times10^{-12}$ & $5.41\times10^{-13}$ & $2.27\times10^{-12}$\\
Collective correction & $1.64\times10^{-12}$ & $7.01\times10^{-12}$ & $3.23\times10^{-12}$\\
Trapezoidal correction & $5.25\times10^{-4}$ & $2.84\times10^{-4}$ & $2.82\times10^{-4}$
\end{tabular}
\end{ruledtabular}
\end{table}

\begin{figure*}[t]
\centering
\paperfigure[scale=0.65, trim=-0.5cm 2.5cm 0cm 0cm]{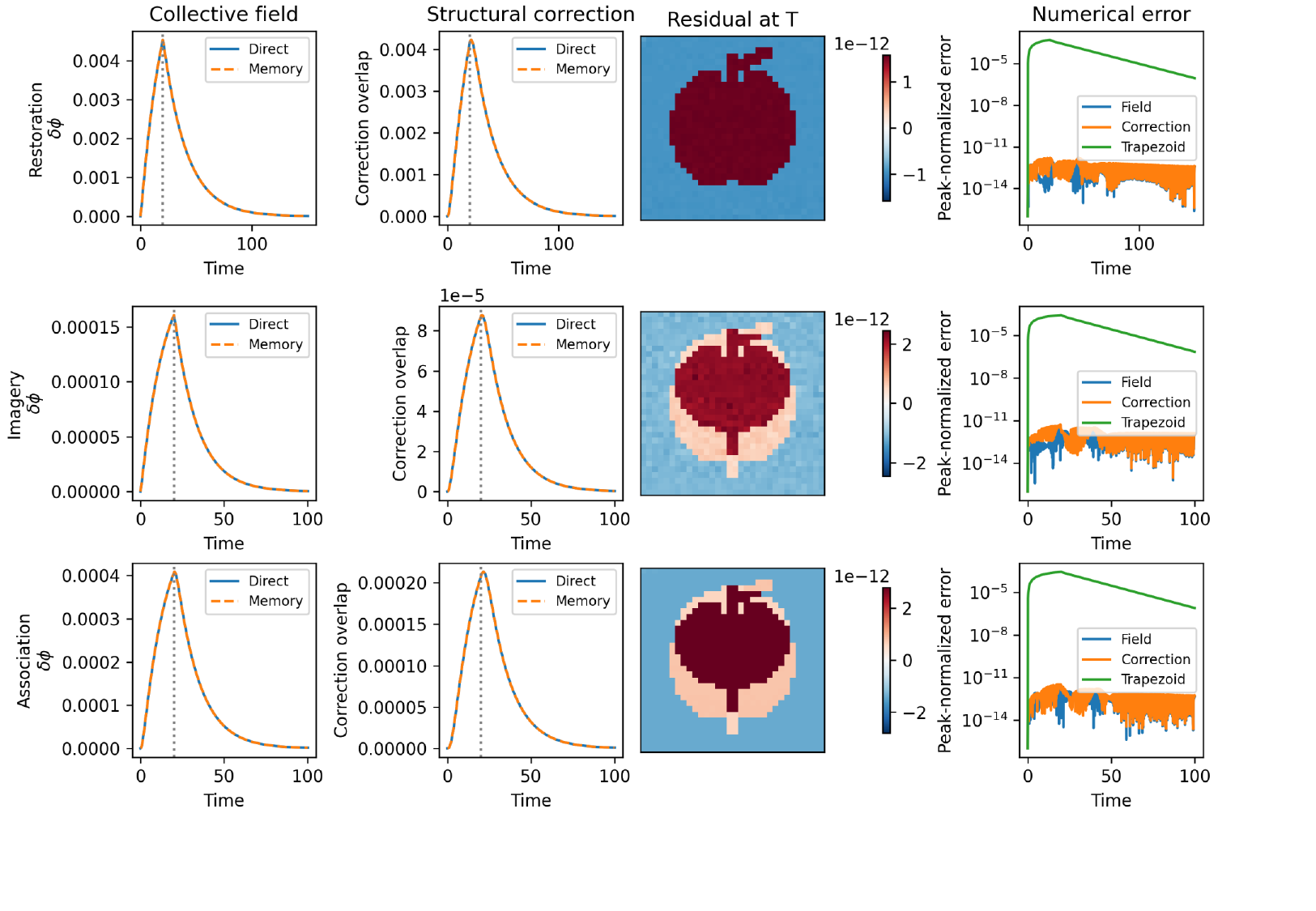}
\caption{Numerical validation of memory-kernel reconstruction. Rows correspond to spatial
restoration, internally driven manifestation, and association. Columns show the collective
field, the structural correction overlap, the normalized spatial residual at $T=20$, and
the time-dependent peak-normalized errors. The overlap uses $Q\bm s_A/\|Q\bm s_A\|^2$
for restoration, $Q\bm s_A/\|Q\bm s_A\|$ for internal manifestation, and
$Q\bm s_B/\|Q\bm s_B\|$ for association. The spatial residual is the memory correction
minus the direct correction divided by the maximum absolute direct correction over all
components and sampled times. Dotted vertical lines in the response panels mark switch-off.
The error curves use a display floor of $10^{-16}$ only for logarithmic plotting.}
\label{fig:s_memory}
\end{figure*}

Table~\ref{tab:memory_errors} and Fig.~\ref{fig:s_memory} show agreement at approximately
$10^{-12}$ between the full coupled solution and the auxiliary-variable reconstruction.
The larger trapezoidal errors reflect the finite sampling interval of the convolution.
For smooth integrands on each pulse interval, composite trapezoidal quadrature has
second-order accuracy in the maximum step size; the switching time is included in the grid.
No grid-refinement study is reported here. The observed discrepancies are numerical
implementation errors, not a physical approximation introduced by eliminating the internal
modes. This comparison verifies the exact reduction for the prescribed symmetric models;
it does not independently establish the applicability of the model to biological systems.

\section{Validity of the ordered-state linear-response approximation}
\label{app:nonlinear}

\subsection{Nonlinear microscopic perturbation dynamics}

The deterministic microscopic equation is
\begin{equation}
 \partial_t\bm x=-L_0\bm x+JA_c\bm e\phi-u\bm e\phi^3+\bm F(t),
 \qquad \phi=\bm e^{\mathsf T}\bm x.
\end{equation}
Subtracting the stationary ordered configuration and writing
$\delta\phi=\bm e^{\mathsf T}\delta\bm x$ gives the exact perturbation equation
\begin{align}
 \partial_t\delta\bm x={}&-L_0\delta\bm x+(JA_c-3u\phi_0^2)\bm e\delta\phi\nonumber\\
 &-u\bm e[3\phi_0(\delta\phi)^2+(\delta\phi)^3]+\bm F(t).
\end{align}
Only the last quadratic and cubic perturbation terms are omitted in the linear calculation.
For a fixed stable ordered state and finite observation interval, the perturbation is
$O(h)$ as $h\to0$. Consequently the leading nonlinear correction is generically $O(h^2)$
when $\phi_0\ne0$ and the collective channel is excited.

\subsection{Input-amplitude dependence of the relative error}

The nonlinear equation is integrated in all $N$ physical coordinates, using the exact
low-rank action of $L_0$. To avoid an amplitude-dependent absolute solver tolerance,
write $\delta\bm x=h\bm z$ and $p=\bm e^{\mathsf T}\bm z$. The integrated equation is
\begin{align}
 \partial_t\bm z={}&-L_0\bm z+(JA_c-3u\phi_0^2)\bm e p\nonumber\\
 &-u\bm e(3\phi_0 h p^2+h^2p^3)+\bm f\,\mathbf 1_{[0,T)}(t).
\end{align}
The RK45 relative and absolute tolerances are $10^{-10}$ and $10^{-12}$, respectively,
with separate integration intervals before and after switch-off. Seventeen logarithmically
spaced amplitudes from $10^{-6}$ to $10^{-2}$ are used, including the original amplitudes.
The linear reference is the memory-reconstructed full physical perturbation
$\delta\bm x_{\rm L}=\bm e\delta\phi+\delta\boldsymbol{\mathcal X}_{\rm ord}$.
The nonlinear error is defined by
\begin{equation}
 \epsilon_{\rm NL}(h)=\frac{\max_j\|\delta\bm x_{\rm NL}(t_j;h)-\delta\bm x_{\rm L}(t_j;h)\|_2}
 {\max_j\|\delta\bm x_{\rm L}(t_j;h)\|_2}.
\end{equation}
The numerator is generically $O(h^2)$ and the denominator is $O(h)$, yielding
$\epsilon_{\rm NL}(h)=O(h)$ in the weak-input limit.

\begin{figure*}[t]
\centering
\paperfigure[scale=0.75, trim=-4.0cm 9.3cm 0cm 0cm]{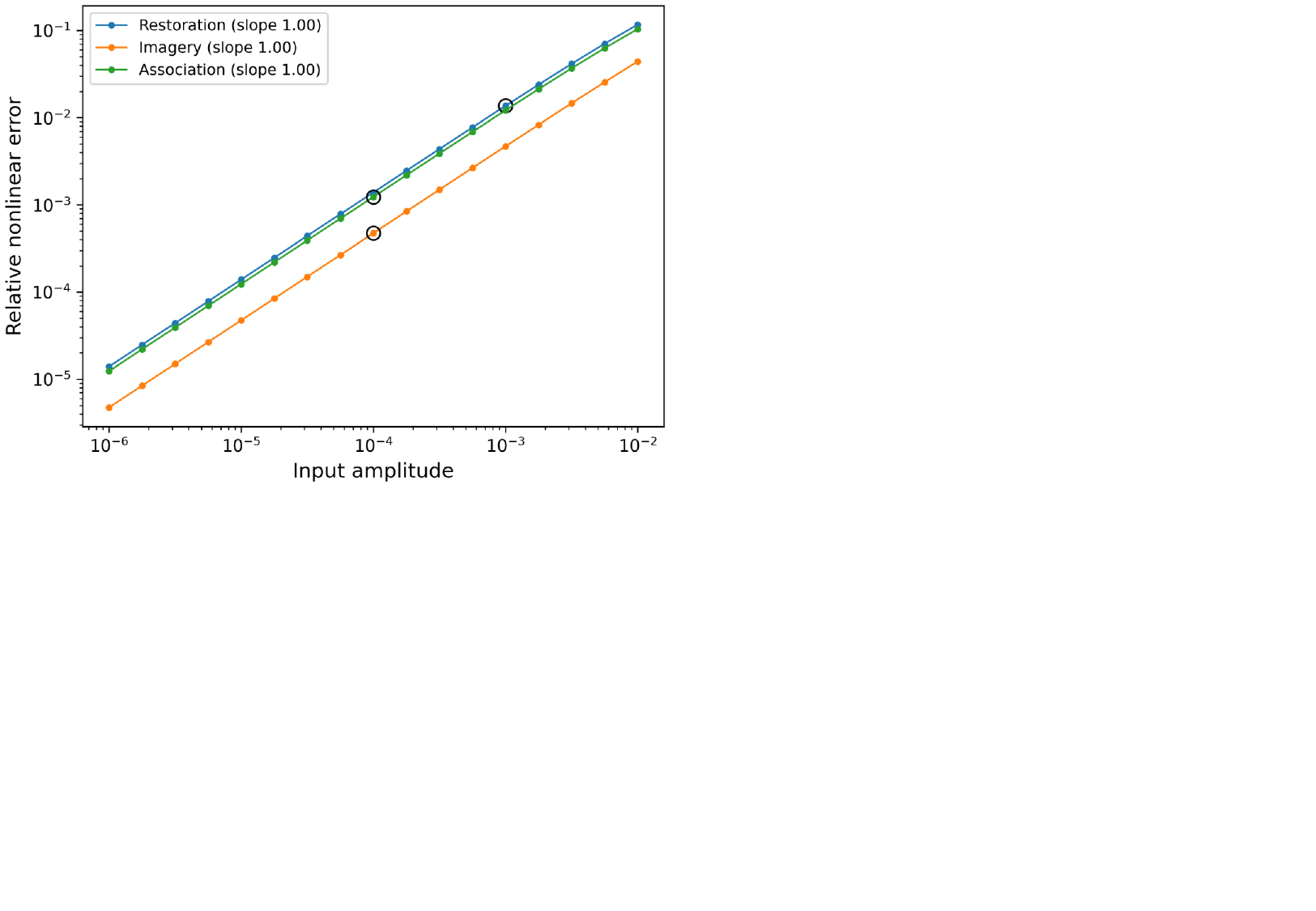}
\caption{Input-amplitude dependence of the relative nonlinear error for the three driving
protocols. Slopes are obtained by least-squares fitting in logarithmic coordinates using
the seven smallest amplitudes ($10^{-6}$ to $10^{-4.5}$). Open black circles mark the
amplitudes used in the main text. The weak-input scaling is consistent with the leading
quadratic correction about a nonzero ordered background.}
\label{fig:s_nonlinear}
\end{figure*}

\begin{table}[htbp]
\caption{Weak-input fitted slopes and nonlinear errors at the amplitudes used in the main text.}
\label{tab:nonlinear_errors}
\begin{ruledtabular}
\begin{tabular}{lccc}
Protocol & $h$ & Fitted slope & $\epsilon_{\rm NL}$ (\%)\\
\hline
Restoration & $10^{-3}$ & 0.99985 & 1.3665\\
Internal manifestation & $10^{-4}$ & 0.99994 & 0.0473\\
Association & $10^{-4}$ & 0.99985 & 0.1233\\
\end{tabular}
\end{ruledtabular}
\end{table}

The fitted slopes in Fig.~\ref{fig:s_nonlinear} and Table~\ref{tab:nonlinear_errors} are
close to unity. At the amplitudes used in the main text, the full-state relative errors
are approximately $1.37\%$, $0.047\%$, and $0.123\%$, respectively. These errors quantify
the accuracy of the linear-response approximation for the specified protocols and are
distinct from the numerical equivalence errors in Table~\ref{tab:memory_errors}.
They are global full-state norm errors, not pointwise relative bounds on every spatial
component or structural observable. The results support the use of linearized memory
dynamics for the controlled weak-input examples considered in Part II.

\end{document}